\def\lwpreprint{}
\documentclass[acmsmall,screen,nonacm]{acmart}

\setcopyright{none}
\acmDOI{}
\acmISBN{}
\hypersetup{keeppdfinfo}
\AddToHook{cmd/hyxmp@parse@acmart/after}{%
  \hypersetup{pdfpublisher={},pdfpubtype={},pdfvolumenum={},pdfissuenum={}}}
\renewcommand\footnotetextcopyrightpermission[1]{}
\usepackage{amsmath}
\usepackage{algorithm}
\usepackage{algpseudocode}
\usepackage{array}
\usepackage{booktabs}
\usepackage{enumitem}
\usepackage{float}
\usepackage{graphicx}
\usepackage{listings}
\usepackage{microtype}
\usepackage{pifont}
\usepackage{tabularx}
\usepackage{tikz}
\usetikzlibrary{arrows.meta,calc,fit,matrix,positioning}
\usepackage{pgfplots}
\pgfplotsset{compat=1.18}
\usepgfplotslibrary{groupplots}
\usepackage{xspace}

\newcommand{\tool}{\textsc{Liq\kern0pt uidWasm}\xspace}

\newcommand{\wit}{\textsc{Wit}\xspace}
\newcommand{\liquidfile}{\texttt{.liquid}\xspace}

\ifdefined\lwpreprint
\newcommand{\suppapp}[1]{Appendix~#1}
\newcommand{\paperref}[1]{\ref{#1}}
\newcommand{\ofthepaper}{}
\else
\newcommand{\suppapp}[1]{Appendix~#1 of the supplement}
\newcommand{\paperref}[1]{\ref{paper-#1}}
\newcommand{\ofthepaper}{ of the paper}
\fi

\newcommand{\CompilerTests}{384\xspace}
\newcommand{\GeneratedTrials}{500\xspace}
\newcommand{\GeneratedComponentContracts}{8\xspace}
\newcommand{\GeneratedComponentCases}{16\xspace}
\newcommand{\RustCases}{28\xspace}
\newcommand{\JavaScriptCases}{13\xspace}
\newcommand{\InterfaceOwnerCases}{12\xspace}
\newcommand{\ChainCases}{8\xspace}
\newcommand{\ComponentCases}{77\xspace}

\newcommand{\CensusRepositories}{22\xspace}
\newcommand{\CensusPackages}{40\xspace}
\newcommand{\CensusInterfaces}{127\xspace}
\newcommand{\CensusFunctions}{638\xspace}

\definecolor{lwInk}{HTML}{172033}
\definecolor{lwAccent}{HTML}{4F46E5}
\definecolor{lwMuted}{HTML}{667085}
\definecolor{lwRule}{HTML}{B8C0CC}
\definecolor{lwSurface}{HTML}{F5F6F8}
\definecolor{lwError}{HTML}{B42318}
\definecolor{lwSuccess}{HTML}{18794E}

\lstdefinelanguage{LiquidWasm}{
  morekeywords=[1]{package,refine,requires,ensures,otherwise},
  morekeywords=[2]{result,list,bool,u8,u16,u32,u64},
  morekeywords=[3]{len,ok,err,value,true,false,and,or,not},
  keywordstyle=[1]{\color{lwAccent}\bfseries},
  keywordstyle=[2]{\color{lwSuccess}},
  keywordstyle=[3]{\color{lwInk}\bfseries},
  sensitive=true,
  morecomment=[l]{//},
  morecomment=[s]{/*}{*/},
}

\lstdefinelanguage{WIT}{
  morekeywords=[1]{package,interface,world,import,export,variant,func,type,resource},
  morekeywords=[2]{result,list,option,record,tuple,bool,u8,u16,u32,u64},
  keywordstyle=[1]{\color{lwAccent}\bfseries},
  keywordstyle=[2]{\color{lwSuccess}},
  sensitive=true,
  morecomment=[l]{//},
  morecomment=[s]{/*}{*/},
}

\lstdefinelanguage{Lean}{
  morekeywords=[1]{theorem,def,inductive,structure,where,namespace,end,private},
  morekeywords=[2]{Type,Nat,List,Bool,Variable,ValueSort,Environment},
  morekeywords=[3]{by,rfl,simp,induction,cases,exact,decide},
  keywordstyle=[1]{\color{lwAccent}\bfseries},
  keywordstyle=[2]{\color{lwSuccess}},
  keywordstyle=[3]{\color{lwInk}\bfseries},
  sensitive=true,
  morecomment=[l]{--},
  morecomment=[s]{/-}{-/},
}

\lstdefinelanguage{Trace}{
  morekeywords=[1]{for,if,return,in,is,error},
  morekeywords=[2]{check,provider-call,provider-return,wrapper-return,evaluate},
  morekeywords=[3]{requires,ensures,caller,provider,none,true,false,ok,err},
  keywordstyle=[1]{\color{lwAccent}\bfseries},
  keywordstyle=[2]{\color{lwSuccess}\bfseries},
  keywordstyle=[3]{\color{lwInk}\bfseries},
  sensitive=true,
  morecomment=[l]{//},
}

\lstdefinestyle{code}{
  basicstyle=\ttfamily\footnotesize,
  keywordstyle=\color{lwAccent}\bfseries,
  commentstyle=\color{lwMuted}\itshape,
  stringstyle=\color{lwError},
  backgroundcolor=\color{white},
  frame=none,
  numbers=left,
  numberstyle=\tiny\color{lwRule},
  numbersep=7pt,
  stepnumber=1,
  xleftmargin=16pt,
  breaklines=true,
  columns=fullflexible,
  keepspaces=true,
  showstringspaces=false,
  tabsize=2,
}

\tikzset{
  lw/plain/.style={
    align=center,
    inner sep=2pt,
    font=\sffamily\footnotesize,
    text=lwInk,
  },
  lw/stage/.style={
    draw=lwRule,
    fill=white,
    line width=0.45pt,
    minimum height=7.5mm,
    minimum width=22mm,
    align=center,
    inner sep=3pt,
    font=\sffamily\scriptsize,
    text=lwInk,
  },
  lw/stage-accent/.style={
    lw/stage,
    draw=lwAccent,
    line width=0.75pt,
  },
  lw/artifact/.style={
    draw=lwAccent,
    fill=lwAccent!6,
    line width=0.9pt,
    minimum height=8mm,
    minimum width=25mm,
    align=center,
    inner sep=3pt,
    font=\sffamily\footnotesize\bfseries,
    text=lwInk,
  },
  lw/lane/.style={
    fill=lwSurface,
    draw=none,
    inner sep=4pt,
  },
  lw/rule/.style={draw=lwRule,line width=0.45pt},
  lw/arrow/.style={-{Latex[length=1.7mm,width=1.2mm]},draw=lwInk,line width=0.55pt},
  lw/flow/.style={-{Latex[length=1.7mm,width=1.2mm]},draw=lwAccent,line width=0.8pt},
  lw/failure/.style={-{Latex[length=1.5mm,width=1.1mm]},draw=lwError,line width=0.65pt,dashed},
  lw/label/.style={font=\sffamily\tiny,text=lwMuted,align=center},
  lw/caps/.style={font=\sffamily\tiny\bfseries,text=lwMuted,align=left},
  lw/error-text/.style={font=\sffamily\tiny\bfseries,text=lwError,align=center},
  lw/success-text/.style={font=\sffamily\tiny\bfseries,text=lwSuccess,align=center},
}

\newcolumntype{L}[1]{>{\raggedright\arraybackslash\hsize=#1\hsize}X}
\newcolumntype{P}[1]{>{\raggedright\arraybackslash}p{#1}}
\newcolumntype{C}[1]{>{\centering\arraybackslash}p{#1}}

\newcommand{\cmark}{\ding{51}}
\newcommand{\xmark}{\ding{55}}

\newcommand{\evkind}[1]{\textsf{\footnotesize #1}}

\newcommand{\lwNs}[1]{{\let\xspace\empty
  \pgfmathparse{round(#1)}\pgfmathprintnumber[int detect]{\pgfmathresult}}}
\newcommand{\lwNsDiff}[2]{{\let\xspace\empty
  \pgfmathparse{round((#1)-(#2))}\pgfmathprintnumber[int detect]{\pgfmathresult}}}

\tikzset{
  fig/comp/.style={draw=lwInk!70,line width=0.5pt,fill=white,rounded corners=1.5pt},
  fig/monitor/.style={draw=lwAccent,line width=0.8pt,fill=lwAccent!5,rounded corners=1.5pt},
  fig/check/.style={draw=lwAccent,line width=0.6pt,fill=white,rounded corners=1pt,
    minimum height=4.2mm,minimum width=19mm,inner sep=1.5pt,font=\footnotesize,text=lwInk},
  fig/port/.style={fill=lwInk!80,draw=none},
  fig/title/.style={font=\small\bfseries,text=lwInk,inner sep=0pt},
  fig/label/.style={font=\footnotesize,text=lwInk,inner sep=1.5pt},
  fig/reject-label/.style={fig/label,text=lwError},
  fig/id/.style={font=\footnotesize\ttfamily,text=lwInk,inner sep=1.5pt},
  fig/call/.style={-{Latex[length=1.8mm,width=1.3mm]},draw=lwInk,line width=0.6pt},
  fig/reject/.style={fig/call,draw=lwError,line width=0.7pt,dash pattern=on 2.2pt off 1.4pt},
  fig/passerr/.style={fig/call,dash pattern=on 2.2pt off 1.4pt},
}

\tikzset{
  fig/stage/.style={draw=lwInk!70,line width=0.5pt,fill=white,rounded corners=1.5pt,
    minimum height=9mm,align=center,font=\footnotesize,text=lwInk,inner sep=2pt},
  fig/output/.style={fig/stage,draw=lwAccent,line width=0.8pt,fill=lwAccent!5},
  fig/validator/.style={fig/stage,draw=lwInk,line width=0.8pt},
  fig/trusted/.style={fill=lwInk!8,draw=none,rounded corners=2pt},
  fig/data/.style={-{Latex[length=1.6mm,width=1.2mm]},draw=lwInk,line width=0.5pt},
}

\tikzset{
  fig/cell/.style={draw=lwInk!70,line width=0.5pt,fill=white,rounded corners=1pt,
    minimum height=4.4mm,minimum width=12mm,inner sep=1.5pt,font=\footnotesize,text=lwInk,
    text height=1.7ex,text depth=0.45ex},
  fig/cell-fail/.style={fig/cell,draw=lwError,line width=0.7pt,text=lwError},
  fig/head/.style={font=\footnotesize,text=lwInk,inner sep=1pt},
  fig/note/.style={font=\footnotesize\itshape,text=lwInk,inner sep=1.5pt},
}

\newsavebox{\lwFigWitCode}
\newsavebox{\lwFigLiquidCode}
\newsavebox{\lwFigLiquidTitle}
\newsavebox{\lwFigPlanBody}
\newsavebox{\lwFigPicture}
\tikzset{
  fig/panel/.style={draw=lwInk!70,line width=0.5pt,fill=white,rounded corners=1.5pt,
    inner sep=5pt,align=left,font=\small,text=lwInk},
  fig/panel-generated/.style={fig/panel,draw=lwAccent,line width=0.8pt,fill=lwAccent!5},
}
\newcommand{\papertitle}{Type-Correct Is Not Enough: Lessons from Policy Monitors at WebAssembly Component Boundaries}
\newcommand{\papershorttitle}{Type-Correct Is Not Enough: Policy Monitors at Wasm Component Boundaries}

\title[\papershorttitle]{\papertitle}
\author{Ryan Williams}
\affiliation{%
  \institution{Northeastern University}
  \city{Boston}
  \state{MA}
  \country{USA}}
\email{williams.ry@northeastern.edu}

\begin{document}

\begin{abstract}
The Wasm Interface Type (WIT) language lets separately compiled components agree on the shape of exchanged values. How can an interface owner enforce rules about which values are acceptable while preserving the provider's signature?

We built \tool, which compiles refinement contracts into WebAssembly components that import and export the provider's interface. Each monitor checks arguments, calls the provider at most once, preserves provider errors, checks successful results, and reports violations through declared payload-free error cases. Lean proofs cover predicate lowering and an abstract monitor. Per-contract certificates and a structural validator check the generated plan and Rust source.

On owner-designed interfaces, monitors guard Rust and JavaScript providers, compose sequentially, and permit policy changes without rebuilding providers. On Wasmtime~41 each adds about 50~ns to a 3-byte call. The added cost grows by about 0.5~ns per payload byte. None of 638 published host functions or 3,197 extension functions from 12 applications fits the prototype unchanged. Even after relaxing value-type, resource, and async restrictions, its rejection design admits none of 373 export-only callbacks. Of these, 278 return string or payload-bearing errors and 95 have no result channel. Five of six selected host-function excerpts became monitorable after caller-visible interface revisions. In three plugin hosts, returning a policy rejection through an existing string error produced a diagnostic, additional calls, a failed language-server startup, or a successful listing with missing fields, depending on the caller.

These results connect rejection design to caller conventions, show why assurance tools need adversarial testing, and quantify the cost of independent policy deployment for small calls and bulk data on one runtime.

\end{abstract}



\maketitle

\section{Introduction}
\label{sec:introduction}

WebAssembly's Component Model lets components built with different language toolchains exchange typed values through the Wasm Interface Type (WIT) language~\cite{componentmodel,witdocumentation}. An interface can remain fixed while providers are replaced, composed, or linked by different hosts. WIT describes the shape of values, but it cannot require an input to stay below an owner-chosen limit, relate a successful result to the original arguments, or make independently written providers enforce such rules consistently.

An interface owner can place these rules in each provider, in one embedding host, or in an ordinary component interposed at the WIT boundary. Interposition separates policy from provider languages and host extension points: the component can import and export the provider's interface, inspect a call, and be versioned independently. Reporting rejection as an ordinary return value requires a value of the existing result type. Selecting a declared error case is one design; constructing a string or structured error is another. Both also require an application convention for how callers handle that rejection.

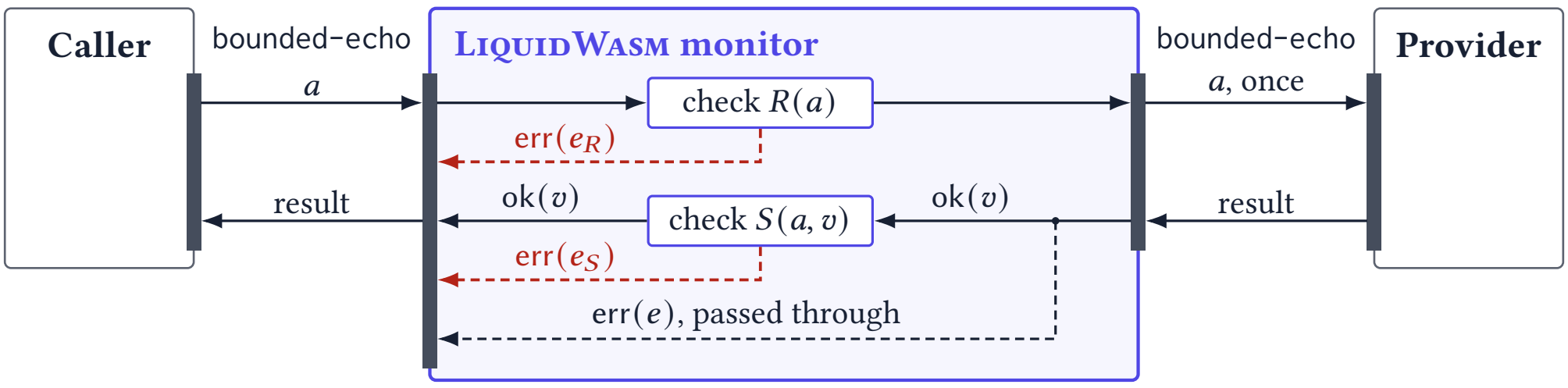
\begin{figure*}[t]
  \centering
  \begin{tikzpicture}[x=1cm,y=1cm]
    \def\yCall{0.5}\def\yRej{0}\def\yOk{-0.5}\def\ySRej{-1}\def\yErr{-1.5}
    \draw[fig/comp] (0,-0.9) rectangle (1.6,1.3);
    \draw[fig/monitor] (3.6,-1.85) rectangle (9.6,1.3);
    \draw[fig/comp] (11.6,-0.9) rectangle (13.2,1.3);
    \node[fig/title,anchor=north] at (0.8,1.12) {Caller};
    \node[fig/title,anchor=north west,text=lwAccent] at (3.8,1.12) {\tool monitor};
    \node[fig/title,anchor=north] at (12.4,1.12) {Provider};
    \fill[fig/port] (1.54,-0.75) rectangle (1.66,0.75);
    \fill[fig/port] (3.54,-1.75) rectangle (3.66,0.75);
    \fill[fig/port] (9.54,-0.75) rectangle (9.66,0.75);
    \fill[fig/port] (11.54,-0.75) rectangle (11.66,0.75);
    \node[fig/id] at (2.6,1.05) {bounded-echo};
    \node[fig/id] at (10.6,1.05) {bounded-echo};
    \node[fig/check] (R) at (6.4,\yCall) {check $R(a)$};
    \node[fig/check] (S) at (6.4,\yOk) {check $S(a,v)$};
    \coordinate (split) at (8.9,\yOk);
    \draw[fig/call] (1.66,\yCall) -- node[fig/label,above]{$a$} (3.54,\yCall);
    \draw[fig/call] (3.66,\yCall) -- (R.west);
    \draw[fig/call] (R.east) -- (9.54,\yCall);
    \draw[fig/call] (9.66,\yCall) -- node[fig/label,above]{$a$, once} (11.54,\yCall);
    \draw[fig/call] (11.54,\yOk) -- node[fig/label,above]{result} (9.66,\yOk);
    \draw[fig/call] (9.54,\yOk) -- node[fig/label,above,pos=0.62]{$\mathsf{ok}(v)$} (S.east);
    \fill[lwInk] (split) circle (0.9pt);
    \draw[fig/passerr] (split) |- node[fig/label,above,pos=0.75]{$\mathsf{err}(e)$, passed through}
      (3.66,\yErr);
    \draw[fig/call] (S.west) -- node[fig/label,above]{$\mathsf{ok}(v)$} (3.66,\yOk);
    \draw[fig/reject] (R.south) |- node[fig/reject-label,above,pos=0.8]{$\mathsf{err}(e_R)$}
      (3.66,\yRej);
    \draw[fig/reject] (S.south) |- node[fig/reject-label,above,pos=0.8]{$\mathsf{err}(e_S)$}
      (3.66,\ySRej);
    \draw[fig/call] (3.54,\yOk) -- node[fig/label,above]{result} (1.66,\yOk);
  \end{tikzpicture}
  \caption{A generated \tool monitor between a caller and an opaque provider.
  Every port carries the same WIT interface (here \texttt{bounded-echo} from
  Figure~\ref{fig:language-ir}). The monitor checks $R$ before calling the
  provider and checks $S$ only on successful results. Dashed paths are errors:
  red ones are contract rejections, and provider errors bypass $S$. Every
  outcome reaches the caller as a value of the interface's existing result
  type.}
  \Description{Three boxes left to right: caller, LiquidWasm monitor, and provider. Each pair is joined at ports labeled bounded-echo. Arguments a pass from the caller through a check of R in the monitor, then to the provider once. The provider's result splits: ok(v) passes through a check of S and returns to the caller; err(e) bypasses S. Failed checks of R and S return the declared errors e_R and e_S along red dashed paths. All four paths leave the monitor through its export port.}
  \label{fig:boundary}
\end{figure*}

This paper investigates that decision through \tool, a compiler from declarative refinement contracts to same-signature WebAssembly component monitors. Given a WIT interface and a \liquidfile contract, \tool resolves names and types against WIT, checks that every possible violation names an existing error case, builds and validates an ordered enforcement plan, and emits a component. The monitor rejects bad arguments before calling the provider, calls the provider at most once with the original arguments, preserves provider errors, checks successful results, and returns either the provider's value or the first contract error. Figure~\ref{fig:boundary} shows this arrangement.

The compiler is a constructive test of sufficiency. On owner-designed interfaces that reserve policy cases, generated monitors mediate Rust and JavaScript providers, compose in chains, and allow a policy update without rebuilding either provider. Lean proofs establish predicate-lowering and abstract-monitor properties; per-contract certificates and a validator connect the checked plan to emitted Rust while making the remaining trusted boundary explicit. On Wasmtime~41 each monitor adds about 50~ns to a 3-byte call. The incremental cost grows by about 0.5~ns per payload byte, consistent with additional transfers across component boundaries.

The external-applicability test asks whether published interfaces fit this design. A commit-pinned census covers \CensusFunctions functions in host and capability WIT and 3{,}197 extension functions from 12 applications. None fits \tool unchanged. Retaining the payload-free error requirement while relaxing value types, resources, and async still admits none of the 373 export-only plugin callbacks. Yet 278 callbacks already expose a result error channel, using strings or payload-bearing types. Their exclusion is a limit of our rejection representation, not evidence that same-signature rejection is impossible. Five of six selected host-function excerpts became monitorable after isolation and edits to their WIT signatures. Every successful edit changed caller-visible behavior. Extending the compiler to construct existing error payloads remains an unevaluated route. Probes of two census hosts show that such payloads would not settle the question either: the same type-correct rejection is reported, turned into extra calls, or silently dropped, depending on which host code receives it.

The project history supplies two further experience results. First, the project history records defects in a checker and the census instruments. The assurance checks led to no recorded fix to the emitter or predicate lowering. Second, the same boundary that permits independent policy deployment imposes repeated value copies. The practical advice is to choose a rejection representation compatible with the application, derive applicability checks from the real frontend, test assurance tools adversarially, and place monitors where policy ownership warrants their physical cost.

\paragraph{Contributions.}
This paper reports one end-to-end experience applying refinement contracts at WIT component boundaries:
\begin{enumerate}[leftmargin=*]
  \item \textbf{An external-applicability result for a concrete rejection design.} The census, sensitivity views, and retrofit experiment measure the fit of payload-free error cases in two published-WIT populations, and probes of three hosts show what happens to a rejection returned through an existing error channel. Owner-designed feasibility does not imply unchanged adoption.
  \item \textbf{A constructive component monitor as the experimental vehicle.} Interface-preserving component interposition is established~\cite{blaak2026interposition}; \tool specializes it to declarative contracts checked against WIT, emitting same-signature monitors that enforce ordered preconditions and successful-result postconditions, preserve provider errors, and work across provider toolchains.
  \item \textbf{Reproducible evidence about behavior and cost.} Executable semantics, Lean theorems, per-contract certificates, generated-source validation, semantic trials, \ComponentCases component scenarios, an independent oracle, mutation testing, and payload and depth sweeps establish what the mechanism does, what remains trusted, and where composition costs arise.
  \item \textbf{Three lessons for interface and tool designers.} Rejection representation must match interfaces and caller conventions; independent assurance instruments need their own adversarial tests; and independently deployable monitor boundaries suit small control-plane values better than bulk data.
\end{enumerate}

\tool does not introduce contracts, refinement types, component interposition, or translation validation. It applies these known techniques to measure the applicability, assurance obligations, and deployment cost of separately deployable policy at a language-neutral Component Model boundary.

\section{Background and Motivation}
\label{sec:background}

\subsection{Components and WIT}

The WebAssembly Component Model supports typed composition among separately
compiled components~\cite{componentmodel}. WIT describes packages, interfaces,
worlds, functions, and value types independently of a component's source
language~\cite{witdocumentation}. A world identifies the interfaces a component
imports and exports; a composer or runtime linker connects compatible exports to
imports. \tool reuses this structural substrate: canonical ABI behavior (the
Component Model's rules for copying values between component memories),
component encoding, and resource representation remain with standard Component
Model tooling.

\subsection{Motivating Contract}

\begin{figure*}[t]
  \centering
  \newcommand{\lwCodeKw}[1]{\textcolor{lwAccent}{\textbf{#1}}}%
  \newcommand{\lwCodeTy}[1]{\textcolor{lwSuccess}{#1}}%
  \newcommand{\lwCodeFn}[1]{\textbf{#1}}%
  \newcommand{\lwErrCase}[1]{\textcolor{lwError}{\texttt{#1}}}%
  \sbox\lwFigWitCode{\ttfamily\footnotesize\frenchspacing
    \begin{tabular}{@{}l@{}}
      \lwCodeKw{variant} contract-error \{\\
      \hspace*{1em}\lwErrCase{input-too-large}, \lwErrCase{provider-violation},\\
      \}\\
      bounded-echo: \lwCodeKw{func}(data: \lwCodeTy{list}<\lwCodeTy{u8}>, limit: \lwCodeTy{u32})\\
      \hspace*{1em}-> \lwCodeTy{result}<\lwCodeTy{list}<\lwCodeTy{u8}>, contract-error>;
    \end{tabular}}%
  \sbox\lwFigLiquidCode{\ttfamily\footnotesize\frenchspacing
    \begin{tabular}{@{}l@{}}
      \lwCodeKw{requires} \lwCodeFn{len}(data) <= limit\\
      \hspace*{1em}\lwCodeKw{otherwise} \lwErrCase{input-too-large};\\
      \lwCodeKw{ensures} \lwCodeFn{ok}(\lwCodeTy{result}) =>\\
      \hspace*{1em}\lwCodeFn{len}(\lwCodeFn{value}(\lwCodeTy{result})) <= limit\\
      \hspace*{1em}\lwCodeKw{otherwise} \lwErrCase{provider-violation};
    \end{tabular}}%
  \sbox\lwFigLiquidTitle{\small\textbf{Contract}\quad
    \ttfamily\footnotesize bounded-echo.liquid}%
  \sbox\lwFigPlanBody{\small
    \begin{tabular}[t]{@{}l@{}}
      \textbf{Enforcement plan}\\
      \(I=\langle C,R,S\rangle\)
    \end{tabular}\hspace{16pt}%
    {\footnotesize\renewcommand{\arraystretch}{1.15}%
    \begin{tabular}[t]{@{}l@{\hspace{8pt}}l@{}}
      \(C\) & \texttt{bounded-echo}\((\mathit{data}{:}\,\mathsf{bytes},\,
        \mathit{limit}{:}\,\mathsf{u32})\to\mathsf{result}\langle\mathsf{bytes},\)
        \texttt{contract-error}\(\rangle\) \\
      \(R\) & \([\langle\mathsf{len}(\mathit{data})\le\mathit{limit},\)
        \lwErrCase{input-too-large}\(\rangle]\) \\
      \(S\) & \([\langle\mathsf{ok}(\mathit{result})\Rightarrow
        \mathsf{len}(\mathsf{value}(\mathit{result}))\le\mathit{limit},\)
        \lwErrCase{provider-violation}\(\rangle]\)
    \end{tabular}}}%
  \pgfmathsetlengthmacro{\lwWitTW}{\the\wd\lwFigWitCode+6pt}%
  \pgfmathsetlengthmacro{\lwLiqMinTW}{max(\the\wd\lwFigLiquidCode,\the\wd\lwFigLiquidTitle)+6pt}%
  \pgfmathsetlengthmacro{\lwFigW}{max(\linewidth-2pt,\lwWitTW+\lwLiqMinTW+30pt,
    \the\wd\lwFigPlanBody+16pt)}%
  \pgfmathsetlengthmacro{\lwLiqTW}{\lwFigW-\lwWitTW-30pt}%
  \pgfmathsetlengthmacro{\lwPlanTW}{\lwFigW-10pt}%
  \sbox\lwFigPicture{%
  \begin{tikzpicture}[x=1cm,y=1cm,
      fig/link/.style={draw=lwInk,line width=0.6pt}]
    \coordinate (origin) at (0,0);
    \node[fig/panel,anchor=north west,text width=\lwWitTW] (wit) at (0,0) {%
      \textbf{WIT interface}\strut\hfill{\ttfamily\footnotesize world.wit}\par\smallskip
      \usebox\lwFigWitCode};
    \node[fig/panel,anchor=north east,text width=\lwLiqTW] (liq) at (\lwFigW,0) {%
      \textbf{Contract}\strut\hfill{\ttfamily\footnotesize bounded-echo.liquid}\par\smallskip
      \usebox\lwFigLiquidCode};
    \coordinate (join) at ($(wit.south east)!0.5!(liq.south west)+(0,-0.26)$);
    \coordinate (planTop) at ($(join)+(0,-0.44)$);
    \draw[fig/link] (wit.south) |- (join);
    \draw[fig/link] (liq.south) |- (join);
    \fill[lwInk] (join) circle (0.9pt);
    \node[fig/panel-generated,anchor=north west,text width=\lwPlanTW] (plan)
      at (planTop -| origin) {\usebox\lwFigPlanBody};
    \draw[fig/call] (join) -- (join |- plan.north)
      node[midway,right=1.5pt,fig/label] {resolve against WIT};
  \end{tikzpicture}}%
  \ifdim\wd\lwFigPicture>\linewidth
    \resizebox{\linewidth}{!}{\usebox\lwFigPicture}%
  \else
    \usebox\lwFigPicture
  \fi
  \caption{The running example and its enforcement plan. WIT declares the
  function and its error cases (red), and each contract clause pairs a
  predicate with one of those cases. Resolving the clauses against WIT yields
  the plan $I$ of Algorithm~\ref{alg:enforce}: the resolved contract $C$ and
  the ordered lists $R$ and $S$ of predicate--error pairs. The plan uses the
  notation of Figure~\ref{fig:grammar}, where $\mathsf{bytes}$ is WIT
  \texttt{list<u8>}.}
  \Description{Two code panels of equal height side by side. Left, the WIT interface from world.wit: the contract-error variant with cases input-too-large and provider-violation, and the function bounded-echo, which takes data, a list of u8, and limit, a u32, and returns a result of a byte list or contract-error. Right, the contract clauses from bounded-echo.liquid: requires len(data) <= limit otherwise input-too-large, and ensures ok(result) implies len(value(result)) <= limit otherwise provider-violation. The error case names are red in both panels. Lines from both panels join into one arrow, labeled resolve against WIT, that points to the enforcement plan I = <C, R, S> below. C is bounded-echo with data of type bytes and limit of type u32, returning a result of bytes or contract-error. R is a list holding the pair of len(data) <= limit and input-too-large. S is a list holding the pair of ok(result) implies len(value(result)) <= limit, and provider-violation.}
  \label{fig:language-ir}
\end{figure*}
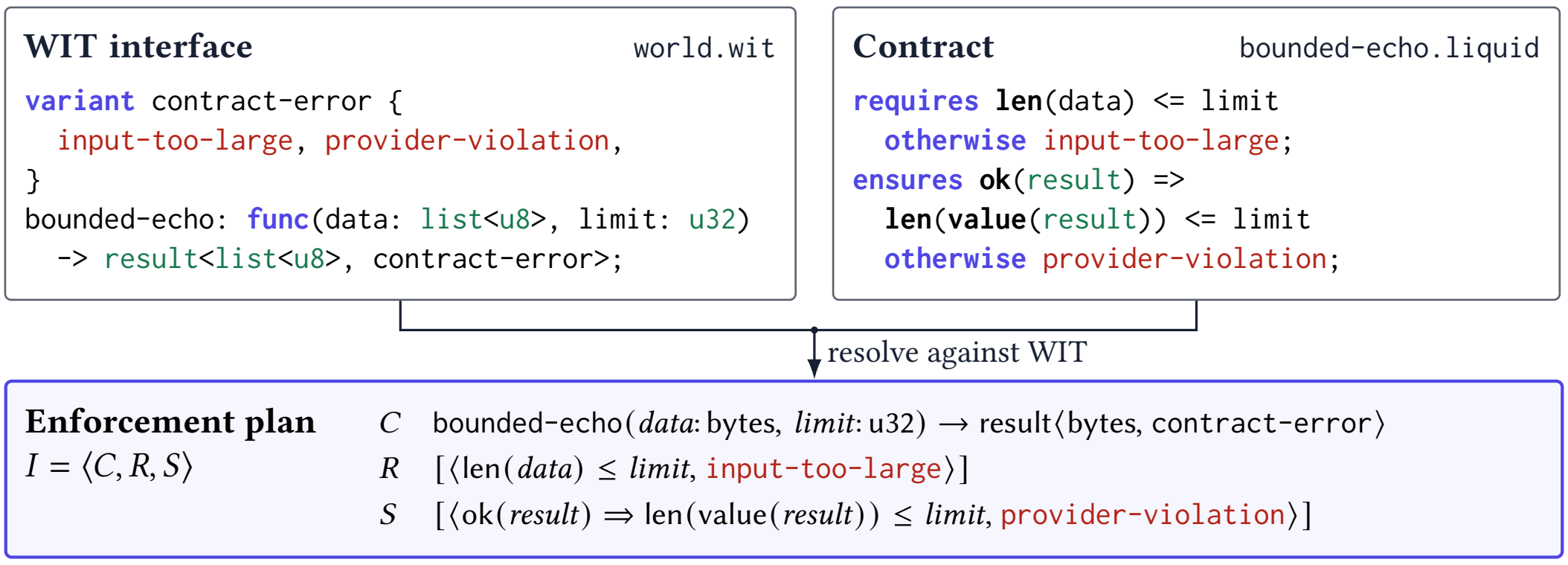

To isolate the contract mechanics, consider \texttt{bounded-echo} in
Figure~\ref{fig:language-ir}, which echoes a byte list subject to a
caller-provided limit.

The WIT type ensures that \texttt{data} is a byte list and \texttt{limit} is a
\texttt{u32}; it cannot express either relation in
Figure~\ref{fig:language-ir}. Provider-local checks could enforce them, but would
couple the policy to each provider language and implementation. The evaluation's
run-length-encoding (RLE) case study later replaces this caller-selected bound with owner-fixed policy;
the same compiler architecture handles both.

\subsection{Separately Compiled Enforcement}

We call the generated same-signature component a \emph{monitor}. Its export is
the caller-facing interface, and its matching import is supplied by an opaque
provider, so it can be compiled once, versioned and audited as an ordinary typed
artifact, and placed in front of independently compiled providers. Contract
errors remain ordinary values in the existing WIT \texttt{result} channel, not
traps or implementation-language exceptions.

\section{Constructive Mechanism}
\label{sec:design}

\tool turns the rejection design introduced in Section~\ref{sec:introduction} into a concrete monitor. Its contract language names predicates and existing WIT error cases; its enforcement plan records the resolved function and the checks to run before and after one provider call.

\subsection{Contract and Interface Condition}

Figure~\ref{fig:grammar} gives the core contract language. The compiler accepts one refined function per contract specification. Each \texttt{otherwise} clause must name a payload-free case in the function's existing \texttt{result<T,E>} error variant. The monitor can therefore reject without adding an exception, trap convention, or wrapper type, and callers receive a value their unchanged interface already admits.

Integer literals must fit the generated backend's \texttt{u128} normalization domain. Successful-result access is guarded so postconditions do not inspect provider errors. The supported fragment deliberately omits many WIT and contract features; Section~\ref{sec:limitations} lists them.

\suppressfloats[t]
\begin{figure}[t]
  \centering
  \small
  \renewcommand{\arraystretch}{1.2}
  $\begin{array}{@{}l@{\qquad}r@{\;\;}c@{\;\;}l@{}}
    \text{Types} & \tau & ::= & \mathsf{bool} \mid \mathsf{u8} \mid \mathsf{u16}
      \mid \mathsf{u32} \mid \mathsf{u64} \mid \mathsf{bytes} \\
    \text{Terms} & t & ::= & x \mid n \mid \mathsf{len}(t) \mid \mathsf{value}(r) \\
    \text{Results} & r & ::= & \mathit{result} \\
    \text{Predicates} & p & ::= & \mathsf{true} \mid \mathsf{false} \mid t=t
      \mid t<t \mid t\leq t \mid \mathsf{ok}(r) \mid \mathsf{err}(r) \\
      & & \mid & \neg p \mid \bigwedge\bar p \mid \bigvee\bar p \mid p\Rightarrow p \\
    \text{Clauses} & c & ::= & \mathsf{requires}\ p\ \mathsf{otherwise}\ e
      \mid \mathsf{ensures}\ p\ \mathsf{otherwise}\ e
  \end{array}$
  \caption{The core contract language. Here $x$ is a parameter of the refined
  function, $n$ is an unsigned literal, $e$ is a case of the declared WIT
  error variant, and $\mathsf{bytes}$ is WIT \texttt{list<u8>}. There is no
  arithmetic.}
  \Description{The grammar of the core contract language. Types tau are bool,
  u8, u16, u32, u64 and bytes. Terms t are a variable x, a literal n, len of a
  term, or value of r. The only result r is result. Predicates p are true,
  false, the comparisons t = t, t < t and t <= t, ok of r, err of r, negation,
  conjunction and disjunction of a list of predicates, and implication.
  Clauses c are requires p otherwise e and ensures p otherwise e.}
  \label{fig:grammar}
\end{figure}

\subsection{Typed Clauses and WIT Resolution}

Contract checking distinguishes the call environment from the successful-result environment. A \texttt{requires} clause can mention only named WIT parameters. An \texttt{ensures} clause can additionally inspect the provider result, but \texttt{value(result)} is accepted only where an \texttt{ok(result)} guard establishes a successful value. Lean represents this phase separation with a result-free precondition syntax rather than a dummy result.

Variables retain their resolved WIT sorts. Equality requires compatible semantic sorts, ordered comparison requires numeric terms, and \texttt{len} requires a byte list. Unsigned values widen losslessly to a shared \texttt{u128} comparison domain. Clauses remain in declaration order because the first failed clause determines the typed error returned to the caller.

Before constructing the enforcement plan, \tool checks package identity, interface and function existence, parameter names and order, parameter and result types, and every contract-error case. Before generating Rust, the backend checks that the selected monitor world imports and exports exactly the refined local interface. These checks prevent an implicit adapter from weakening the same-signature premise.

\subsection{Enforcement Procedure}
\label{sec:semantics}

Let \(R=[r_1,\ldots,r_m]\) be the ordered preconditions and \(S=[s_1,\ldots,s_n]\) the ordered postconditions. A monitor evaluates \(R\) in source order and returns the first failed clause's declared error. If all preconditions hold, it invokes the provider exactly once with the original arguments. It returns a declared provider error unchanged, without evaluating postconditions. For a successful provider value, it evaluates \(S\) in source order, returns the first failed clause's declared error, and returns the provider value only after every postcondition holds. Algorithm~\ref{alg:enforce} gives this backend-independent procedure.

\begin{algorithm}[tbp]
  \caption{Boundary monitor for an enforcement plan}
  \label{alg:enforce}
  \begin{algorithmic}[1]
    \Require enforcement plan $I=\langle C,R,S\rangle$, provider $P$, arguments $a$
    \Ensure a WIT-shaped $\mathsf{result}\langle T,E\rangle$
    \ForAll{$\langle p,e\rangle \in R$ in source order}
      \If{$\neg\mathsf{eval}(p,a)$}
        \State \Return $\mathsf{err}(e)$ \Comment{provider not called}
      \EndIf
    \EndFor
    \State $r \gets P(a)$ \Comment{the sole provider invocation}
    \If{$r=\mathsf{err}(e)$}
      \State \Return $r$ \Comment{preserve provider error}
    \EndIf
    \State $v \gets \mathsf{value}(r)$
    \ForAll{$\langle q,e\rangle \in S$ in source order}
      \If{$\neg\mathsf{eval}(q,a,\mathsf{ok}(v))$}
        \State \Return $\mathsf{err}(e)$
      \EndIf
    \EndFor
    \State \Return $\mathsf{ok}(v)$
  \end{algorithmic}
\end{algorithm}

The checked enforcement plan is compiler data, not source code or WebAssembly. As Figure~\ref{fig:language-ir} illustrates, it contains the resolved contract plus ordered precondition and postcondition lists. The plan is the common input to the executable reference semantics, Rust generation, and the assurance layers of Section~\ref{sec:validation}.

\subsection{Observable Traces}
\label{sec:traces}

The reference interpreter records precondition checks, provider calls and returns, postcondition checks, and monitor returns. Return events carry internal blame: the caller for a failed precondition, or the provider's successful result for a failed postcondition. Blame is not added to the unchanged WIT signature; callers observe only a declared error case. It is used offline to state the theorems, label expected evaluation observations, and identify which monitor rejected a value in a chain.

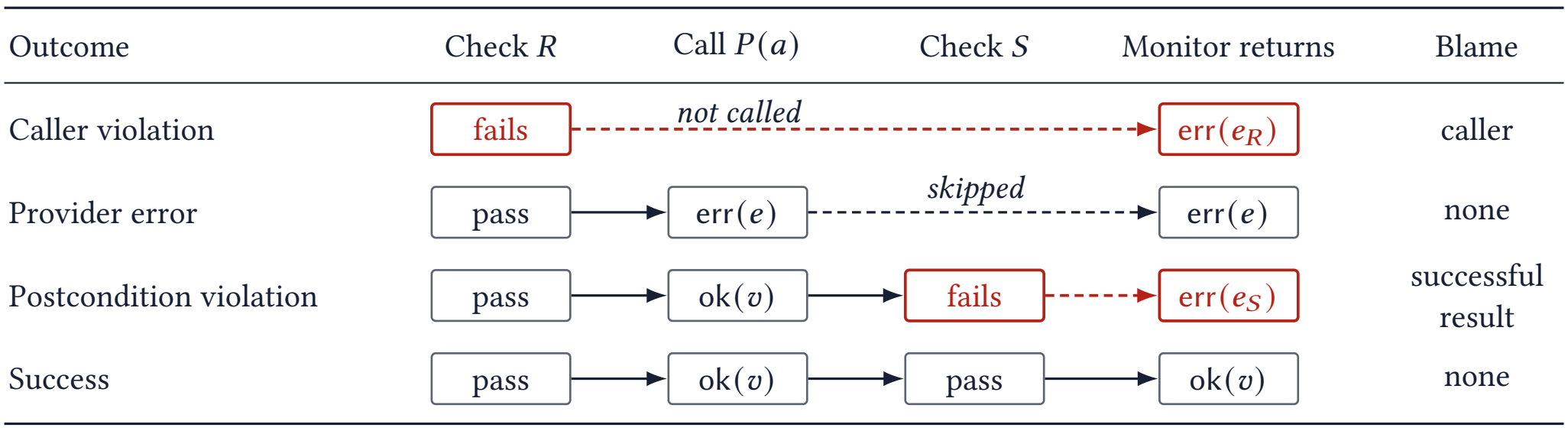
\begin{figure*}[t]
  \centering
  \begin{tikzpicture}[x=1cm,y=1cm]
    \def\xR{4.3}\def\xP{6.35}\def\xS{8.4}\def\xRet{10.6}\def\xB{12.75}
    \draw[lwInk,line width=0.6pt] (0,1.05) -- (13.5,1.05);
    \draw[lwInk,line width=0.4pt] (0,0.4) -- (13.5,0.4);
    \draw[lwInk,line width=0.6pt] (0,-2.55) -- (13.5,-2.55);
    \node[fig/head,anchor=west] at (0,0.72) {Outcome};
    \node[fig/head] at (\xR,0.72) {Check $R$};
    \node[fig/head] at (\xP,0.72) {Call $P(a)$};
    \node[fig/head] at (\xS,0.72) {Check $S$};
    \node[fig/head] at (\xRet,0.72) {Monitor returns};
    \node[fig/head] at (\xB,0.72) {Blame};
    \node[fig/head,anchor=west] at (0,0) {Caller violation};
    \node[fig/cell-fail] (aR) at (\xR,0) {fails};
    \node[fig/cell-fail] (aRet) at (\xRet,0) {$\mathsf{err}(e_R)$};
    \draw[fig/reject] (aR) -- (aRet);
    \node[fig/note,above] at (\xP,0) {not called};
    \node[fig/head] at (\xB,0) {caller};
    \node[fig/head,anchor=west] at (0,-0.72) {Provider error};
    \node[fig/cell] (bR) at (\xR,-0.72) {pass};
    \node[fig/cell] (bP) at (\xP,-0.72) {$\mathsf{err}(e)$};
    \node[fig/cell] (bRet) at (\xRet,-0.72) {$\mathsf{err}(e)$};
    \draw[fig/call] (bR) -- (bP);
    \draw[fig/passerr] (bP) -- (bRet);
    \node[fig/note,above] at (\xS,-0.72) {skipped};
    \node[fig/head] at (\xB,-0.72) {none};
    \node[fig/head,anchor=west] at (0,-1.44) {Postcondition violation};
    \node[fig/cell] (cR) at (\xR,-1.44) {pass};
    \node[fig/cell] (cP) at (\xP,-1.44) {$\mathsf{ok}(v)$};
    \node[fig/cell-fail] (cS) at (\xS,-1.44) {fails};
    \node[fig/cell-fail] (cRet) at (\xRet,-1.44) {$\mathsf{err}(e_S)$};
    \draw[fig/call] (cR) -- (cP);
    \draw[fig/call] (cP) -- (cS);
    \draw[fig/reject] (cS) -- (cRet);
    \node[fig/head,align=center] at (\xB,-1.44) {successful\\result};
    \node[fig/head,anchor=west] at (0,-2.16) {Success};
    \node[fig/cell] (dR) at (\xR,-2.16) {pass};
    \node[fig/cell] (dP) at (\xP,-2.16) {$\mathsf{ok}(v)$};
    \node[fig/cell] (dS) at (\xS,-2.16) {pass};
    \node[fig/cell] (dRet) at (\xRet,-2.16) {$\mathsf{ok}(v)$};
    \draw[fig/call] (dR) -- (dP);
    \draw[fig/call] (dP) -- (dS);
    \draw[fig/call] (dS) -- (dRet);
    \node[fig/head] at (\xB,-2.16) {none};
  \end{tikzpicture}
  \caption{The four observable outcomes of Algorithm~\ref{alg:enforce}, one
  row each, read left to right through the events the reference interpreter
  records. $R$ and $S$ are the ordered preconditions and postconditions; when
  a check fails, the monitor returns the declared error of the first clause
  that fails. Red dashed paths are these contract rejections, and the black
  dashed path is a provider error, which skips $S$. The provider is called at
  most once, and never after a failed precondition. Blame is recorded in the
  trace, not in the WIT result.}
  \Description{A grid with one row per outcome and columns for checking R, calling P(a), checking S, the monitor's return value, and blame. Caller violation: R fails, P is not called, and the monitor returns err(e_R) along a red dashed path; blame is the caller. Provider error: R passes, P returns err(e), S is skipped along a dashed path, and the monitor returns err(e); no blame. Postcondition violation: R passes, P returns ok(v), S fails, and the monitor returns err(e_S) along a red dashed path; blame is the successful result. Success: R passes, P returns ok(v), S passes, and the monitor returns ok(v); no blame.}
  \label{fig:traces}
\end{figure*}

Figure~\ref{fig:traces} records the four observable trace classes of Algorithm~\ref{alg:enforce}; \suppapp{B} gives each exact event sequence.

\subsection{Compilation Pipeline}
\label{sec:compiler}

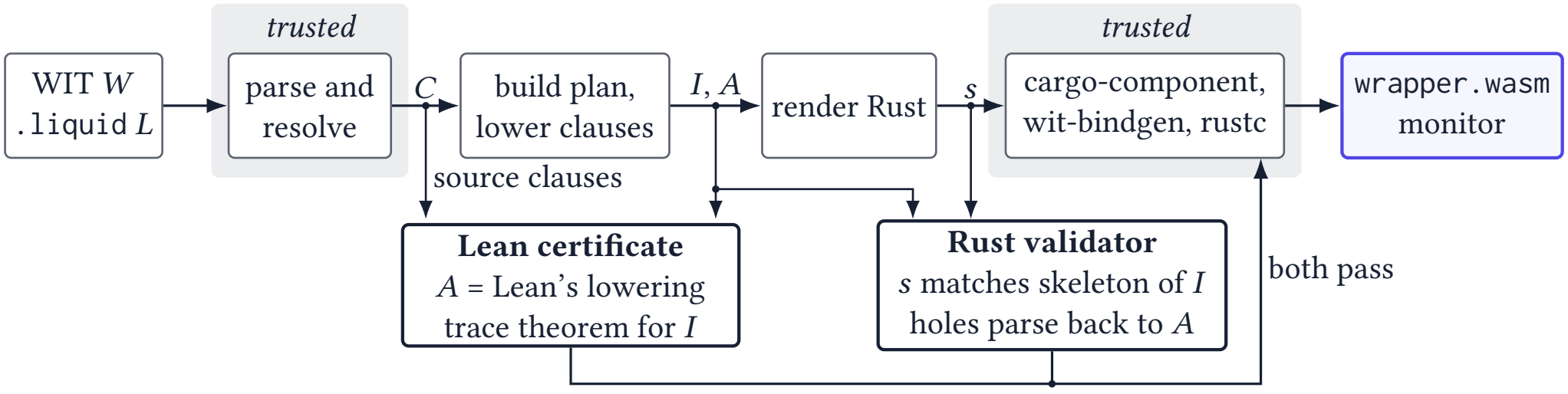
\begin{figure*}[t]
  \centering
  \begin{tikzpicture}[x=1cm,y=1cm]
    \fill[fig/trusted] (1.75,-0.62) rectangle (3.45,0.88);
    \fill[fig/trusted] (8.45,-0.62) rectangle (11.15,0.88);
    \node[fig/label,font=\footnotesize\itshape] at (2.6,0.69) {trusted};
    \node[fig/label,font=\footnotesize\itshape] at (9.8,0.69) {trusted};
    \node[fig/stage,minimum width=13mm] (in) at (0.65,0) {WIT $W$\\\texttt{.liquid} $L$};
    \node[fig/stage,minimum width=14mm] (fe) at (2.6,0) {parse and\\resolve};
    \node[fig/stage,minimum width=18mm] (plan) at (4.8,0) {build plan,\\lower clauses};
    \node[fig/stage,minimum width=15mm] (emit) at (7.25,0) {render Rust};
    \node[fig/stage,minimum width=24mm] (cc) at (9.8,0) {cargo-component,\\wit-bindgen, rustc};
    \node[fig/output,minimum width=19mm] (out) at (12.45,0) {\texttt{wrapper.wasm}\\monitor};
    \draw[fig/call] (in.east) -- (fe.west);
    \draw[fig/call] (fe.east) -- node[fig/label,above]{$C$} (plan.west);
    \draw[fig/call] (plan.east) -- node[fig/label,above]{$I$, $A$} (emit.west);
    \draw[fig/call] (emit.east) -- node[fig/label,above]{$s$} (cc.west);
    \draw[fig/call] (cc.east) -- (out.west);
    \node[fig/validator,minimum width=29mm] (lean) at (4.85,-1.55)
      {\textbf{Lean certificate}\\$A$ = Lean's lowering\\trace theorem for $I$};
    \node[fig/validator,minimum width=30mm] (rust) at (9.0,-1.55)
      {\textbf{Rust validator}\\$s$ matches skeleton of $I$\\holes parse back to $A$};
    \foreach \p in {(3.6,0),(6.1,0),(8.3,0),(6.1,-0.72)} {\fill[lwInk] \p circle (0.9pt);}
    \draw[fig/data] (3.6,0) -- node[fig/label,right,pos=0.62]{source clauses} (3.6,-0.98);
    \draw[fig/data] (6.1,0) -- (6.1,-0.98);
    \draw[fig/data] (6.1,-0.72) -| (7.8,-0.98);
    \draw[fig/data] (8.3,0) -- (8.3,-0.98);
    \fill[lwInk] (9.0,-2.4) circle (0.9pt);
    \draw[draw=lwInk,line width=0.6pt] (rust.south) -- (9.0,-2.4);
    \draw[fig/call] (lean.south) |- (10.8,-2.4) -- node[fig/label,right]{both pass} (10.8,-0.45);
  \end{tikzpicture}
  \caption{The compiler pipeline. Arrows carry the resolved contract $C$, the
  enforcement plan $I$, its lowered predicate trees $A$, and the Rust source
  $s$. Before cargo-component runs, Lean checks $A$ against its own lowering of
  the encoded clauses and instantiates the trace theorem for $I$, and the Rust
  validator matches $s$ against a skeleton rendered independently from $I$.
  Shaded stages and the encoding into Lean are trusted;
  Table~\ref{tab:validation} lists what each validation layer still trusts.}
  \Description{Six stages left to right: WIT W and .liquid L, parse and resolve, build plan and lower clauses, render Rust, cargo-component with wit-bindgen and rustc, and the wrapper.wasm monitor. Arrows carry C, then I and A, then s. The front end and the component toolchain are shaded as trusted. Below, a Lean certificate reads the source clauses and I and A; a Rust validator reads I, A and s. Lines from both validators join into one arrow labeled both pass that enters cargo-component.}
  \label{fig:pipeline}
\end{figure*}

Figure~\ref{fig:pipeline} shows the compiler driver. The Racket frontend parses WIT and the \liquidfile contract independently, resolves and type-checks the contract, and constructs the enforcement plan. Predicates lower to one shared tree that makes Boolean desugaring, byte-list length, successful-result access, and unsigned widening explicit. Rust rendering and Lean certificate generation consume that tree, and the plan and source pass the checks of Section~\ref{sec:validation} before the component backend runs.

The Rust emitter renders deterministic monitor code that calls wit-bindgen's imported interface. The artifact driver creates an isolated crate, copies the authoritative WIT, pins the direct Rust runtime dependency, invokes cargo-component, and returns the Component Model monitor. Rust source and the crate are compiler-owned intermediates. Reusing cargo-component and wit-bindgen leaves canonical ABI lowering and component encoding in the trusted toolchain instead of introducing a second implementation~\cite{cargocomponent}.

The \texttt{raco liquidwasm compile} command performs all source-to-component work, but its output still imports the provider interface by design. A host may satisfy that import dynamically, or \texttt{wac plug} may connect the monitor and provider ahead of time. That final step is component linking, not another Rust compilation.

\section{Assurance Evidence and Boundary}
\label{sec:validation}

The assurance stack connects each contract to generated Rust without claiming an end-to-end verified compiler. Table~\ref{tab:validation} summarizes the layers and their trusted boundaries. The experience is also evidence about the layers themselves: they confirmed the simple emitter, while adversarial review found consequential defects in a checker and in later applicability instruments (Section~\ref{sec:lessons}).

\subsection{Formal Model and Per-Contract Checks}

The Lean development models typed source and lowered predicate syntax and proves that lowering preserves evaluation:
\begin{equation}
  \operatorname{eval}_{L}(\operatorname{lower}(p),\rho)
  = \operatorname{eval}_{S}(p,\rho).
  \label{eq:adequacy}
\end{equation}
The theorem covers the core grammar and Boolean desugaring after successful-result branch selection. Result guards normalize under the phase convention that postconditions run only on provider success. The adequacy theorem does not prove Rust result discrimination; the generated-source validator checks that distinction. A result-free syntax prevents preconditions from inspecting a result. Comparisons contain no arithmetic, and every supported unsigned WIT value widens losslessly into the modeled \texttt{u128} domain.

The abstract monitor evaluates ordered clauses around a total modeled provider. Lean proves that exactly one of four trace classes occurs and derives zero-or-one provider invocation, original-argument preservation, provider-error pass-through without postcondition checks, one final return, and transparency for accepted outcomes. The model excludes traps, divergence, mutation, and provider effects.

For each contract, the compiler emits typed source predicates, their shared lowered trees, the resolved error variant, the ordered clauses, and a concrete monitor plan. Lean independently lowers each encoded source predicate and checks equality with the emitted tree, then instantiates the abstract trace theorem. This certificate checks predicate lowering and plan well-formedness, not plan construction: clause membership, order, and error tags still rely on the Racket-to-Lean encoder. \suppapp{D} states the theorems and axiom boundary.

\subsection{Generated-Source Validation}

Before cargo-component runs, a separate validator compares the emitted Rust with a skeleton rendered independently from the plan. The skeleton fixes imports, signature, clause order and error returns, one provider call with the original arguments, result discrimination, provider-error arms, and the final return. Only predicate expressions remain as holes. A restricted parser reads each hole and compares its normalized tree with the normalized lowered predicate. Extra statements, calls, early returns, reordered clauses, altered error arms, and changes outside the holes are rejected.

Seventeen handwritten mutations first pin these obligations down. A systematic campaign then applies 7{,}076 source- and plan-side mutations across ten selected contracts. All 6{,}953 must-reject mutants failed validation, including 42 malformed plans rejected by the shared lowering routine. The campaign includes 825 edits to predicates or their guards and 481 must-reject plan-side perturbations. The validator accepts all 77 permitted in-hole changes. The campaign also records 46 cases classified as equivalent without asserting their verdicts. It exercises the validator directly and does not compile the mutants. In 36 cases it changes the contract's clause list while preserving the plan's ordered pre/post lists. The Rust validator accepts all 36 because it reads the plan lists. In the compiler, the Racket certificate generator also filters the contract clauses by phase and requires each resulting list to equal the corresponding plan list.

The skeleton duplicates identifier-mangling and type-naming rules from the emitter, and both consumers read the same plan. Shared errors in those inputs or rules remain possible. This is source-level structural validation, not a proof of Rust semantics or finalized component bytes.

\begin{table*}[t]
  \centering
  \caption{Validation layers and what each still trusts. \emph{Proof} rows are
  checked by Lean; the source \emph{check} runs on every emitted monitor before
  the component backend; \emph{test} rows are finite component executions.}
  \label{tab:validation}
  \small
  \begin{tabularx}{\textwidth}{@{}L{1.05}lL{1.0}L{0.95}@{}}
    \toprule
    Bridge & Kind & Evidence & Still trusted \\
    \midrule
    Typed source predicate $\to$ lowered tree & \evkind{proof}
      & Lean adequacy theorem & Racket source encoding \\
    \addlinespace[3pt]
    Source clauses $\to$ abstract monitor trace & \evkind{proof}
      & Lean trace and transparency theorems & Total modeled provider; no traps or effects \\
    \addlinespace[3pt]
    Concrete Lean plan $\to$ legal monitor trace & \evkind{proof}
      & Per-contract plan certificate & Racket-to-Lean encoder \\
    \addlinespace[3pt]
    Checked plan $\to$ emitted Rust source & \evkind{check}
      & Independently rendered skeleton; restricted predicate parser
      & Parser, shared naming rules, Rust semantics \\
    \addlinespace[3pt]
    Rust source $\to$ component execution & \evkind{test}
      & Pinned toolchain and \ComponentCases scenarios & Toolchain, canonical ABI, finalized bytes \\
    \bottomrule
  \end{tabularx}
\end{table*}

\subsection{Established Correspondence}

For every encoded plan and total modeled provider, Lean proves one legal trace and, for accepted outcomes, exactly one call with the original arguments and the provider's WIT-shaped result. The source validator requires the emitted Rust to match that plan through a restricted generated syntax. Together, the layers establish correspondence through the generated-Rust boundary, subject to the trusted encoders, parser, naming rules, and Rust semantics listed in Table~\ref{tab:validation}.

Rust compilation, wit-bindgen, cargo-component, \texttt{wac}, canonical ABI lowering, Wasmtime, and correspondence to finalized bytes remain outside the theorem and are exercised only by finite component tests. The component backend runs only after both the Lean check and source validator accept (Figure~\ref{fig:pipeline}).

\section{Evaluation}
\label{sec:evaluation}

We evaluate six questions:
\begin{description}[leftmargin=1.05cm,labelwidth=0.9cm,style=nextline]
  \item[E1] Does generated enforcement agree with the executable reference
             semantics for the supported contract subset?
  \item[E2] Can the same monitor guard a provider produced by a
             different source-language toolchain?
  \item[E3] Do independently generated monitors preserve their enforcement
             behavior when composed sequentially?
  \item[E4] How do call, instantiation, and memory costs scale with payload
             size and chain depth?
  \item[E5] Can an interface owner apply the supported fragment to a credible
             deployment scenario without changing the language?
  \item[E6] What fraction of published host and application WIT functions
             fits the frozen fragment unchanged, what blocks the rest, and
             what do hosts do with a rejection returned through an existing
             error channel?
             (The contract language and WIT frontend were frozen on September 16, 2026, a week before the first corpus was pinned; no later change touches the accepted language.)
\end{description}

E1--E5 test feasibility on owner-designed fixtures; E6 tests applicability to published interfaces.

\subsection{Experimental Setup}

The canonical release gate uses Racket~9.1, Lean~4.28.0, Rust/Cargo~1.96.0,
cargo-component~0.21.1, wac-cli~0.11.0, Wasmtime~41.0.3~\cite{wasmtime}, Jco~1.34.0, and
ComponentizeJS~0.22.0. The Rust components use
\texttt{wit-bindgen-rt~=~0.44.0}. Tool versions are checked before the full gate
runs; \suppapp{E} gives the reproduction commands.

The release gate first builds the Lean project with warnings treated as errors
and runs \CompilerTests RackUnit tests. It then rebuilds generated monitor
artifacts, composes them with providers, invokes exports through Wasmtime, and
compares observations with Racket-derived oracles. Table~\ref{tab:cases} counts
\ComponentCases input/provider/policy scenarios, not raw invocations: the
byte-list and relational rows execute both handwritten and generated components,
while other rows execute one composition. Builds use isolated scratch directories.

The evaluation separates breadth from backend depth. The \GeneratedTrials
fixed-seed trials sample the supported predicate fragment (binary connectives,
a small literal set) and exercise reference semantics, lowering, and generated
predicate structure; they are not
\GeneratedTrials component executions. To bridge the tiers, a deterministic
sample renders \GeneratedComponentContracts generated contract ASTs as source,
reparses them through the real frontend, builds their monitors, composes each
with conforming and oversized-success Rust providers, and executes
\GeneratedComponentCases Wasmtime observations.

\begin{table*}[t]
  \centering
  \caption{Executed component scenarios, grouped by the question each answers.
  Parentheses give the preconditions plus postconditions in each generated
  monitor. \suppapp{C} lists every scenario's inputs and
  expected observation.}
  \label{tab:cases}
  \small
  \begin{tabularx}{\textwidth}{@{}llL{1.0}L{1.0}r@{}}
    \toprule
    & Fixture & Contract shape (clauses) & Providers and outcomes & Scenarios \\
    \midrule
    E1 & Byte list & input and output length bounded by an argument (1+1)
      & Rust: conforming, oversized success, declared error & 16 \\
       & Relational & interval input and relational result (2+3)
      & Rust: candidate success, declared decline & 12 \\
       & Generated & varied byte-list predicates and clause order (1--2 + 1--2)
      & Rust: conforming, oversized success & \GeneratedComponentCases \\
    \addlinespace
    E2 & Byte list & input and output length bounded by an argument (1+1)
      & JavaScript ES modules: conforming, oversized success & \JavaScriptCases \\
    \addlinespace
    E3 & Monitor chain & fixed cap outside an argument-relative cap (1+1 in each)
      & Rust: conforming, oversized success, declared error & \ChainCases \\
    \addlinespace
    E5 & RLE decoder & two owner-fixed input and output admission policies (1+1)
      & unchanged Rust and JavaScript artifacts; malformed input & \InterfaceOwnerCases \\
    \midrule
    \multicolumn{4}{@{}l}{Total} & \ComponentCases \\
    \bottomrule
  \end{tabularx}
\end{table*}

\subsection{E1: Agreement with the Reference Semantics}

\paragraph{Generated semantic-trial methodology.}
The property suite uses fixed seed \texttt{20260915} to generate
\GeneratedTrials well-typed contracts. Trials cover \texttt{u8}, \texttt{u16},
\texttt{u32}, \texttt{u64}, Boolean, and byte-list arguments and successful
results; equality and ordered comparisons; negation, conjunction, disjunction,
and implication; result guards and successful-result access; one to
three clauses in each enforcement phase; and provider success and error
outcomes. Contract literals are drawn from a small fixed set, conjunctions and
disjunctions are binary, and argument values include zero, small
representatives, and each width's maximum. The trials therefore exercise
width maxima after normalization, not the \texttt{u128} limit itself.

For each trial, the enforcement-plan interpreter records checks, provider calls
and returns, monitor results, and blame. A separate test-suite evaluator computes
the expected result without calling the production predicate evaluator; it is a
structurally similar reimplementation, so it guards against regressions in the
interpreter, not against a shared misreading of the language.
Every trial agrees. The suite also applies the restricted predicate and
control-flow validator to every generated Rust monitor.

\paragraph{Full-component methodology.}
The byte-list fixture supplies conforming, oversized-result, and declared-error
Rust providers. It composes each provider with both a handwritten reference
wrapper and a compiler-generated monitor. Sixteen cases cover empty and nonempty
lists, boundary limits, precondition rejection, postcondition rejection,
success, and provider-error pass-through.

The relational fixture uses a four-argument \texttt{u32} function. Two ordered
preconditions constrain the input to an interval; three postconditions constrain
the successful provider candidate relative to the lower bound, original value,
and upper bound. Twelve cases cover both precondition failures, all three
postcondition failures, boundary successes, provider decline, and first-failure
clause order. In all \RustCases original two-node cases, both handwritten and generated
components match the Racket oracle.

The generated-contract sample covers equality, ordering, negation, conjunction,
disjunction, implication, successful-result guards, and two to four ordered
clauses. Each contract passes the Lean and Rust checks and is composed with
both Rust providers; all \GeneratedComponentCases observations match the Racket
oracle and include caller violations, provider violations, and successes. The
sample is deterministic and byte-list-specific.

\paragraph{Answer to E1.}
All plan-interpreter trials agree with the separate test evaluator. Component
monitors agree with the executable Racket plan; the original fixtures also agree
with handwritten components. An independent Python reimplementation excludes production compiler and proof
code but uses the paper, fixture inputs, expected outcomes, generated contract
ASTs, and provider descriptions, reconstructing missing clause order from
expectations. It recomputes all \ComponentCases observations and agrees on every case (Section~\ref{sec:limitations}).
Of the generated contracts, only the deterministic sample passes through the
external toolchain.

\subsection{E2: Provider-Language Interoperability}

Jco componentizes two JavaScript ES-module providers for the same byte-list WIT
provider world~\cite{jco}. The build disables all WASI capabilities; inspection
of each component reports the expected interface export and no imports. The
conforming provider returns its \texttt{Uint8Array} unchanged; the violating
provider appends one byte while still returning success. Neither contains a
\tool runtime or contract-specific logic.

The generated Rust monitor is composed with both providers through \texttt{wac}.
The \JavaScriptCases scenarios replay the conforming and oversized-success
matrix through JavaScript providers, including successes and monitor-side input
and output rejections; reusing the matrix isolates provider interoperability
without adding semantic shapes. Every observation matches the Racket oracle.

\paragraph{Answer to E2.}
A single generated monitor interoperates with providers produced by Rust and
JavaScript toolchains at the same WIT boundary; the experiment covers
conforming and violating behaviors from one JavaScript toolchain. This is
structural portability: WIT carried the values across both toolchains, but it
does not make the policy portable to interfaces that lack the values and error
cases the monitor needs (Lesson~1).

\subsection{E3: Sequential Monitor Composition}

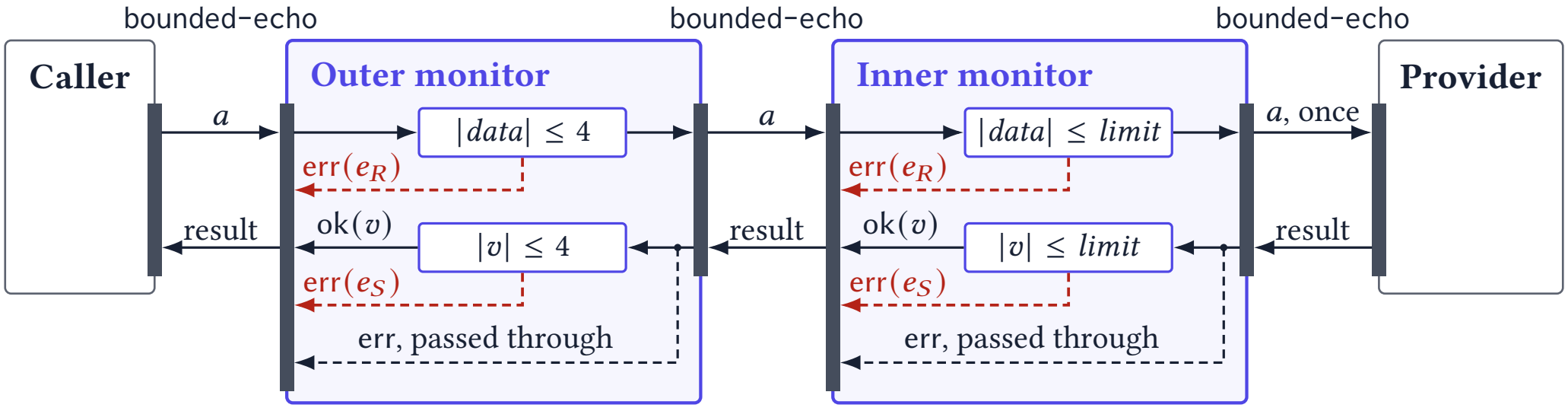
\begin{figure*}[t]
  \centering
  \begin{tikzpicture}[x=1cm,y=1cm]
    \newcommand{\lwChainMonitor}[5]{%
      \begin{scope}[shift={(#1,0)}]
        \draw[fig/monitor] (0,-1.85) rectangle (3.6,1.3);
        \node[fig/title,anchor=north west,text=lwAccent] at (0.2,1.12) {#3};
        \fill[fig/port] (-0.06,-1.75) rectangle (0.06,0.75);
        \fill[fig/port] (3.54,-0.75) rectangle (3.66,0.75);
        \node[fig/check,minimum width=18mm] (#2R) at (2.05,0.5) {#4};
        \node[fig/check,minimum width=18mm] (#2S) at (2.05,-0.5) {#5};
        \coordinate (#2split) at (3.4,-0.5);
        \draw[fig/call] (0.06,0.5) -- (#2R.west);
        \draw[fig/call] (#2R.east) -- (3.54,0.5);
        \draw[fig/call] (3.54,-0.5) -- (#2S.east);
        \fill[lwInk] (#2split) circle (0.9pt);
        \draw[fig/passerr] (#2split) |- node[fig/label,above,pos=0.75]{$\mathsf{err}$, passed through}
          (0.06,-1.5);
        \draw[fig/call] (#2S.west) -- node[fig/label,above]{$\mathsf{ok}(v)$} (0.06,-0.5);
        \draw[fig/reject] (#2R.south) |- node[fig/reject-label,above,pos=0.87]{$\mathsf{err}(e_R)$}
          (0.06,0);
        \draw[fig/reject] (#2S.south) |- node[fig/reject-label,above,pos=0.87]{$\mathsf{err}(e_S)$}
          (0.06,-1);
      \end{scope}}
    \draw[fig/comp] (0,-0.9) rectangle (1.3,1.3);
    \node[fig/title,anchor=north] at (0.65,1.12) {Caller};
    \fill[fig/port] (1.24,-0.75) rectangle (1.36,0.75);
    \draw[fig/comp] (11.95,-0.9) rectangle (13.55,1.3);
    \node[fig/title,anchor=north] at (12.75,1.12) {Provider};
    \fill[fig/port] (11.89,-0.75) rectangle (12.01,0.75);
    \lwChainMonitor{2.45}{o}{Outer monitor}{$|\mathit{data}|\le 4$}{$|v|\le 4$}
    \lwChainMonitor{7.2}{i}{Inner monitor}{$|\mathit{data}|\le\mathit{limit}$}{$|v|\le\mathit{limit}$}
    \foreach \x in {1.875,6.625,11.375} {\node[fig/id] at (\x,1.5) {bounded-echo};}
    \draw[fig/call] (1.36,0.5) -- node[fig/label,above]{$a$} (2.39,0.5);
    \draw[fig/call] (2.39,-0.5) -- node[fig/label,above]{result} (1.36,-0.5);
    \draw[fig/call] (6.11,0.5) -- node[fig/label,above]{$a$} (7.14,0.5);
    \draw[fig/call] (7.14,-0.5) -- node[fig/label,above]{result} (6.11,-0.5);
    \draw[fig/call] (10.86,0.5) -- node[fig/label,above]{$a$, once} (11.89,0.5);
    \draw[fig/call] (11.89,-0.5) -- node[fig/label,above]{result} (10.86,-0.5);
  \end{tikzpicture}
  \caption{Two generated monitors in sequence; every port carries
  \texttt{bounded-echo}. The outer monitor enforces a fixed four-byte cap and
  the inner one enforces the caller's \textit{limit}. Both contracts report
  the same error cases $e_R$ and $e_S$. Each monitor passes errors from
  downstream through unchanged, so provider errors skip both postcondition
  checks and the inner monitor's rejections skip the outer one's.}
  \Description{Four boxes left to right: caller, outer monitor, inner monitor, and provider, joined at ports labeled bounded-echo. Arguments a pass through the outer check that data is at most 4 bytes and the inner check that data is at most limit bytes, then reach the provider once. Each monitor checks a successful value v against its own bound on the way back. Failed checks return e_R or e_S along red dashed paths. Every error from downstream bypasses the monitor's postcondition along a dashed path.}
  \label{fig:composition}
\end{figure*}

The composition experiment connects two independently generated monitors around
the byte-list provider, as shown in Figure~\ref{fig:composition}. The inner
contract bounds input and successful output length by the caller-provided limit.
The outer contract independently imposes a fixed four-byte cap. Both monitors
import and export the same WIT interface; no adapter or additional contract form
is introduced. Composition follows directly from Algorithm~\ref{alg:enforce}: the
outer monitor treats the inner monitor as its provider, so an inner contract
rejection reaches the outer monitor as an ordinary declared error and skips the
outer postconditions.

The \ChainCases cases include three successes and one case for each distinct
failure locus: outer precondition, inner precondition, inner postcondition, outer
postcondition, and declared provider error. For example, an oversized-result
provider given four bytes and limit four violates the inner postcondition. Given
four bytes and limit five, the five-byte provider result passes the inner monitor
but violates the outer fixed cap. The observable WIT error case is the same;
nested executable traces identify which monitor rejected the value.
All final three-node component observations match the nested Racket oracle.
Declared provider errors pass through both monitors without postcondition checks
or replacement.

\paragraph{Answer to E3.}
For this sequential topology, independently meaningful generated monitors retain
their enforcement behavior when composed; Lesson~3 (Section~\ref{sec:lessons})
discusses untested topologies.

\subsection{E4: Interposition Cost}

\paragraph{Methodology.}
A Rust host embeds Wasmtime~41.0.3 (default configuration). On the success
path, it calls \texttt{bounded-echo(data, len(data))} through chains of 0 to 8
monitors. Every monitor is the same request-relative contract of
Figure~\ref{fig:language-ir}, whose checks compare two lengths and so take
constant time; a chain of depth $n$ plugs $n$ instances of the compiled monitor
in front of the Rust provider with \texttt{wac}, each with its own linear memory.
The payload sweep times depths 0--2 at 0~B to 1~MiB; the depth sweep times
depths 0, 1, 2, 4, and 8 at 3~B and 64~KiB. For each size we instantiate fresh
components, verify the echo, and warm up each variant. One timing sample is
the elapsed time for a batch of calls divided by the number of calls.
Each round times one batch per variant, rotating the order so each variant
occupies each position equally. A separate sweep
times instantiation from a pre-linked component and sums the logical sizes of
all core linear memories. Each sweep ran in three separate processes on one
Apple M4 Pro under macOS~26.4.1 within an eleven-minute window. Each run
started with a one-minute load average below 4.
The timed host binary was built with \texttt{rustc}~1.97.1, not the release
gate's Rust~1.96.0. The artifact retains every round, its order, and the load
at start and end.

\begin{figure}[t]
  \centering
  \begin{tikzpicture}
    \begin{groupplot}[
        group style={group size=2 by 1,horizontal sep=1.9cm},
        width=0.46\linewidth,height=4.7cm,
        xmode=log,ymode=log,log basis x=2,
        tick label style={font=\footnotesize,text=lwInk},
        label style={font=\footnotesize,text=lwInk},
        title style={font=\footnotesize,text=lwInk,yshift=-0.8ex},
        axis line style={lwInk!70,line width=0.4pt},
        tick style={lwInk!70,line width=0.4pt},
        xtick pos=bottom,ytick pos=left,
        xminorticks=false,yminorticks=false,
        major grid style={lwRule!60,line width=0.3pt},
        ymajorgrids,
        every axis plot/.append style={line width=0.8pt,mark size=1.6pt,mark options={solid}},
      ]
      \nextgroupplot[
          title={(a) Payload size, 0--2 monitors},
          xlabel={Payload},ylabel={Median time per call},
          xmin=11,xmax=1.5e6,ymin=60,ymax=3e6,
          xtick={16,256,4096,65536,1048576},
          xticklabels={16\,B,256\,B,4\,KiB,64\,KiB,1\,MiB},
          ytick={100,1000,10000,100000,1000000},
          yticklabels={100\,ns,1\,$\mu$s,10\,$\mu$s,100\,$\mu$s,1\,ms},
          legend pos=north west,
          legend cell align=left,
          legend style={draw=none,fill=none,font=\footnotesize,text=lwInk,
            inner sep=1pt,row sep=-1pt},
        ]
        \addplot[lwInk,mark=o] coordinates
          {(16,129.3) (256,137.0) (4096,207.0) (65536,1901.9) (1048576,34125.6)};
        \addplot[lwAccent,mark=square*] coordinates
          {(16,189.9) (256,336.1) (4096,2270.5) (65536,34804.8) (1048576,551792.8)};
        \addplot[lwAccent,mark=triangle*,dash pattern=on 3pt off 1.5pt] coordinates
          {(16,254.7) (256,531.9) (4096,4356.5) (65536,67485.0) (1048576,1081318.7)};
        \legend{direct,1 monitor,2 monitors}

      \nextgroupplot[
          title={(b) Chain depth, cost added by the chain},
          xlabel={Monitors in chain},ylabel={Added time per call},
          xmin=0.85,xmax=9.5,ymin=30,ymax=6e5,
          xtick={1,2,4,8},xticklabels={1,2,4,8},
          ytick={100,1000,10000,100000},
          yticklabels={100\,ns,1\,$\mu$s,10\,$\mu$s,100\,$\mu$s},
        ]
        \addplot[lwAccent,mark=square*] coordinates
          {(1,32724.9) (2,65649.3) (4,131037.8) (8,262292.8)};
        \addplot[lwInk,mark=o,dash pattern=on 3pt off 1.5pt] coordinates
          {(1,56.9) (2,120.5) (4,232.1) (8,399.3)};
        \node[fig/label,anchor=west] at (axis cs:0.95,9000)
          {64\,KiB: about 33\,$\mu$s per monitor};
        \node[fig/label,anchor=west] at (axis cs:0.95,1100)
          {3\,B: about 50\,ns per monitor};
    \end{groupplot}
  \end{tikzpicture}
  \caption{E4 warm-call cost on the success path, on log--log axes. For each
  payload and depth we take the median of the three per-run medians. The
  payload-sweep medians vary by at most about 4\%
  across runs. The 3~B depth sweep is noisier: at four monitors the three
  medians are 323, 358, and 369~ns. (a)~From 4\,KiB on, monitored costs grow
  approximately linearly with payload at about 0.5\,ns per byte per
  monitor, against about 0.03\,ns per byte for the direct call. (b)~The cost
  added by the chain is the median at that depth minus the direct-call median.
  It grows approximately linearly with chain length at both payload sizes. \suppapp{E} lists every median, including 0\,B.}
  \label{fig:performance}
  \Description{Two log-log plots of warm-call cost. Panel (a) plots median time per call against payload from 16 bytes to 1 MiB for a direct call, one monitor, and two monitors. From 4 KiB the monitored lines rise approximately linearly, about 0.5 ns per byte per monitor, against about 0.03 ns per byte for the direct call. Panel (b) plots time added by chains of 1, 2, 4, and 8 monitors at 3 bytes and at 64 KiB. Both series rise approximately linearly with chain length, about 50 ns per monitor at 3 bytes and about 33 microseconds per monitor at 64 KiB.}
\end{figure}
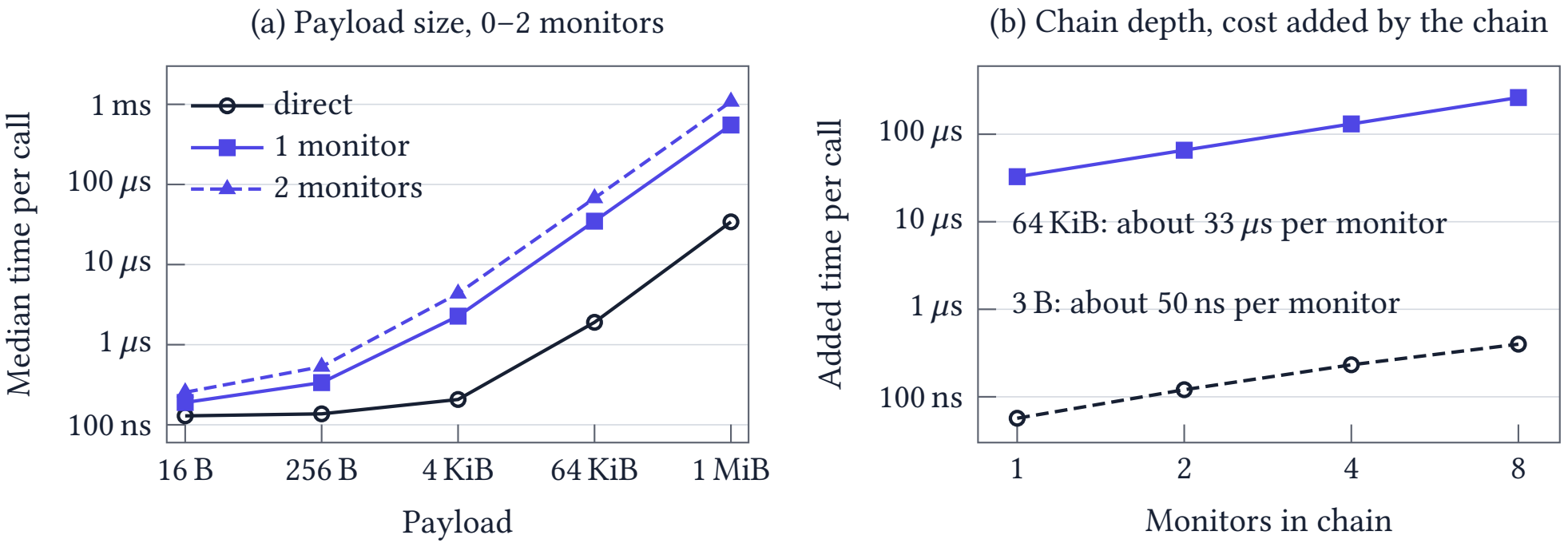

\paragraph{Results.}
For small payloads the monitor is cheap: at 3~B, the direct call takes about
125~ns and each monitor adds about 50~ns (fitted slope 49--51~ns over depths
0--8). Cost grows with payload size (Figure~\ref{fig:performance}a). The direct call
costs about 0.03~ns per byte, while each monitor adds 0.50~ns per byte, so one
monitor makes a 64~KiB call 18 times slower. For the monitored calls, linear
fits across the six payload sizes have $r^2 \ge 0.9999$. At 64~KiB, each additional monitor
up to eight adds 32.4--33.4~$\mu$s (Figure~\ref{fig:performance}b).
The length predicates take constant time. Each monitor forwards the byte list
inward and the result outward across component boundaries. Wasmtime~41's
generated adapters copy list elements in a Wasm loop, while the direct
host-to-guest path uses a native copy. The measured slope is consistent with
these transfers. We timed the complete call and did not profile individual copies.

Each monitor also adds 15.8~KB of component bytes, 55--71~KB of serialized
compiled-artifact bytes (code and metadata, measured by
\texttt{Component::serialize().len()}), and 7.2--7.7~$\mu$s of instantiation
on top of 6~$\mu$s for the provider alone. Initial logical linear memory grows
by exactly 1{,}114{,}112 bytes (17 pages) per monitor. After a 64~KiB call,
the total grows by one page for the direct call and a further two pages for
each monitor in the chain. The logged monitor builds took 2.03--9.32~s.
The eight \texttt{wac plug} steps for this chain took 22--25~ms each,
including launcher timing overhead.

\paragraph{Answer to E4.}
Interposition is inexpensive for small arguments, about 50~ns and 1~MiB of
linear memory per monitor, but its per-call cost is proportional to the bytes
that cross the extra boundaries, about 0.5~ns per byte per monitor under
Wasmtime~41. At 64~KiB, this size-dependent cost dominates the time added
by each monitor. These figures come from one machine, one runtime version,
one provider language, and one constant-time contract.

\subsection{E5: Interface-Owner Deployment Case}

We model an interface owner publishing an RLE-decoder plugin boundary. The WIT
operation accepts only encoded bytes and returns either decoded bytes or one of
three payload-free cases: \texttt{input-admission-exceeded},
\texttt{output-admission-exceeded}, or \texttt{malformed-encoding}. Callers and
providers cannot select policy thresholds. Instead, a strict owner contract
admits at most two encoded bytes and three successful output bytes, while a
relaxed contract admits four and six. Both preserve the same WIT operation and
use no new language feature.

The successful-output check constrains what the monitor returns; it does not
prevent allocation inside the provider. Both providers expand count--value
pairs and reject odd-length encodings, and neither checks the owner policy.
The Rust decoder is author-developed. The JavaScript adapter uses the independently authored
\texttt{fast-rle} decoding loop (version 0.1.0). The runner builds each
provider once and composes both policy monitors with those same files, checking
that the provider binaries are byte-identical before and after execution.

\begin{table}[t]
  \centering
  \caption{Illustrative policy placements for the RLE-decoder boundary,
  assuming provider-local policies are compiled into each provider and host
  middleware targets one embedder.}
  \label{tab:enforcement-loci}
  \small
  \begin{tabular}{@{}llC{2.35cm}C{1.8cm}C{2.1cm}@{}}
    \toprule
    Locus & Policy owner & Providers unchanged by a policy update
      & Not tied to one embedder & Guards application WIT functions \\
    \midrule
    Provider local & Each provider & \xmark & \cmark & \cmark \\
    Host middleware & Embedding host & \cmark & \xmark & \cmark \\
    Proxy-Wasm & Proxy plugin & \cmark & \cmark & \xmark \\
    WIT monitor & Interface owner & \cmark & \cmark & \cmark$^{\dagger}$ \\
    \bottomrule
    \multicolumn{5}{@{}l}{\footnotesize $^{\dagger}$Only functions in the
      supported fragment; E6 finds none in the published corpus.}
  \end{tabular}
\end{table}

The \InterfaceOwnerCases Wasmtime observations include four strict-to-relaxed
policy pairs across both providers: two inputs rejected before invocation under
the strict policy succeed under the relaxed policy, and two successful provider
values rejected at output admission under the strict policy succeed under the
relaxed policy. Two baseline successes and two malformed-input provider errors
complete the matrix. Every observation matches the Racket oracle.

Table~\ref{tab:enforcement-loci} compares policy loci. Provider-local validation
and host middleware can express the same predicates; the difference is where
the policy lives and who can change it. The experiment demonstrates this
placement and monitor-only policy evolution, not greater expressiveness.

\paragraph{Answer to E5.}
The supported fragment fits one coherent interface-owner scenario without
language expansion. Two owner-fixed policy versions mediate Rust and JavaScript
providers without rebuilding either provider, and one executed decoding loop is
independently authored.

\subsection{E6: Published-WIT Applicability}

\paragraph{Two populations.}
The census classifies two dated, commit-pinned populations separately. The \emph{host and capability} stratum is the WIT that platforms publish for guests to import: on September 23, 2026, we pinned 19 standalone WASI proposal repositories, the WASI umbrella repository, and the published WIT trees of wasmCloud and Fermyon Spin (\CensusRepositories pins of 21 distinct repositories; one was renamed). That population is resource-centric by WASI's capability design~\cite{wasidesign}, so a zero there could be expected. The \emph{application} stratum targets \tool's motivating case directly: WIT in which one application defines the contract with the components that extend it. On October 13, 2026, we pinned 14 repositories that meet six criteria fixed in the manifest: the WIT is one application's extension contract with at least one guest export; it is first-party; it is neither WASI nor a general compute platform's capability API; examples, tests, and vendored copies are excluded as before; the repository is public, unarchived, not a fork, and has at least 500 stars; and no candidate is excluded for its outcome. The included applications are the Zed editor, the Grafbase gateway, Microsoft Wassette, Veloren, SurrealDB, ZeroClaw, Pumpkin, Lix, Atomic Server, Cloudflare Forge, Ambient, lla, Mydia, and OmniEdge; the manifest records each pin and 15 named rejected candidates with reasons, among them OpenModelica, first included and later excluded because its WIT copies the FMI standard's package (\suppapp{F}). Two (Ambient, OmniEdge) fail to parse and are reported, not repaired.

For the host stratum, the path rule keeps 148 of 764 discovered WIT files (vendored, generated, test, example, template, and umbrella-snapshot copies are excluded; 39 first-party Spin files stored under a dependency directory are retained by a recorded override), and content deduplication leaves 145 canonical files in 47 package directories. One package, \texttt{wasi-sql}, fails to parse because it writes \texttt{float64} for \texttt{f64}. The umbrella repository's WASI~0.3.1 snapshot (130 functions) and eight proposal repositories pinned after the corpus was fixed (279 functions) are classified as supplementary rows. \suppapp{F} gives every pin, count, and rule.

\paragraph{Classifier.}
A separate Rust classifier uses locked \texttt{wit-parser}~0.258.0 with all feature gates active and visits every function of every named interface. Application WIT often declares guest callbacks directly in a world, so for that stratum an auxiliary driver applies the same classification function, unchanged, to world-level functions and records whether each function is exported only, imported only, or used in both directions across worlds. The classifier checks supported value types, a \texttt{result<T,E>} with a named payload-free error variant, a transparent monitor world, and the absence of resources and async (\suppapp{F.2}). These are necessary conditions. The frontend also restricts annotations, package versions, and the number of functions per interface. Obstruction labels overlap and describe outermost types, so their counts are lower bounds; a near-fit has the required result and error form and needs only more value types. A model given the aggregate counts but no per-function classifier labels agreed on the primary blocker for all 47 reviewed host functions and the exact obstruction set for 45. Its instructions disclosed that all host functions failed admission (\suppapp{F.6}).

\begin{figure}[t]
  \centering
  \begin{tikzpicture}[x=1cm,y=1cm,
      key/.style={minimum width=3mm,minimum height=2.2mm,inner sep=0pt,draw=none}]
    \def\lwCx{3.1}
    \def\lwCw{7.0}
    \newcommand{\lwCensusBar}[6]{%
      \pgfmathsetmacro{\lwCt}{#3+#4+#5}%
      \pgfmathsetmacro{\lwCa}{\lwCx+\lwCw*#3/\lwCt}%
      \pgfmathsetmacro{\lwCb}{\lwCa+\lwCw*#4/\lwCt}%
      \pgfmathsetmacro{\lwCc}{\lwCx+\lwCw}%
      \node[fig/label,anchor=west,align=left] at (0,#1) {#2};
      \ifnum#3>0
        \fill[lwAccent] (\lwCx,#1-0.2) rectangle (\lwCa,#1+0.2);
      \fi
      \ifnum#4>0
        \fill[lwAccent!45] (\lwCa,#1-0.2) rectangle (\lwCb,#1+0.2);
        \draw[white,line width=0.6pt] (\lwCa,#1-0.2) -- (\lwCa,#1+0.2);
      \fi
      \fill[lwInk!12] (\lwCb,#1-0.2) rectangle (\lwCc,#1+0.2);
      \draw[white,line width=0.6pt] (\lwCb,#1-0.2) -- (\lwCb,#1+0.2);
      \node[fig/label,anchor=west] at (\lwCc+0.08,#1) {#6};
    }
    \node[fig/head,anchor=west] at (0,0.55) {Host and capability WIT};
    \lwCensusBar{0}{All versions}{11}{143}{484}{11 / 143 / 484}
    \lwCensusBar{-0.55}{Latest per family}{0}{69}{362}{0 / 69 / 362}
    \node[fig/head,anchor=west] at (0,-1.15) {Application WIT};
    \lwCensusBar{-1.7}{All functions}{5}{52}{3140}{5 / 52 / 3,140}
    \lwCensusBar{-2.25}{Export-only callbacks}{0}{0}{373}{0 / 0 / 373}
    \node[key,fill=lwAccent,anchor=west] (s1) at (0,-2.95) {};
    \node[fig/label,anchor=west] (k1) at ([xshift=0.04cm]s1.east) {value-level features};
    \node[key,fill=lwAccent!45,anchor=west] (s2) at ([xshift=0.4cm]k1.east) {};
    \node[fig/label,anchor=west] (k2) at ([xshift=0.04cm]s2.east) {also resources and async};
    \node[key,fill=lwInk!12,anchor=west] (s3) at ([xshift=0.4cm]k2.east) {};
    \node[fig/label,anchor=west] (k3) at ([xshift=0.04cm]s3.east) {error/result mismatch};
  \end{tikzpicture}
  \caption{Cumulative relaxation of \tool's admission rule. No function in the pinned census fits the frozen rule. Each bar is normalized to its own total. Value-level relaxation accepts any world shape, enum errors, aliases, signed integers, strings, lists, other value types, and unit-success results. The next step also accepts resources and async. Every step retains the requirement for a \texttt{result<T,E>} with payload-free errors. Gray combines missing result channels with error types our design cannot construct. The 11 value-level host fits are legacy \texttt{fermyon:spin} functions. The 5 application fits are ZeroClaw host imports. Of 373 export-only callbacks, 278 already have string or payload-bearing result errors and 95 have no result channel.}
  \label{fig:census}
  \Description{Four horizontal stacked bars normalized to their own totals. Categories are value-level fits, further resource/async fits, and exclusions under the retained error/result requirement. Host all versions: 11, 143, 484. Latest host families: 0, 69, 362. Application all functions: 5, 52, 3140. Export-only callbacks: 0, 0, 373; 278 have payload-bearing result errors and 95 have no result channel.}
\end{figure}
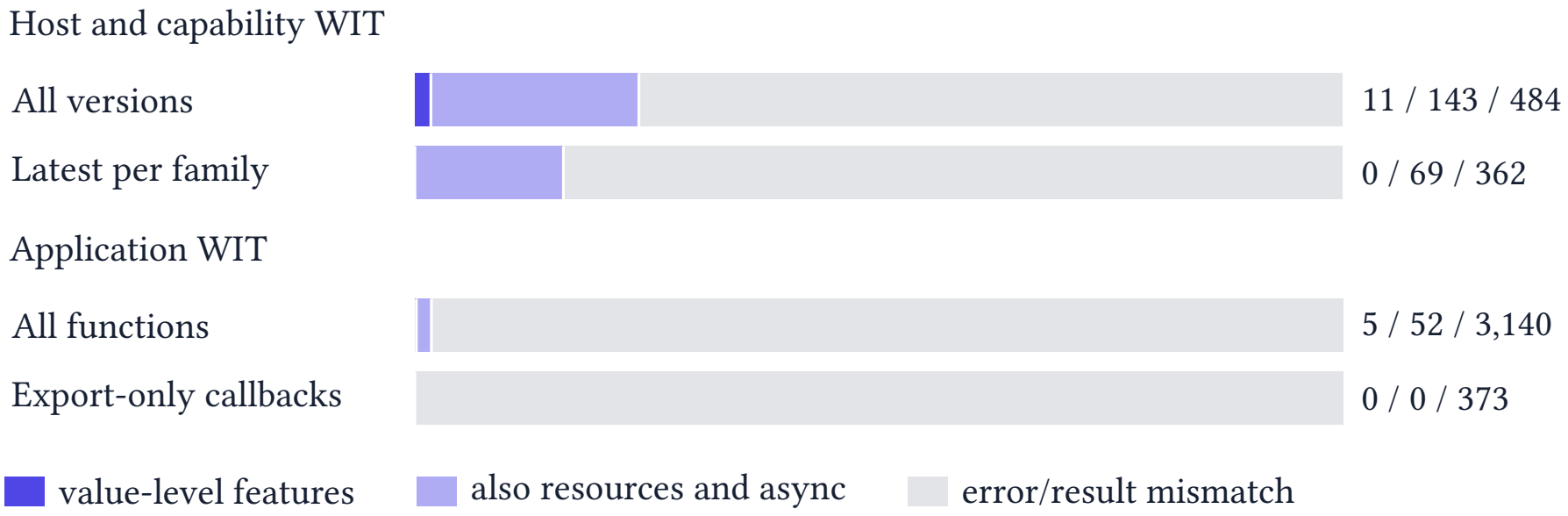

\paragraph{Results.}
Neither stratum contains an admitted function or a near-fit, with or without the world-shape condition. The host stratum has \CensusPackages versioned packages, \CensusInterfaces named interfaces, and \CensusFunctions functions; the application stratum has 34 package versions and 3{,}197 functions (2{,}888 in named interfaces and 309 declared in worlds): 373 export-only callbacks, 2{,}807 import-only functions, and 17 in Wassette interfaces that its worlds both export and import. Figure~\ref{fig:census} relaxes the admission rule cumulatively: ignoring world shape, then accepting enum errors, aliases and \texttt{use} imports, signed integers, strings, arbitrary lists, all remaining value types, and unit-success results. Value-level relaxation admits 11 host functions, all in the superseded, unversioned \texttt{fermyon:spin} package, and five application functions, all ZeroClaw host imports with enum errors behind an unstable feature gate. Also accepting resources and async raises the counts to 154 and 57. Every step retains the payload-free error requirement; the ladder does not evaluate constructing existing error payloads.

An owner's monitor could guard an exported callback. None of the 373 export-only callbacks or 17 bidirectional functions fits at any step of this ladder. Among the export-only callbacks, none of the 278 that return a \texttt{result} uses a payload-free error variant: 177 use a bare \texttt{string} and the rest named payload-carrying types; the other 95 return no result. Fourteen of the 17 bidirectional functions also return a result with a named error. The other three have no result channel. These 292 functions already have failure channels. Their exclusion reflects our restriction to payload-free cases, rather than the absence of a same-signature rejection value. In the host stratum the dominant barrier is different: classified by first blocker, 555 of \CensusFunctions functions need resources or async, 47 have no \texttt{result<T,E>} return, and 36 have an unsupported error type. Among overlapping obstructions, the most frequent are resources (514), non-conforming or payload-bearing errors (406), type aliases or \texttt{use} imports (267), variants (260), strings (224), and missing result channels (198).

The zero result is invariant across package-version views. In the host stratum, stable versions only (437 functions in 28 packages), draft and release-candidate versions only (201 in 12), and the numerically latest version of each package family (431 in 29) each admit no function and yield no near-fit; so do the latest version of each application package family (1{,}522 functions) and each application repository individually. Both strata measure functions equally rather than weighting them by downloads, deployments, or calls, for which no comparable public data exists, and neither is a random sample of all published WIT.

\paragraph{Retrofit distance.}
We attempted to adapt six selected host functions covering three kinds of
signature change. The selected functions were three legacy \texttt{fermyon:spin} Redis functions from the
ladder boundary, \texttt{wasi:random} \texttt{get-random-bytes} and
\texttt{wasi:gpio} \texttt{delay-ms} (no result channel), and
\texttt{wasi:blobstore} \texttt{container-exists} (string error). Five became
admissible with signature-excerpt edits of 5--7 added and 1--12 removed WIT lines: enum or string errors
became payload-free variants with policy cases, aliases and strings became
\texttt{list<u8>}, and missing or unit results gained a value. Each received an
additional seven-line provider/wrapper harness, excluded from those counts, an
owner-style contract, and a generated monitor composed with a conforming and a
violating Rust provider; all 40 executed cases match their contracts, and an
unmonitored baseline shows each violation reaching the caller. \texttt{redis.incr}
cannot be admitted without changing its meaning, because its \texttt{s64} result
would have to become unsigned. The edits change caller-visible behavior
(infallible functions become fallible; strings lose their UTF-8 guarantee),
and the generated monitor guards one function, so every sibling function would
also have to move; that extraction work is also excluded from the line counts. The experiment also exposed a second gap between the classifier and the frontend, and a toolchain coupling that forced edited WASI interfaces to be renamed (Lesson~2).

\paragraph{Host handling of an existing-channel rejection.}
The 177 export-only callbacks with bare string errors raise a question the ladder cannot answer: if a monitor rejected through an existing \texttt{string} error, what would the host do? We probed three census hosts whose callbacks return \texttt{result<\_,string>}, the Forge code generator, the lla directory lister, and the Zed editor, at their pinned commits. A hand-written guest produces a baseline response or, for selected calls, the monitor rejection \texttt{err("policy: ...")}. Forge aborts generation on rejection, prints the message verbatim, and writes no file in the probe; a trap is reported differently. lla treats the same value three ways, depending on the caller. A rejected action fails the command and preserves the policy message inside a generic plugin error. In the unknown-action control, lla lists the available actions and rejects the name before invoking an action. A rejected batch decoration makes lla fall back to one call per entry, and when those calls are rejected too, the listing exits successfully with the plugin's fields silently empty. lla also instantiates the component afresh for every request, so a monitor cannot remember an earlier rejection in memory. Zed reports a rejected language-server command as a failed startup, with the extension's error text inside a status that also carries the extension's ordinary errors; it does not retry or fall back. Every rejection type-checks; what it means is decided by host code the interface does not describe. Three hosts do not characterize the population; the artifact retains each observation and reruns it (\texttt{make host-probes}).

\paragraph{Answer to E6.}
None of the \CensusFunctions host functions or 3{,}197 application functions fits the frozen \tool fragment unchanged. Retaining payload-free errors while relaxing value types, resources, and async still admits no guest-exported callback. Resources dominate host obstructions; payload-bearing errors dominate callback exclusions. Constructing existing error payloads would preserve more signatures but would not settle what a rejection means: in three probed hosts, the same type-correct rejection became a visible failure, a generic plugin error, extra calls, a failed language-server startup, or a silently empty field, depending on the caller.

\section{Lessons from the LiquidWasm Experience}
\label{sec:lessons}

The project yields three lessons: one about rejection representation and applicability, one about assurance instruments, and one about the physical cost of independent deployment. Each states what the evidence supports and where it stops.

\subsection{Lesson 1: Rejection Representation Determines Applicability}

A monitor that reports rejection through an ordinary return must construct a value of the unchanged result type. \tool chooses a narrower design: a WIT \texttt{result<T,E>} whose error variant contains payload-free cases selected by contract clauses. In the census, 484 of \CensusFunctions host functions remain excluded when value types, resources, and async are relaxed while this rejection requirement stays fixed. That count measures compatibility with our design; it does not show that these functions lack every usable rejection representation.

Published WIT does contain the needed shape: 12 \texttt{wasi:http/types} host functions use payload-free cases such as \texttt{forbidden}, \texttt{immutable}, and \texttt{not-supported}, and the application stratum adds 39 Grafbase and Veloren host imports of the same shape. All 51 also require resources, so none is admitted. A further 142 host functions use enum errors that a payload-free variant could replace; 11 legacy \texttt{fermyon:spin} functions are the ladder's only value-level fits. These are practical rejection representations, but their presence alone does not establish how an application interprets a monitor's refusal.

Plugin callbacks expose the consequence of fixing this representation. None of the 373 export-only callbacks, drawn from 11 of the 12 parsed applications, fits at any relaxation step. Of the 278 that return \texttt{result}, 177 use a bare \texttt{string} error and the rest use named payload-carrying types; 95 have no result channel. The twelfth application has 17 bidirectional functions, also excluded at every step. A monitor could return a policy-error string through an existing \texttt{result<T,string>} without changing its signature. Constructing such payloads requires compiler support and an application convention, neither evaluated here. It need not require a new interface or ownership design.

Three questions must therefore remain separate: whether a wrapper preserves the signature, whether it can construct a rejection value, and whether callers handle that value appropriately. The host probes in E6 give three cases in which the third does not follow from the first two. Forge, lla, and Zed all accept the probe's \texttt{err("policy: ...")} as type-correct and none can tell it from an ordinary error, yet Forge fails visibly and completely, lla reports a rejected action as a plugin malfunction and silently drops a rejected decoration after falling back to per-entry calls, and Zed fails language-server startup with the rejection text. Whether that omission is acceptable depends on what the rejection was meant to achieve: blocking one call, keeping the output complete, or preventing the information from being obtained another way. Neither the contract nor the interface records that intent. Even a declared case can be ambiguous if the provider also returns it (Section~\ref{sec:limitations}). Trapping uses a different failure convention; adding a result wrapper changes the interface. These choices should be explicit rather than grouped under ``transparent.''

The owner-designed RLE interface demonstrates the constructive side: each provider retains its original bytes when the strict policy is replaced by the relaxed policy. Only the monitor changes. Accepting every value type, alias, enum error, and unit-success result while retaining payload-free errors admits only 16 of 3{,}835 measured functions, none a guest callback. Five of six selected host functions become monitorable with signature-excerpt edits of 5--7 added and 1--12 removed WIT lines, plus seven harness lines per build and extraction from the original multi-function interface. Each successful edit changes caller-visible behavior. These findings motivate payload-aware contracts as an alternative to interface edits; the host probes show that such contracts alone would not establish how applications respond to a rejection.

\subsection{Lesson 2: Assurance Instruments Need Their Own Adversarial Tests}

The assurance stack caught no emitter or lowering defect. No commit fixes compiler, plan, or lowering behavior after a Lean check, per-contract certificate, source validator, component scenario, or mutation test failed. The independent oracle recomputed all \ComponentCases observations and agreed on its first run, after using fixture data and expectations to reconstruct missing contract details. For this straight-line emitter built from one shared plan, the layers confirmed rather than corrected the implementation.

They still changed the project in three ways. Formalization exposed a specification gap: modeling integers in a \texttt{u128} domain showed that the checker needed to reject larger literals before the emitter rendered invalid Rust. Adversarial review exposed an unsound assurance layer: the first source validator searched for fragments with regular expressions and accepted altered checks, provider calls, error arms, and early returns. Replacing it with the independently rendered skeleton added 186 lines, and the mutation campaign now tests the validator itself. Finally, the independent oracle exposed under-specified prose about clause order and nested-monitor errors.

The applicability instruments then repeated the pattern. The Rust census classifier, a second implementation of what the Racket frontend accepts, initially admitted aliases the frontend rejects; the retrofit experiment later found that feature gates and draft package versions also drift. These discrepancies do not change the zero-admission result, but make ladder counts upper bounds. A dependency-path rule also dropped first-party Spin packages until an audit restored them, raising the host corpus from 523 to \CensusFunctions functions. The retrofit work found a separate toolchain coupling: an edited WASI interface had to be renamed because the standard adapter already imports its original package.

The assurance code is larger than the emitter: 698 lines for the Rust validator, 1{,}546 lines and 58 theorems for Lean, and 464 lines for the Racket-to-Lean encoder, against a 222-line emitter. Its most durable benefit is the shared plan, which lets new checkers attach at one boundary. We would now spend less effort proving the fixed abstract control flow and more effort generating admission checks from the real frontend and mutating every checker early. An assurance instrument is part of the trusted system until it has been tested against plausible ways of being wrong.

\subsection{Lesson 3: Independent Deployment Adds Physical Boundaries}

Same-signature monitors compose sequentially without an adapter. In the evaluated three-node chain, both monitors retain their ordered checks, declared provider errors pass through both layers, and nested Racket traces and Wasmtime observations agree at every tested failure locus. This supports local composition for one linear, total, first-order setting, not a theorem about cycles, fan-out, multiple imports, resources, state, or effects. Reusing one observable error case can also hide which monitor rejected a call even when internal traces preserve that distinction.

With constant-time length predicates, each monitor adds about 0.5~ns per byte. This agrees with the extra transfers needed to carry the argument inward and the result outward in Wasmtime~41. One monitor makes a 64~KiB call 18 times slower; each also brings about 1~MiB of initial linear memory and increases the serialized compiled-artifact size. The same isolation that lets a policy artifact be replaced independently forces the extra value transfers and protects checked values from later caller mutation.

Monitors therefore suit control-plane calls with small arguments better than bulk-data paths, unless runtimes fuse chains or copy lists natively. A deployment should add a separately versioned boundary where policy ownership justifies it, not assume that modular composition is physically free.

\subsection{Implications for Interface and Tool Designers}

The three lessons give a practical sequence:
\begin{enumerate}[leftmargin=*]
  \item identify who owns the policy and whether that owner can deploy an independent artifact;
  \item choose a rejection value supported by the interface and define how callers should handle it;
  \item resolve contracts against the authoritative interface and derive admission checks from the real frontend;
  \item state the assurance boundary, then mutate the checkers as well as generated code;
  \item test unchanged external interfaces before claiming retrofit applicability; and
  \item measure the physical cost of every added component boundary.
\end{enumerate}

\tool demonstrates this sequence for a frozen first-order fragment. Resources and typestate require ownership and state reasoning. Payload-carrying errors instead require a way to construct existing error values and evaluate their meaning to callers.

\section{Related Work and Positioning}
\label{sec:related}

\subsection{Contracts and Boundary Monitoring}

Design by Contract attaches preconditions and postconditions to routines~\cite{meyer1992dbc}; component contracts distinguish syntactic, behavioral, synchronization, and quality-of-service obligations~\cite{beugnard1999contractaware}. Higher-order contracts monitor boundaries inside a shared language and assign blame precisely~\cite{findler2002contracts,dimoulas2011blame}, while multi-language semantics explain boundaries between language runtimes~\cite{matthews2007multilang}. Manifest and liquid systems connect predicates to refinement types, inference, and static discharge~\cite{greenberg2010manifest,rondon2008liquid,flanagan2006hybrid}; gradual-typing evidence shows that residual checks can dominate cost~\cite{takikawa2016dead}. \tool uses only first-order dynamic checks: it contributes neither refinement inference nor a new enforceability class.

Chaperones restrict how a wrapper can alter values~\cite{strickland2012chaperones}. JavaScript proxies intercept object operations, and proposed transparent proxies can compare equal to their targets~\cite{vancutsem2010proxies,vancutsem2013trustworthy,keil2015transparent}. Among service systems, Whip is the closest placement precedent: adapters enforce contracts between independently implemented services and assign blame~\cite{waye2017whip}. Classic execution monitors suppress unsafe actions, and edit automata may also insert actions~\cite{schneider2000enforceable,ligatti2009nonsafety}; runtime verification checks executions against formal specifications more broadly~\cite{leucker2009rv}. \tool studies one typed call. Reporting its rejection as an ordinary WIT return requires a value admitted by the existing result type.

SASI and Polymer rewrite targets to embed and compose monitors~\cite{erlingsson1999sasi,bauer2005polymer}; Jinn synthesizes dynamic FFI-usage checkers from state machines~\cite{lee2010jinn}. \tool instead emits a separate component and checks owner-chosen value relations. Lola's verified Rust monitors are the closest precedent for a specification-to-Rust pipeline with machine-checked assurance~\cite{finkbeiner2020lola}; its stream properties and Prusti-backed annotations differ from \tool's source-level validation of one WIT call.

\subsection{Interposition and Policy Placement}

Object and component middleware has long supported same-signature interception: CORBA portable interceptors observe requests and replies~\cite{narasimhan1999interceptors}, AspectJ around advice may suppress a call or replace its result~\cite{kiczales2001aspectj}, and Fractal places controllers in a component membrane~\cite{bruneton2006fractal}. CORBA already supports distributed, language-neutral interoperation, including exception reporting. The Component Model supplies typed, language-neutral imports, exports, canonical values, and composition~\cite{componentmodel,witdocumentation}; WIT's lack of exceptions makes rejection an explicit interface concern.

Existing policy systems occupy different loci. Open Policy Agent compiles Rego to core Wasm behind an OPA-specific ABI; the host supplies data and consumes the decision~\cite{opawasm}. Protovalidate supplies libraries for checking constraints on Protocol Buffers messages~\cite{protovalidate}. Smithy recommends enforcing constraint traits after input deserialization and explicitly discourages enforcing them when serializing a response~\cite{smithyconstraints}. Proxy-Wasm separates plugins from proxy hosts through a specialized callback ABI~\cite{proxywasm}. \tool puts policy directly on an existing typed application call so neither provider nor embedding host implements the checks.

WASI follows capability principles~\cite{wasidesign,miller2006robust}, and WASI-Virt composes generated adapters to virtualize or remove host-facing capabilities~\cite{wasivirt}. That work establishes Component Model interposition but changes capability exposure. Closest to \tool, Blaak and Van Cutsem automatically wrap components while preserving their interfaces, without modifying guests or runtimes, and use an embedded DSL inspired by higher-order contracts to define policies that dynamically restrict capabilities~\cite{blaak2026interposition}. Interface-preserving, language- and runtime-agnostic interposition is therefore already established as a deployment model. As described in its published abstract, that work targets least-privilege capability restriction; \tool instead compiles first-order value refinements over one application call's arguments and successful results, and asks what a rejection must look like in the unchanged interface. The census measures how often existing signatures fit \tool's rejection representation, separately from the predicates a monitor could check.

\subsection{WebAssembly Assurance and Translation Validation}

WebAssembly has a formal semantics and sound type system~\cite{haas2017wasm}. WaVe verifies runtime sandboxing and host-resource isolation~\cite{johnson2023wave}. Iris-Wasm proves functional correctness of Wasm modules interacting with unknown code~\cite{rao2023iriswasm}, and RichWasm adds ownership-aware cross-language representation~\cite{fitzgibbons2024richwasm}. \tool assumes Component Model transfer and enforces application predicates. Random differential tests have found defects in WIT binding generators~\cite{stanley2025bindings}, motivating our explicit treatment of wit-bindgen and canonical ABI lowering as trusted.

Translation validation checks each produced translation~\cite{pnueli1998translation,necula2000translation}; certifying compilers emit checkable evidence~\cite{necula1998certifying}; verified compilers such as CompCert prove compilation passes once for all inputs~\cite{leroy2009compcert}. \tool occupies a smaller point: Lean checks predicate lowering and an abstract monitor, each contract receives a plan certificate, and a restricted validator checks generated Rust structure. The result stops before Rust semantics, bindings, or finalized component bytes. The experience in Section~\ref{sec:lessons} further shows that the validators themselves require adversarial tests.

\subsection{Positioning}

The surrounding mechanisms are established: contracts, transparent wrappers, middleware interception, Component Model composition and interface-preserving component interposition~\cite{blaak2026interposition}, schema validation, and translation validation. \tool specializes that combination to value-refinement contracts whose violations use existing typed result cases. The contribution is the experience of building and measuring it: a constructive demonstration, an external census of the chosen rejection design, adversarial assurance checks, and measurements of the cost of independent deployment. It does not establish a general impossibility of retrofitting contracts to the excluded interfaces.

\section{Limitations and Threats to the Experience Claims}
\label{sec:limitations}

\paragraph{Prototype scope.}
\tool supports a small first-order subset and requires a WIT \texttt{result<T,E>} with payload-free policy-error cases. It excludes strings, records, options, aliases, resources, payload-bearing errors and variants, quantifiers, async values, protocol state, adapters, inference, and static discharge. These omissions bound the result; they do not assert that the features are unimportant, and the fragment does not cover most structures encountered in the public-WIT census.

\paragraph{Correctness boundary.}
\tool performs source-level translation validation. Section~\ref{sec:validation} and Table~\ref{tab:validation} list what remains trusted. Traps, divergence, malformed ABI values, mutation, and provider effects are outside the model.

\paragraph{Deployment and trust assumptions.}
A monitor enforces policy only on calls that composition routes through it. When an owner ships the \texttt{wac}-composed artifact, the provider is internal to it and exports only through the monitor, so callers cannot bypass the policy; when a host links monitor and provider at run time, nothing in the monitor prevents the host from linking a caller to the provider directly, and enforcement then depends on that host's configuration. Provider errors pass through unchanged, and a provider may return the same declared case that a contract clause uses (cases B14 and C8 in \suppapp{C}), so callers cannot always tell a policy rejection from a provider error. Owners who need to distinguish the two must reserve policy cases and require providers to return only the other cases. The WIT type alone cannot enforce that convention. Because the canonical ABI copies arguments between component memories, a caller cannot change a value after the monitor checks it; the monitor forwards the values it checked.

\paragraph{Internal validity.}
Component expectations execute the production plan in Racket, so frontend or plan defects may be shared. The separate test evaluator covers only the plan-interpreter trials; handwritten components cover only the original fixtures. An independent Python reimplementation excludes production compiler and proof code, but reads fixture inputs, expected outcomes, generated contract ASTs, and provider descriptions alongside the paper. It uses expectations to reconstruct missing clause order and agrees on all \ComponentCases observations; the artifact retains its protocol. This is not an expectation-blind derivation. Shared fixture errors and expectation-driven common-mode errors remain possible, as do errors in the unverified, finite oracle; mutation and cross-language tests add further checks.

\paragraph{Evaluation breadth.}
Only \GeneratedComponentContracts generated contracts, separate from the \GeneratedTrials generated trials, become components, in addition to the hand-written fixture contracts. The experiments use three owner-defined interfaces, one JavaScript componentization path, chains of identical or two distinct monitors, and one interface-owner case whose interface, policies, Rust decoder, and adapters are author-developed; only the JavaScript decoding loop is independently authored.

\paragraph{Measurement scope.}
The sweeps use one Apple M4 Pro, one Wasmtime version in its default configuration, one Rust provider, one interface, and one constant-time contract, on the success path only. Three runs per sweep, rotated orders, and a load gate reduce but do not remove machine noise; two of the three runs were back to back, and the samples are not independent. Memory figures are logical linear-memory sizes, not resident memory. The per-byte term is consistent with additional transfers through Wasmtime's adapters. The measurements do not isolate the cost of copying from other adapter work.

\paragraph{External applicability.}
The census gives reproducible denominators for two dated, defined populations, not an exhaustive registry, a random sample, or a deployment-weighted measure. The application stratum is selected by stated criteria including a popularity floor, and code search does not index every repository, so other application WIT may differ. A model relabeled a 47-function review set with individual labels withheld. Its instructions disclosed the aggregate counts and that all host functions failed admission even without the world-shape condition. Admission agreement therefore provides no independent evidence. The model agreed with all 47 primary blockers and 45 complete label sets under those conditions (\suppapp{F.6}). A blank worksheet remains available for a human audit. The host probes cover three of the 12 applications, chosen because their callbacks return string errors and their hosts build quickly; they use a hand-written stand-in rather than a generated monitor, probe one rejection text, and say nothing about how often other hosts behave alike. Conversely, the owner-designed fixtures establish feasibility under compatible interface design, not superiority over provider-local or host-specific enforcement.

\paragraph{Experience-report interpretation.}
The lessons synthesize one compiler project and should be read as falsifiable design guidance, not as a new contract calculus, enforceability class, or composition theorem. Lesson~2 rests on the project's commit history, summarized with dates in the artifact's development-history record; a project with a different emitter or a longer life could see its assurance layers catch real defects.

\paragraph{Future work.}
Structural values and payload errors, correspondence through finalized component bytes, and broader provider and runtime evaluation are direct extensions. Resources and typestate, which dominate the census, require a separate ownership design.

\section{Conclusion}
\label{sec:conclusion}

Separately deployable policy at a WIT boundary is possible, but not invisible. \tool demonstrates the constructive case: when an interface owner reserves typed policy outcomes, a same-signature component can enforce ordered preconditions and successful-result postconditions, preserve provider errors, mediate Rust and JavaScript providers, compose sequentially, and evolve without rebuilding those providers.

The census bounds this particular rejection design. None of \CensusFunctions published host functions or 3{,}197 application extension functions fits unchanged. Retaining payload-free errors while accepting value types, resources, and async still admits none of the 373 export-only callbacks, although 278 already have string or payload-bearing result errors. Five of six selected host-function excerpts became monitorable after isolation and caller-visible interface edits. Constructing existing error payloads could preserve more signatures, but in three probed hosts the same type-correct rejection was reported, turned into extra calls, caused a failed language-server startup, or was silently dropped, depending on the caller. What a rejection means must be agreed with the host; the type alone does not fix it.

Two supporting lessons qualify how to build and deploy such tooling. Assurance layers need adversarial tests because their own checkers and applicability instruments can drift even when the emitter passes every check. On Wasmtime~41 each monitor added about 50~ns to a 3-byte call. For large payloads the additional time grew by about 0.5~ns per byte per monitor. Interface owners should choose rejection representations and caller conventions together, derive admission checks from the authoritative frontend, and introduce a monitor boundary only where independent policy ownership justifies its cost.

\section*{Use of Generative AI}
A large-language-model assistant drafted parts of the implementation, proofs,
scripts, figures, and text, assisted with the manuscript audit, and performed the census relabeling
(\suppapp{F.6}).
\ifdefined\lwpreprint
The author directed this work and takes full
responsibility for the paper's claims.
\else
The authors directed this work and take full
responsibility for the paper's claims.
\fi

\bibliographystyle{ACM-Reference-Format}
\bibliography{references}


\begin{thebibliography}{46}


\ifx \showCODEN    \undefined \def \showCODEN     #1{\unskip}     \fi
\ifx \showISBNx    \undefined \def \showISBNx     #1{\unskip}     \fi
\ifx \showISBNxiii \undefined \def \showISBNxiii  #1{\unskip}     \fi
\ifx \showISSN     \undefined \def \showISSN      #1{\unskip}     \fi
\ifx \showLCCN     \undefined \def \showLCCN      #1{\unskip}     \fi
\ifx \shownote     \undefined \def \shownote      #1{#1}          \fi
\ifx \showarticletitle \undefined \def \showarticletitle #1{#1}   \fi
\ifx \showURL      \undefined \def \showURL       {\relax}        \fi
\providecommand\bibfield[2]{#2}
\providecommand\bibinfo[2]{#2}
\providecommand\natexlab[1]{#1}
\providecommand\showeprint[2][]{arXiv:#2}

\bibitem[Bauer et~al\mbox{.}(2005)]%
        {bauer2005polymer}
\bibfield{author}{\bibinfo{person}{Lujo Bauer}, \bibinfo{person}{Jay Ligatti},
  {and} \bibinfo{person}{David Walker}.} \bibinfo{year}{2005}\natexlab{}.
\newblock \showarticletitle{Composing Security Policies with {Polymer}}. In
  \bibinfo{booktitle}{\emph{Proceedings of the 2005 ACM SIGPLAN Conference on
  Programming Language Design and Implementation}}.
  \bibinfo{publisher}{Association for Computing Machinery},
  \bibinfo{address}{New York, NY, USA}, \bibinfo{pages}{305--314}.
\newblock
\href{https://doi.org/10.1145/1065010.1065047}{doi:\nolinkurl{10.1145/1065010.1065047}}


\bibitem[Beugnard et~al\mbox{.}(1999)]%
        {beugnard1999contractaware}
\bibfield{author}{\bibinfo{person}{Antoine Beugnard},
  \bibinfo{person}{Jean-Marc J{\'e}z{\'e}quel}, \bibinfo{person}{No{\"e}l
  Plouzeau}, {and} \bibinfo{person}{Damien Watkins}.}
  \bibinfo{year}{1999}\natexlab{}.
\newblock \showarticletitle{Making Components Contract Aware}.
\newblock \bibinfo{journal}{\emph{Computer}} \bibinfo{volume}{32},
  \bibinfo{number}{7} (\bibinfo{year}{1999}), \bibinfo{pages}{38--45}.
\newblock
\href{https://doi.org/10.1109/2.774917}{doi:\nolinkurl{10.1109/2.774917}}


\bibitem[Blaak and Van~Cutsem(2026)]%
        {blaak2026interposition}
\bibfield{author}{\bibinfo{person}{Olav Blaak} {and} \bibinfo{person}{Tom
  Van~Cutsem}.} \bibinfo{year}{2026}\natexlab{}.
\newblock \showarticletitle{Towards Least-Privilege {WebAssembly} Applications:
  Transparent Interposition for {WebAssembly} Components}. In
  \bibinfo{booktitle}{\emph{Companion Proceedings of the 10th International
  Conference on the Art, Science, and Engineering of Programming}}.
  \bibinfo{publisher}{Association for Computing Machinery},
  \bibinfo{address}{New York, NY, USA}, \bibinfo{pages}{14--17}.
\newblock
\href{https://doi.org/10.1145/3801119.3801125}{doi:\nolinkurl{10.1145/3801119.3801125}}


\bibitem[Bruneton et~al\mbox{.}(2006)]%
        {bruneton2006fractal}
\bibfield{author}{\bibinfo{person}{Eric Bruneton}, \bibinfo{person}{Thierry
  Coupaye}, \bibinfo{person}{Matthieu Leclercq}, \bibinfo{person}{Vivien
  Qu{\'e}ma}, {and} \bibinfo{person}{Jean-Bernard Stefani}.}
  \bibinfo{year}{2006}\natexlab{}.
\newblock \showarticletitle{The {FRACTAL} Component Model and Its Support in
  {Java}}.
\newblock \bibinfo{journal}{\emph{Software: Practice and Experience}}
  \bibinfo{volume}{36}, \bibinfo{number}{11--12} (\bibinfo{year}{2006}),
  \bibinfo{pages}{1257--1284}.
\newblock
\href{https://doi.org/10.1002/spe.767}{doi:\nolinkurl{10.1002/spe.767}}


\bibitem[{Buf Technologies}(2026)]%
        {protovalidate}
\bibfield{author}{\bibinfo{person}{{Buf Technologies}}.}
  \bibinfo{year}{2026}\natexlab{}.
\newblock \bibinfo{title}{Protovalidate: Semantic Validation for Protocol
  Buffers}.
\newblock \bibinfo{howpublished}{\url{https://protovalidate.com/about/}}.
\newblock
\newblock
\shownote{Accessed 2026-09-16}.


\bibitem[{Bytecode Alliance}(2026a)]%
        {cargocomponent}
\bibfield{author}{\bibinfo{person}{{Bytecode Alliance}}.}
  \bibinfo{year}{2026}\natexlab{a}.
\newblock \bibinfo{title}{cargo-component}.
\newblock
  \bibinfo{howpublished}{\url{https://github.com/bytecodealliance/cargo-component}}.
\newblock
\newblock
\shownote{Version 0.21.1; accessed 2026-09-26}.


\bibitem[{Bytecode Alliance}(2026b)]%
        {jco}
\bibfield{author}{\bibinfo{person}{{Bytecode Alliance}}.}
  \bibinfo{year}{2026}\natexlab{b}.
\newblock \bibinfo{title}{Jco: JavaScript Tooling for WebAssembly Components}.
\newblock
  \bibinfo{howpublished}{\url{https://github.com/bytecodealliance/jco}}.
\newblock
\newblock
\shownote{Version 1.34.0; accessed 2026-09-26}.


\bibitem[{Bytecode Alliance}(2026c)]%
        {witdocumentation}
\bibfield{author}{\bibinfo{person}{{Bytecode Alliance}}.}
  \bibinfo{year}{2026}\natexlab{c}.
\newblock \bibinfo{title}{An Overview of {WIT}}.
\newblock
  \bibinfo{howpublished}{\url{https://component-model.bytecodealliance.org/design/wit.html}}.
\newblock
\newblock
\shownote{Accessed 2026-09-16}.


\bibitem[{Bytecode Alliance}(2026d)]%
        {wasivirt}
\bibfield{author}{\bibinfo{person}{{Bytecode Alliance}}.}
  \bibinfo{year}{2026}\natexlab{d}.
\newblock \bibinfo{title}{{WASI-Virt}: Virtual Implementations of WASI APIs}.
\newblock
  \bibinfo{howpublished}{\url{https://github.com/bytecodealliance/wasi-virt}}.
\newblock
\newblock
\shownote{Accessed 2026-09-16}.


\bibitem[{Bytecode Alliance}(2026e)]%
        {wasmtime}
\bibfield{author}{\bibinfo{person}{{Bytecode Alliance}}.}
  \bibinfo{year}{2026}\natexlab{e}.
\newblock \bibinfo{title}{Wasmtime}.
\newblock
  \bibinfo{howpublished}{\url{https://github.com/bytecodealliance/wasmtime}}.
\newblock
\newblock
\shownote{Version 41.0.3; accessed 2026-09-26}.


\bibitem[Dimoulas et~al\mbox{.}(2011)]%
        {dimoulas2011blame}
\bibfield{author}{\bibinfo{person}{Christos Dimoulas},
  \bibinfo{person}{Robert~Bruce Findler}, \bibinfo{person}{Cormac Flanagan},
  {and} \bibinfo{person}{Matthias Felleisen}.} \bibinfo{year}{2011}\natexlab{}.
\newblock \showarticletitle{Correct Blame for Contracts: No More Scapegoating}.
  In \bibinfo{booktitle}{\emph{Proceedings of the 38th Annual ACM
  SIGPLAN-SIGACT Symposium on Principles of Programming Languages}}.
  \bibinfo{publisher}{Association for Computing Machinery},
  \bibinfo{address}{New York, NY, USA}, \bibinfo{pages}{215--226}.
\newblock
\href{https://doi.org/10.1145/1926385.1926410}{doi:\nolinkurl{10.1145/1926385.1926410}}


\bibitem[Erlingsson and Schneider(1999)]%
        {erlingsson1999sasi}
\bibfield{author}{\bibinfo{person}{{\'U}lfar Erlingsson} {and}
  \bibinfo{person}{Fred~B. Schneider}.} \bibinfo{year}{1999}\natexlab{}.
\newblock \showarticletitle{{SASI} Enforcement of Security Policies: A
  Retrospective}. In \bibinfo{booktitle}{\emph{Proceedings of the 1999 Workshop
  on New Security Paradigms}}. \bibinfo{publisher}{Association for Computing
  Machinery}, \bibinfo{address}{New York, NY, USA}, \bibinfo{pages}{87--95}.
\newblock
\href{https://doi.org/10.1145/335169.335201}{doi:\nolinkurl{10.1145/335169.335201}}


\bibitem[Findler and Felleisen(2002)]%
        {findler2002contracts}
\bibfield{author}{\bibinfo{person}{Robert~Bruce Findler} {and}
  \bibinfo{person}{Matthias Felleisen}.} \bibinfo{year}{2002}\natexlab{}.
\newblock \showarticletitle{Contracts for Higher-Order Functions}. In
  \bibinfo{booktitle}{\emph{Proceedings of the Seventh ACM SIGPLAN
  International Conference on Functional Programming}}.
  \bibinfo{publisher}{Association for Computing Machinery},
  \bibinfo{address}{New York, NY, USA}, \bibinfo{pages}{48--59}.
\newblock
\href{https://doi.org/10.1145/581478.581484}{doi:\nolinkurl{10.1145/581478.581484}}


\bibitem[Finkbeiner et~al\mbox{.}(2020)]%
        {finkbeiner2020lola}
\bibfield{author}{\bibinfo{person}{Bernd Finkbeiner}, \bibinfo{person}{Stefan
  Oswald}, \bibinfo{person}{Noemi Passing}, {and} \bibinfo{person}{Maximilian
  Schwenger}.} \bibinfo{year}{2020}\natexlab{}.
\newblock \showarticletitle{Verified {Rust} Monitors for {Lola}
  Specifications}. In \bibinfo{booktitle}{\emph{Runtime Verification (RV
  2020)}} \emph{(\bibinfo{series}{Lecture Notes in Computer Science},
  Vol.~\bibinfo{volume}{12399})}. \bibinfo{publisher}{Springer},
  \bibinfo{address}{Cham}, \bibinfo{pages}{431--450}.
\newblock
\href{https://doi.org/10.1007/978-3-030-60508-7_24}{doi:\nolinkurl{10.1007/978-3-030-60508-7_24}}


\bibitem[Fitzgibbons et~al\mbox{.}(2024)]%
        {fitzgibbons2024richwasm}
\bibfield{author}{\bibinfo{person}{Michael Fitzgibbons}, \bibinfo{person}{Zoe
  Paraskevopoulou}, \bibinfo{person}{Noble Mushtak}, \bibinfo{person}{Michelle
  Thalakottur}, \bibinfo{person}{Jose Sulaiman~Manzur}, {and}
  \bibinfo{person}{Amal Ahmed}.} \bibinfo{year}{2024}\natexlab{}.
\newblock \showarticletitle{{RichWasm}: Bringing Safe, Fine-Grained,
  Shared-Memory Interoperability Down to {WebAssembly}}.
\newblock \bibinfo{journal}{\emph{Proceedings of the ACM on Programming
  Languages}} \bibinfo{volume}{8}, \bibinfo{number}{PLDI}, Article
  \bibinfo{articleno}{214} (\bibinfo{year}{2024}),
  \bibinfo{numpages}{24}~pages.
\newblock
\href{https://doi.org/10.1145/3656444}{doi:\nolinkurl{10.1145/3656444}}


\bibitem[Flanagan(2006)]%
        {flanagan2006hybrid}
\bibfield{author}{\bibinfo{person}{Cormac Flanagan}.}
  \bibinfo{year}{2006}\natexlab{}.
\newblock \showarticletitle{Hybrid Type Checking}. In
  \bibinfo{booktitle}{\emph{Proceedings of the 33rd ACM SIGPLAN-SIGACT
  Symposium on Principles of Programming Languages}}.
  \bibinfo{publisher}{Association for Computing Machinery},
  \bibinfo{address}{New York, NY, USA}, \bibinfo{pages}{245--256}.
\newblock
\href{https://doi.org/10.1145/1111037.1111059}{doi:\nolinkurl{10.1145/1111037.1111059}}


\bibitem[Greenberg et~al\mbox{.}(2010)]%
        {greenberg2010manifest}
\bibfield{author}{\bibinfo{person}{Michael Greenberg},
  \bibinfo{person}{Benjamin~C. Pierce}, {and} \bibinfo{person}{Stephanie
  Weirich}.} \bibinfo{year}{2010}\natexlab{}.
\newblock \showarticletitle{Contracts Made Manifest}. In
  \bibinfo{booktitle}{\emph{Proceedings of the 37th ACM SIGPLAN-SIGACT
  Symposium on Principles of Programming Languages}}.
  \bibinfo{publisher}{Association for Computing Machinery},
  \bibinfo{address}{New York, NY, USA}, \bibinfo{pages}{353--364}.
\newblock
\href{https://doi.org/10.1145/1706299.1706341}{doi:\nolinkurl{10.1145/1706299.1706341}}


\bibitem[Haas et~al\mbox{.}(2017)]%
        {haas2017wasm}
\bibfield{author}{\bibinfo{person}{Andreas Haas}, \bibinfo{person}{Andreas
  Rossberg}, \bibinfo{person}{Derek~L. Schuff}, \bibinfo{person}{Ben~L.
  Titzer}, \bibinfo{person}{Michael Holman}, \bibinfo{person}{Dan Gohman},
  \bibinfo{person}{Luke Wagner}, \bibinfo{person}{Alon Zakai}, {and}
  \bibinfo{person}{J.~F. Bastien}.} \bibinfo{year}{2017}\natexlab{}.
\newblock \showarticletitle{Bringing the Web up to Speed with {WebAssembly}}.
  In \bibinfo{booktitle}{\emph{Proceedings of the 38th ACM SIGPLAN Conference
  on Programming Language Design and Implementation}}.
  \bibinfo{publisher}{Association for Computing Machinery},
  \bibinfo{address}{New York, NY, USA}, \bibinfo{pages}{185--200}.
\newblock
\href{https://doi.org/10.1145/3062341.3062363}{doi:\nolinkurl{10.1145/3062341.3062363}}


\bibitem[Johnson et~al\mbox{.}(2023)]%
        {johnson2023wave}
\bibfield{author}{\bibinfo{person}{Evan Johnson}, \bibinfo{person}{Evan
  Laufer}, \bibinfo{person}{Zijie Zhao}, \bibinfo{person}{Dan Gohman},
  \bibinfo{person}{Shravan Narayan}, \bibinfo{person}{Stefan Savage},
  \bibinfo{person}{Deian Stefan}, {and} \bibinfo{person}{Fraser Brown}.}
  \bibinfo{year}{2023}\natexlab{}.
\newblock \showarticletitle{{WaVe}: A Verifiably Secure {WebAssembly}
  Sandboxing Runtime}. In \bibinfo{booktitle}{\emph{2023 IEEE Symposium on
  Security and Privacy (SP)}}. \bibinfo{publisher}{IEEE}, \bibinfo{address}{Los
  Alamitos, CA, USA}, \bibinfo{pages}{2940--2955}.
\newblock
\href{https://doi.org/10.1109/SP46215.2023.10179357}{doi:\nolinkurl{10.1109/SP46215.2023.10179357}}


\bibitem[Keil et~al\mbox{.}(2015)]%
        {keil2015transparent}
\bibfield{author}{\bibinfo{person}{Matthias Keil},
  \bibinfo{person}{Sankha~Narayan Guria}, \bibinfo{person}{Andreas Schlegel},
  \bibinfo{person}{Manuel Geffken}, {and} \bibinfo{person}{Peter Thiemann}.}
  \bibinfo{year}{2015}\natexlab{}.
\newblock \showarticletitle{Transparent Object Proxies for {JavaScript}}. In
  \bibinfo{booktitle}{\emph{29th European Conference on Object-Oriented
  Programming (ECOOP 2015)}} \emph{(\bibinfo{series}{Leibniz International
  Proceedings in Informatics (LIPIcs)}, Vol.~\bibinfo{volume}{37})}.
  \bibinfo{publisher}{Schloss Dagstuhl--Leibniz-Zentrum f{\"u}r Informatik},
  \bibinfo{address}{Dagstuhl, Germany}, \bibinfo{pages}{149--173}.
\newblock
\href{https://doi.org/10.4230/LIPIcs.ECOOP.2015.149}{doi:\nolinkurl{10.4230/LIPIcs.ECOOP.2015.149}}


\bibitem[Kiczales et~al\mbox{.}(2001)]%
        {kiczales2001aspectj}
\bibfield{author}{\bibinfo{person}{Gregor Kiczales}, \bibinfo{person}{Erik
  Hilsdale}, \bibinfo{person}{Jim Hugunin}, \bibinfo{person}{Mik Kersten},
  \bibinfo{person}{Jeffrey Palm}, {and} \bibinfo{person}{William~G. Griswold}.}
  \bibinfo{year}{2001}\natexlab{}.
\newblock \showarticletitle{An Overview of {AspectJ}}. In
  \bibinfo{booktitle}{\emph{ECOOP 2001 --- Object-Oriented Programming}}
  \emph{(\bibinfo{series}{Lecture Notes in Computer Science},
  Vol.~\bibinfo{volume}{2072})}. \bibinfo{publisher}{Springer},
  \bibinfo{address}{Berlin, Heidelberg}, \bibinfo{pages}{327--354}.
\newblock
\href{https://doi.org/10.1007/3-540-45337-7_18}{doi:\nolinkurl{10.1007/3-540-45337-7_18}}


\bibitem[Lee et~al\mbox{.}(2010)]%
        {lee2010jinn}
\bibfield{author}{\bibinfo{person}{Byeongcheol Lee}, \bibinfo{person}{Ben
  Wiedermann}, \bibinfo{person}{Martin Hirzel}, \bibinfo{person}{Robert Grimm},
  {and} \bibinfo{person}{Kathryn~S. McKinley}.}
  \bibinfo{year}{2010}\natexlab{}.
\newblock \showarticletitle{Jinn: Synthesizing Dynamic Bug Detectors for
  Foreign Language Interfaces}. In \bibinfo{booktitle}{\emph{Proceedings of the
  31st ACM SIGPLAN Conference on Programming Language Design and
  Implementation}}. \bibinfo{publisher}{Association for Computing Machinery},
  \bibinfo{address}{New York, NY, USA}, \bibinfo{pages}{36--49}.
\newblock
\href{https://doi.org/10.1145/1806596.1806601}{doi:\nolinkurl{10.1145/1806596.1806601}}


\bibitem[Leroy(2009)]%
        {leroy2009compcert}
\bibfield{author}{\bibinfo{person}{Xavier Leroy}.}
  \bibinfo{year}{2009}\natexlab{}.
\newblock \showarticletitle{Formal Verification of a Realistic Compiler}.
\newblock \bibinfo{journal}{\emph{Commun. ACM}} \bibinfo{volume}{52},
  \bibinfo{number}{7} (\bibinfo{year}{2009}), \bibinfo{pages}{107--115}.
\newblock
\href{https://doi.org/10.1145/1538788.1538814}{doi:\nolinkurl{10.1145/1538788.1538814}}


\bibitem[Leucker and Schallhart(2009)]%
        {leucker2009rv}
\bibfield{author}{\bibinfo{person}{Martin Leucker} {and}
  \bibinfo{person}{Christian Schallhart}.} \bibinfo{year}{2009}\natexlab{}.
\newblock \showarticletitle{A Brief Account of Runtime Verification}.
\newblock \bibinfo{journal}{\emph{The Journal of Logic and Algebraic
  Programming}} \bibinfo{volume}{78}, \bibinfo{number}{5}
  (\bibinfo{year}{2009}), \bibinfo{pages}{293--303}.
\newblock
\href{https://doi.org/10.1016/j.jlap.2008.08.004}{doi:\nolinkurl{10.1016/j.jlap.2008.08.004}}


\bibitem[Ligatti et~al\mbox{.}(2009)]%
        {ligatti2009nonsafety}
\bibfield{author}{\bibinfo{person}{Jay Ligatti}, \bibinfo{person}{Lujo Bauer},
  {and} \bibinfo{person}{David Walker}.} \bibinfo{year}{2009}\natexlab{}.
\newblock \showarticletitle{Run-Time Enforcement of Nonsafety Policies}.
\newblock \bibinfo{journal}{\emph{ACM Transactions on Information and System
  Security}} \bibinfo{volume}{12}, \bibinfo{number}{3}, Article
  \bibinfo{articleno}{19} (\bibinfo{year}{2009}), \bibinfo{numpages}{41}~pages.
\newblock
\href{https://doi.org/10.1145/1455526.1455532}{doi:\nolinkurl{10.1145/1455526.1455532}}


\bibitem[Matthews and Findler(2007)]%
        {matthews2007multilang}
\bibfield{author}{\bibinfo{person}{Jacob Matthews} {and}
  \bibinfo{person}{Robert~Bruce Findler}.} \bibinfo{year}{2007}\natexlab{}.
\newblock \showarticletitle{Operational Semantics for Multi-Language Programs}.
  In \bibinfo{booktitle}{\emph{Proceedings of the 34th Annual ACM
  SIGPLAN-SIGACT Symposium on Principles of Programming Languages}}.
  \bibinfo{publisher}{Association for Computing Machinery},
  \bibinfo{address}{New York, NY, USA}, \bibinfo{pages}{3--10}.
\newblock
\href{https://doi.org/10.1145/1190216.1190220}{doi:\nolinkurl{10.1145/1190216.1190220}}


\bibitem[Meyer(1992)]%
        {meyer1992dbc}
\bibfield{author}{\bibinfo{person}{Bertrand Meyer}.}
  \bibinfo{year}{1992}\natexlab{}.
\newblock \showarticletitle{Applying ``Design by Contract''}.
\newblock \bibinfo{journal}{\emph{Computer}} \bibinfo{volume}{25},
  \bibinfo{number}{10} (\bibinfo{year}{1992}), \bibinfo{pages}{40--51}.
\newblock
\href{https://doi.org/10.1109/2.161279}{doi:\nolinkurl{10.1109/2.161279}}


\bibitem[Miller(2006)]%
        {miller2006robust}
\bibfield{author}{\bibinfo{person}{Mark~Samuel Miller}.}
  \bibinfo{year}{2006}\natexlab{}.
\newblock \emph{\bibinfo{title}{Robust Composition: Towards a Unified Approach
  to Access Control and Concurrency Control}}.
\newblock \bibinfo{thesistype}{Ph.\,D. Dissertation}. \bibinfo{school}{Johns
  Hopkins University}, \bibinfo{address}{Baltimore, MD, USA}.
\newblock


\bibitem[Narasimhan et~al\mbox{.}(1999)]%
        {narasimhan1999interceptors}
\bibfield{author}{\bibinfo{person}{Priya Narasimhan},
  \bibinfo{person}{Louise~E. Moser}, {and} \bibinfo{person}{P.~Michael
  Melliar-Smith}.} \bibinfo{year}{1999}\natexlab{}.
\newblock \showarticletitle{Using Interceptors to Enhance {CORBA}}.
\newblock \bibinfo{journal}{\emph{Computer}} \bibinfo{volume}{32},
  \bibinfo{number}{7} (\bibinfo{year}{1999}), \bibinfo{pages}{62--68}.
\newblock
\href{https://doi.org/10.1109/2.774920}{doi:\nolinkurl{10.1109/2.774920}}


\bibitem[Necula(2000)]%
        {necula2000translation}
\bibfield{author}{\bibinfo{person}{George~C. Necula}.}
  \bibinfo{year}{2000}\natexlab{}.
\newblock \showarticletitle{Translation Validation for an Optimizing Compiler}.
  In \bibinfo{booktitle}{\emph{Proceedings of the ACM SIGPLAN 2000 Conference
  on Programming Language Design and Implementation}}.
  \bibinfo{publisher}{Association for Computing Machinery},
  \bibinfo{address}{New York, NY, USA}, \bibinfo{pages}{83--94}.
\newblock
\href{https://doi.org/10.1145/349299.349314}{doi:\nolinkurl{10.1145/349299.349314}}


\bibitem[Necula and Lee(1998)]%
        {necula1998certifying}
\bibfield{author}{\bibinfo{person}{George~C. Necula} {and}
  \bibinfo{person}{Peter Lee}.} \bibinfo{year}{1998}\natexlab{}.
\newblock \showarticletitle{The Design and Implementation of a Certifying
  Compiler}. In \bibinfo{booktitle}{\emph{Proceedings of the ACM SIGPLAN 1998
  Conference on Programming Language Design and Implementation}}.
  \bibinfo{publisher}{Association for Computing Machinery},
  \bibinfo{address}{New York, NY, USA}, \bibinfo{pages}{333--344}.
\newblock
\href{https://doi.org/10.1145/277650.277752}{doi:\nolinkurl{10.1145/277650.277752}}


\bibitem[{Open Policy Agent}(2026)]%
        {opawasm}
\bibfield{author}{\bibinfo{person}{{Open Policy Agent}}.}
  \bibinfo{year}{2026}\natexlab{}.
\newblock \bibinfo{title}{{WebAssembly}: Compiling {Rego} Policies to {Wasm}}.
\newblock
  \bibinfo{howpublished}{\url{https://www.openpolicyagent.org/docs/wasm}}.
\newblock
\newblock
\shownote{Accessed 2026-10-13}.


\bibitem[Pnueli et~al\mbox{.}(1998)]%
        {pnueli1998translation}
\bibfield{author}{\bibinfo{person}{Amir Pnueli}, \bibinfo{person}{Michael
  Siegel}, {and} \bibinfo{person}{Eli Singerman}.}
  \bibinfo{year}{1998}\natexlab{}.
\newblock \showarticletitle{Translation Validation}. In
  \bibinfo{booktitle}{\emph{Tools and Algorithms for the Construction and
  Analysis of Systems}} \emph{(\bibinfo{series}{Lecture Notes in Computer
  Science}, Vol.~\bibinfo{volume}{1384})}. \bibinfo{publisher}{Springer},
  \bibinfo{address}{Berlin, Heidelberg}, \bibinfo{pages}{151--166}.
\newblock
\href{https://doi.org/10.1007/BFb0054170}{doi:\nolinkurl{10.1007/BFb0054170}}


\bibitem[{Proxy-Wasm Project}(2026)]%
        {proxywasm}
\bibfield{author}{\bibinfo{person}{{Proxy-Wasm Project}}.}
  \bibinfo{year}{2026}\natexlab{}.
\newblock \bibinfo{title}{{Proxy-Wasm} {ABI} Specification}.
\newblock \bibinfo{howpublished}{\url{https://github.com/proxy-wasm/spec}}.
\newblock
\newblock
\shownote{Final ABI version 0.2.1; accessed 2026-10-06}.


\bibitem[Rao et~al\mbox{.}(2023)]%
        {rao2023iriswasm}
\bibfield{author}{\bibinfo{person}{Xiaojia Rao},
  \bibinfo{person}{A{\"\i}na~Linn Georges}, \bibinfo{person}{Maxime Legoupil},
  \bibinfo{person}{Conrad Watt}, \bibinfo{person}{Jean Pichon-Pharabod},
  \bibinfo{person}{Philippa Gardner}, {and} \bibinfo{person}{Lars Birkedal}.}
  \bibinfo{year}{2023}\natexlab{}.
\newblock \showarticletitle{{Iris-Wasm}: Robust and Modular Verification of
  {WebAssembly} Programs}.
\newblock \bibinfo{journal}{\emph{Proceedings of the ACM on Programming
  Languages}} \bibinfo{volume}{7}, \bibinfo{number}{PLDI}, Article
  \bibinfo{articleno}{151} (\bibinfo{year}{2023}),
  \bibinfo{numpages}{25}~pages.
\newblock
\href{https://doi.org/10.1145/3591265}{doi:\nolinkurl{10.1145/3591265}}


\bibitem[Rondon et~al\mbox{.}(2008)]%
        {rondon2008liquid}
\bibfield{author}{\bibinfo{person}{Patrick~M. Rondon}, \bibinfo{person}{Ming
  Kawaguchi}, {and} \bibinfo{person}{Ranjit Jhala}.}
  \bibinfo{year}{2008}\natexlab{}.
\newblock \showarticletitle{Liquid Types}. In
  \bibinfo{booktitle}{\emph{Proceedings of the 29th ACM SIGPLAN Conference on
  Programming Language Design and Implementation}}.
  \bibinfo{publisher}{Association for Computing Machinery},
  \bibinfo{address}{New York, NY, USA}, \bibinfo{pages}{159--169}.
\newblock
\href{https://doi.org/10.1145/1375581.1375602}{doi:\nolinkurl{10.1145/1375581.1375602}}


\bibitem[Schneider(2000)]%
        {schneider2000enforceable}
\bibfield{author}{\bibinfo{person}{Fred~B. Schneider}.}
  \bibinfo{year}{2000}\natexlab{}.
\newblock \showarticletitle{Enforceable Security Policies}.
\newblock \bibinfo{journal}{\emph{ACM Transactions on Information and System
  Security}} \bibinfo{volume}{3}, \bibinfo{number}{1} (\bibinfo{year}{2000}),
  \bibinfo{pages}{30--50}.
\newblock
\href{https://doi.org/10.1145/353323.353382}{doi:\nolinkurl{10.1145/353323.353382}}


\bibitem[{Smithy Project}(2026)]%
        {smithyconstraints}
\bibfield{author}{\bibinfo{person}{{Smithy Project}}.}
  \bibinfo{year}{2026}\natexlab{}.
\newblock \bibinfo{title}{Constraint Traits, {Smithy} 2.0 Specification}.
\newblock
  \bibinfo{howpublished}{\url{https://smithy.io/2.0/spec/constraint-traits.html}}.
\newblock
\newblock
\shownote{Accessed 2026-09-26}.


\bibitem[Stanley and Eide(2025)]%
        {stanley2025bindings}
\bibfield{author}{\bibinfo{person}{Ethan Stanley} {and} \bibinfo{person}{Eric
  Eide}.} \bibinfo{year}{2025}\natexlab{}.
\newblock \showarticletitle{Finding Bugs in {WebAssembly} Interface Type
  Binding Generators}. In \bibinfo{booktitle}{\emph{Proceedings of the 40th
  IEEE/ACM International Conference on Automated Software Engineering (ASE)}}.
  \bibinfo{publisher}{IEEE Press}, \bibinfo{address}{Piscataway, NJ, USA},
  \bibinfo{pages}{204--216}.
\newblock
\href{https://doi.org/10.1109/ASE63991.2025.00025}{doi:\nolinkurl{10.1109/ASE63991.2025.00025}}


\bibitem[Strickland et~al\mbox{.}(2012)]%
        {strickland2012chaperones}
\bibfield{author}{\bibinfo{person}{T.~Stephen Strickland}, \bibinfo{person}{Sam
  Tobin-Hochstadt}, \bibinfo{person}{Robert~Bruce Findler}, {and}
  \bibinfo{person}{Matthew Flatt}.} \bibinfo{year}{2012}\natexlab{}.
\newblock \showarticletitle{Chaperones and Impersonators: Run-Time Support for
  Reasonable Interposition}. In \bibinfo{booktitle}{\emph{Proceedings of the
  ACM International Conference on Object Oriented Programming Systems Languages
  and Applications}}. \bibinfo{publisher}{Association for Computing Machinery},
  \bibinfo{address}{New York, NY, USA}, \bibinfo{pages}{943--962}.
\newblock
\href{https://doi.org/10.1145/2384616.2384685}{doi:\nolinkurl{10.1145/2384616.2384685}}


\bibitem[Takikawa et~al\mbox{.}(2016)]%
        {takikawa2016dead}
\bibfield{author}{\bibinfo{person}{Asumu Takikawa}, \bibinfo{person}{Daniel
  Feltey}, \bibinfo{person}{Ben Greenman}, \bibinfo{person}{Max~S. New},
  \bibinfo{person}{Jan Vitek}, {and} \bibinfo{person}{Matthias Felleisen}.}
  \bibinfo{year}{2016}\natexlab{}.
\newblock \showarticletitle{Is Sound Gradual Typing Dead?}. In
  \bibinfo{booktitle}{\emph{Proceedings of the 43rd Annual ACM SIGPLAN-SIGACT
  Symposium on Principles of Programming Languages}}.
  \bibinfo{publisher}{Association for Computing Machinery},
  \bibinfo{address}{New York, NY, USA}, \bibinfo{pages}{456--468}.
\newblock
\href{https://doi.org/10.1145/2837614.2837630}{doi:\nolinkurl{10.1145/2837614.2837630}}


\bibitem[Van~Cutsem and Miller(2010)]%
        {vancutsem2010proxies}
\bibfield{author}{\bibinfo{person}{Tom Van~Cutsem} {and}
  \bibinfo{person}{Mark~S. Miller}.} \bibinfo{year}{2010}\natexlab{}.
\newblock \showarticletitle{Proxies: Design Principles for Robust
  Object-Oriented Intercession {APIs}}. In
  \bibinfo{booktitle}{\emph{Proceedings of the 6th Symposium on Dynamic
  Languages}}. \bibinfo{publisher}{Association for Computing Machinery},
  \bibinfo{address}{New York, NY, USA}, \bibinfo{pages}{59--72}.
\newblock
\href{https://doi.org/10.1145/1869631.1869638}{doi:\nolinkurl{10.1145/1869631.1869638}}


\bibitem[Van~Cutsem and Miller(2013)]%
        {vancutsem2013trustworthy}
\bibfield{author}{\bibinfo{person}{Tom Van~Cutsem} {and}
  \bibinfo{person}{Mark~S. Miller}.} \bibinfo{year}{2013}\natexlab{}.
\newblock \showarticletitle{Trustworthy Proxies: Virtualizing Objects with
  Invariants}. In \bibinfo{booktitle}{\emph{ECOOP 2013 -- Object-Oriented
  Programming}} \emph{(\bibinfo{series}{Lecture Notes in Computer Science},
  Vol.~\bibinfo{volume}{7920})}. \bibinfo{publisher}{Springer},
  \bibinfo{address}{Berlin, Heidelberg}, \bibinfo{pages}{154--178}.
\newblock
\href{https://doi.org/10.1007/978-3-642-39038-8_7}{doi:\nolinkurl{10.1007/978-3-642-39038-8_7}}


\bibitem[{WASI Subgroup of the WebAssembly Community Group}(2026)]%
        {wasidesign}
\bibfield{author}{\bibinfo{person}{{WASI Subgroup of the WebAssembly Community
  Group}}.} \bibinfo{year}{2026}\natexlab{}.
\newblock \bibinfo{title}{{WASI} Design Principles}.
\newblock
  \bibinfo{howpublished}{\url{https://github.com/WebAssembly/WASI/blob/main/docs/DesignPrinciples.md}}.
\newblock
\newblock
\shownote{Accessed 2026-10-06}.


\bibitem[Waye et~al\mbox{.}(2017)]%
        {waye2017whip}
\bibfield{author}{\bibinfo{person}{Lucas Waye}, \bibinfo{person}{Stephen
  Chong}, {and} \bibinfo{person}{Christos Dimoulas}.}
  \bibinfo{year}{2017}\natexlab{}.
\newblock \showarticletitle{Whip: Higher-Order Contracts for Modern Services}.
\newblock \bibinfo{journal}{\emph{Proceedings of the ACM on Programming
  Languages}} \bibinfo{volume}{1}, \bibinfo{number}{ICFP}, Article
  \bibinfo{articleno}{36} (\bibinfo{year}{2017}), \bibinfo{numpages}{28}~pages.
\newblock
\href{https://doi.org/10.1145/3110280}{doi:\nolinkurl{10.1145/3110280}}


\bibitem[{WebAssembly Community Group}(2026)]%
        {componentmodel}
\bibfield{author}{\bibinfo{person}{{WebAssembly Community Group}}.}
  \bibinfo{year}{2026}\natexlab{}.
\newblock \bibinfo{title}{WebAssembly Component Model}.
\newblock
  \bibinfo{howpublished}{\url{https://github.com/WebAssembly/component-model}}.
\newblock
\newblock
\shownote{Accessed 2026-09-16}.


\end{thebibliography}

\appendix
\section{Core Contract and WIT Fragments}
\label{app:grammar}

The abstract grammar below defines the accepted contract language. Lexical
identifiers begin with a letter and may continue with letters, digits, hyphens,
or underscores. Parameter names must be unique, and \texttt{result} is reserved.
Integer literals are nonnegative and strictly smaller than \(2^{128}\).

\begin{lstlisting}[language=LiquidWasm,caption={Core LiquidWasm contract grammar.},label={lst:grammar}]
specification ::= "package" package-id refinement
refinement ::= "refine" package-id "/"
               interface-id "." function-id
               "(" parameters? ")" "->"
               "result" "<" value-type ","
               error-type ">"
               "{" clause+ "}"
parameters ::= parameter ("," parameter)*
parameter  ::= identifier ":" value-type
value-type ::= "bool" | "u8" | "u16"
             | "u32" | "u64" | "list<u8>"
clause ::= "requires" predicate
           "otherwise" error-case ";"
         | "ensures" predicate
           "otherwise" error-case ";"
term ::= identifier | integer-literal
       | "len" "(" term ")"
       | "value" "(" "result" ")"
predicate ::= "true" | "false"
            | term "=" term
            | term "<" term
            | term "<=" term
            | "ok" "(" "result" ")"
            | "err" "(" "result" ")"
            | "not" "(" predicate ")"
            | "and" "(" predicates? ")"
            | "or" "(" predicates? ")"
            | predicate "=>" predicate
predicates ::= predicate ("," predicate)*
\end{lstlisting}

Terms compared by equality must have the same semantic sort. Ordered comparisons
require numeric terms. \texttt{len(t)} requires a byte-list term. The term
\texttt{value(result)} is admitted only in postcondition contexts where control
flow establishes a successful provider result; source contracts express this
with an \texttt{ok(result)} guard. Empty conjunction and disjunction denote true
and false, respectively.

Parentheses can group terms and predicates. Comparisons bind more tightly
than implication, which associates to the right.

The research WIT frontend accepts the corresponding structural subset:
\begin{lstlisting}[language=WIT,caption={Structural WIT subset consumed by the compiler.},label={lst:wit-subset}]
package ::= "package" package-id ";"
            (interface | world)*
interface ::= "interface" identifier "{"
              (variant | function)* "}"
variant ::= "variant" identifier "{"
            identifier ("," identifier)* ","? "}"
function ::= identifier ":" "func"
             "(" parameters? ")"
             ("->" value-type
             | "->" "result" "<" value-type
               "," identifier ">")? ";"
world ::= "world" identifier "{"
          (("import" | "export")
           identifier ";")* "}"
\end{lstlisting}
A selected wrapper world must import and export exactly the refined local
interface. The component emitter implements only the refined function, so that
interface must contain a single function to build the wrapper. Unsupported WIT
declarations are rejected rather than skipped.

\section{Exact Enforcement Trace Classes}
\label{app:traces}

For clause lists \(R=[r_1,\ldots,r_m]\) and
\(S=[s_1,\ldots,s_n]\), the trace vocabulary is:
\begin{lstlisting}[language=Trace]
check(phase, clause, passed?)
provider-call(arguments)
provider-return(result)
wrapper-return(result, blame)
\end{lstlisting}
where \texttt{phase} is \texttt{requires} or \texttt{ensures}, and
\texttt{blame} is \texttt{caller}, \texttt{successful-result}, or
\texttt{none}. A Racket check event records the clause. The corresponding Lean
event records its \texttt{otherwise} error tag. The executable Racket trace serializes
\texttt{successful-result} as the historical label \texttt{provider}; Lean's
\texttt{ContractBlame.successfulResult} names the modeled locus directly.
A star below denotes the source-ordered sequence of all passing checks before
the indicated event.

\paragraph{Caller violation.}
If \(r_j\) is the first failed requirement:
\begin{lstlisting}[language=Trace]
check(requires, r_1, true)
...
check(requires, r_j, false)
wrapper-return(err(r_j.otherwise), caller)
\end{lstlisting}
No \texttt{provider-call} event occurs.

\paragraph{Provider error.}
If all requirements pass and the provider returns \texttt{err(e)}:
\begin{lstlisting}[language=Trace]
check(requires, ..., true)*
provider-call(arguments)
provider-return(err(e))
wrapper-return(err(e), none)
\end{lstlisting}
No postcondition is evaluated, and \(e\) is unchanged.

\paragraph{Successful-result violation.}
If the provider succeeds and \(s_j\) is the first failed postcondition:
\begin{lstlisting}[language=Trace]
check(requires, ..., true)*
provider-call(arguments)
provider-return(ok(value))
check(ensures, s_1, true)
...
check(ensures, s_j, false)
wrapper-return(err(s_j.otherwise), successful-result)
\end{lstlisting}

\paragraph{Successful return.}
If every check passes:
\begin{lstlisting}[language=Trace]
check(requires, ..., true)*
provider-call(arguments)
provider-return(ok(value))
check(ensures, ..., true)*
wrapper-return(ok(value), none)
\end{lstlisting}

\section{Complete Component Case Matrix}
\label{app:cases}

Tables~\ref{tab:byte-cases}--\ref{tab:chain-cases} list the expected observations
regenerated from the committed Racket oracle programs. Byte lists are shown
without spaces to conserve width.

The research artifact packages these rows as
\path{evaluation/independent-oracle/case-tables.json}; its independent
reimplementation checks all 77 observations without manuscript sources.
Fixture expectations informed reconstruction of missing clause order, so this
is not an expectation-blind check. The retained October 13 scenario logs are a
historical snapshot with an unrecorded source revision; their 162 RackUnit
passes do not establish execution of the current suite.

\begin{table}[H]
  \centering
  \caption{Byte-list two-node cases. The bad provider appends byte 255; the error
  provider returns \texttt{input-too-large}.}
  \label{tab:byte-cases}
  \scriptsize
  \begin{tabular}{rllll}
    \toprule
    ID & Provider & Data & Limit & Expected result \\
    \midrule
    B1  & good  & \texttt{[]} & 0 & \texttt{ok([])} \\
    B2  & good  & \texttt{[1]} & 0 & \texttt{err(input-too-large)} \\
    B3  & good  & \texttt{[1]} & 1 & \texttt{ok([1])} \\
    B4  & good  & \texttt{[1,2,3]} & 2 & \texttt{err(input-too-large)} \\
    B5  & good  & \texttt{[1,2,3]} & 3 & \texttt{ok([1,2,3])} \\
    B6  & good  & \texttt{[1,2,3]} & 4 & \texttt{ok([1,2,3])} \\
    B7  & bad   & \texttt{[]} & 0 & \texttt{err(provider-violation)} \\
    B8  & bad   & \texttt{[]} & 1 & \texttt{ok([255])} \\
    B9  & bad   & \texttt{[1]} & 0 & \texttt{err(input-too-large)} \\
    B10 & bad   & \texttt{[1]} & 1 & \texttt{err(provider-violation)} \\
    B11 & bad   & \texttt{[1]} & 2 & \texttt{ok([1,255])} \\
    B12 & bad   & \texttt{[1,2,3]} & 3 & \texttt{err(provider-violation)} \\
    B13 & bad   & \texttt{[1,2,3]} & 4 & \texttt{ok([1,2,3,255])} \\
    B14 & error & \texttt{[]} & 0 & \texttt{err(input-too-large)} \\
    B15 & error & \texttt{[1]} & 0 & \texttt{err(input-too-large)} \\
    B16 & error & \texttt{[1]} & 1 & \texttt{err(input-too-large)} \\
    \bottomrule
  \end{tabular}
\end{table}

\begin{table}[H]
  \centering
  \caption{Relational-scalar two-node cases. The argument order is
  \texttt{(value,candidate,lower,upper)}. The contract's clauses, in order, are
  \texttt{requires lower <= value} (\texttt{input-below-lower}),
  \texttt{requires value <= upper} (\texttt{input-above-upper}), and, each guarded
  by \texttt{ok(result)}, \texttt{lower <= value(result)}
  (\texttt{provider-below-lower}), \texttt{value <= value(result)}
  (\texttt{provider-regression}), and \texttt{value(result) <= upper}
  (\texttt{provider-above-upper}). The provider returns \texttt{candidate} and
  declines with \texttt{provider-declined} when it is the \texttt{u32} maximum.}
  \label{tab:relational-cases}
  \scriptsize
  \begin{tabular}{rrrrrl}
    \toprule
    ID & Value & Candidate & Lower & Upper & Expected result \\
    \midrule
    R1  & 2 & 2 & 1 & 3 & \texttt{ok(2)} \\
    R2  & 2 & 3 & 1 & 3 & \texttt{ok(3)} \\
    R3  & 0 & 0 & 1 & 3 & \texttt{err(input-below-lower)} \\
    R4  & 4 & 4 & 1 & 3 & \texttt{err(input-above-upper)} \\
    R5  & 2 & 0 & 1 & 3 & \texttt{err(provider-below-lower)} \\
    R6  & 2 & 1 & 1 & 3 & \texttt{err(provider-regression)} \\
    R7  & 2 & 4 & 1 & 3 & \texttt{err(provider-above-upper)} \\
    R8  & 2 & 4294967295 & 1 & 3 & \texttt{err(provider-declined)} \\
    R9  & 0 & 0 & 0 & 0 & \texttt{ok(0)} \\
    R10 & 3 & 3 & 1 & 3 & \texttt{ok(3)} \\
    R11 & 2 & 2 & 3 & 1 & \texttt{err(input-below-lower)} \\
    R12 & 1 & 1 & 1 & 3 & \texttt{ok(1)} \\
    \bottomrule
  \end{tabular}
\end{table}

\begin{table}[H]
  \centering
  \caption{JavaScript-provider cases. Jco produces conforming and append-byte
  providers; the latter returns oversized successful values.}
  \label{tab:javascript-cases}
  \scriptsize
  \begin{tabular}{rllll}
    \toprule
    ID & Provider & Data & Limit & Expected result \\
    \midrule
    J1  & good & \texttt{[]} & 0 & \texttt{ok([])} \\
    J2  & good & \texttt{[1]} & 0 & \texttt{err(input-too-large)} \\
    J3  & good & \texttt{[1]} & 1 & \texttt{ok([1])} \\
    J4  & good & \texttt{[1,2,3]} & 2 & \texttt{err(input-too-large)} \\
    J5  & good & \texttt{[1,2,3]} & 3 & \texttt{ok([1,2,3])} \\
    J6  & good & \texttt{[1,2,3]} & 4 & \texttt{ok([1,2,3])} \\
    J7  & bad  & \texttt{[]} & 0 & \texttt{err(provider-violation)} \\
    J8  & bad  & \texttt{[]} & 1 & \texttt{ok([255])} \\
    J9  & bad  & \texttt{[1]} & 0 & \texttt{err(input-too-large)} \\
    J10 & bad  & \texttt{[1]} & 1 & \texttt{err(provider-violation)} \\
    J11 & bad  & \texttt{[1]} & 2 & \texttt{ok([1,255])} \\
    J12 & bad  & \texttt{[1,2,3]} & 3 & \texttt{err(provider-violation)} \\
    J13 & bad  & \texttt{[1,2,3]} & 4 & \texttt{ok([1,2,3,255])} \\
    \bottomrule
  \end{tabular}
\end{table}

\begin{table}[H]
  \centering
  \caption{Interface-owner RLE-decoder cases. Strict and relaxed wrappers reuse
  the same provider artifacts; the JavaScript decoding loop is independently
  authored under CC0-1.0.}
  \label{tab:interface-owner-cases}
  \scriptsize
  \begin{tabular}{rllll}
    \toprule
    ID & Policy & Provider & Encoded & Expected result \\
    \midrule
    I1  & strict  & Rust & \texttt{[3,65]} & \texttt{ok([65,65,65])} \\
    I2  & strict  & JavaScript & \texttt{[3,66]} & \texttt{ok([66,66,66])} \\
    I3  & strict  & Rust & \texttt{[2,65,1,66]} & \texttt{err(input-admission-exceeded)} \\
    I4  & relaxed & Rust & \texttt{[2,65,1,66]} & \texttt{ok([65,65,66])} \\
    I5  & strict  & JavaScript & \texttt{[2,65,1,66]} & \texttt{err(input-admission-exceeded)} \\
    I6  & relaxed & JavaScript & \texttt{[2,65,1,66]} & \texttt{ok([65,65,66])} \\
    I7  & strict  & Rust & \texttt{[3]} & \texttt{err(malformed-encoding)} \\
    I8  & strict  & JavaScript & \texttt{[3]} & \texttt{err(malformed-encoding)} \\
    I9  & strict  & Rust & \texttt{[4,65]} & \texttt{err(output-admission-exceeded)} \\
    I10 & relaxed & Rust & \texttt{[4,65]} & \texttt{ok([65,65,65,65])} \\
    I11 & strict  & JavaScript & \texttt{[4,65]} & \texttt{err(output-admission-exceeded)} \\
    I12 & relaxed & JavaScript & \texttt{[4,65]} & \texttt{ok([65,65,65,65])} \\
    \bottomrule
  \end{tabular}
\end{table}

\begin{table}[H]
  \centering
  \caption{Deterministically generated contracts executed through the complete
  component toolchain.}
  \label{tab:generated-contract-cases}
  \scriptsize
  \begin{tabular}{rlllll}
    \toprule
    ID & Contract & Provider & Data & Limit & Expected result \\
    \midrule
    G1  & baseline        & good & \texttt{[1,2]} & 2 & \texttt{ok([1,2])} \\
    G2  & baseline        & bad  & \texttt{[1,2]} & 2 & \texttt{err(provider-violation)} \\
    G3  & conjunction     & good & \texttt{[1,2]} & 1 & \texttt{err(input-too-large)} \\
    G4  & conjunction     & bad  & \texttt{[]} & 1 & \texttt{ok([255])} \\
    G5  & disjunction     & good & \texttt{[1]} & 2 & \texttt{ok([1])} \\
    G6  & disjunction     & bad  & \texttt{[1]} & 2 & \texttt{err(provider-violation)} \\
    G7  & negation        & good & \texttt{[1,2]} & 1 & \texttt{err(input-too-large)} \\
    G8  & negation        & bad  & \texttt{[]} & 0 & \texttt{err(provider-violation)} \\
    G9  & implication     & good & \texttt{[]} & 0 & \texttt{ok([])} \\
    G10 & implication     & bad  & \texttt{[]} & 0 & \texttt{err(provider-violation)} \\
    G11 & ordered clauses & good & \texttt{[]} & 0 & \texttt{err(input-too-large)} \\
    G12 & ordered clauses & bad  & \texttt{[]} & 1 & \texttt{ok([255])} \\
    G13 & equality        & good & \texttt{[1,2]} & 2 & \texttt{ok([1,2])} \\
    G14 & equality        & bad  & \texttt{[1,2]} & 2 & \texttt{err(provider-violation)} \\
    G15 & result guards   & good & \texttt{[1]} & 0 & \texttt{err(input-too-large)} \\
    G16 & result guards   & bad  & \texttt{[]} & 0 & \texttt{err(provider-violation)} \\
    \bottomrule
  \end{tabular}
\end{table}

\begin{table}[H]
  \centering
  \caption{Three-node wrapper-chain cases and trace-attributed outcome loci.}
  \label{tab:chain-cases}
  \scriptsize
  \begin{tabular}{rlllll}
    \toprule
    ID & Provider & Trace locus & Data & Limit & Expected result \\
    \midrule
    C1 & good  & success        & \texttt{[]} & 0 & \texttt{ok([])} \\
    C2 & good  & success        & \texttt{[1,2,3]} & 3 & \texttt{ok([1,2,3])} \\
    C3 & good  & inner pre      & \texttt{[1,2,3]} & 2 & \texttt{err(input-too-large)} \\
    C4 & good  & outer pre      & \texttt{[1,2,3,4,5]} & 5 & \texttt{err(input-too-large)} \\
    C5 & bad   & success        & \texttt{[1,2,3]} & 4 & \texttt{ok([1,2,3,255])} \\
    C6 & bad   & inner post     & \texttt{[1,2,3,4]} & 4 & \texttt{err(provider-violation)} \\
    C7 & bad   & outer post     & \texttt{[1,2,3,4]} & 5 & \texttt{err(provider-violation)} \\
    C8 & error & provider error & \texttt{[1]} & 1 & \texttt{err(input-too-large)} \\
    \bottomrule
  \end{tabular}
\end{table}

\section{Lean Theorems and Axiom Boundary}
\label{app:lean}

The proof stack separates predicate meaning, abstract monitor behavior, and
per-contract plan instantiation. The predicate theorem in
\path{LiquidWasmProof/PredicateLowering.lean} is:
\begin{lstlisting}[language=Lean,caption={Abstract predicate-lowering theorem.},label={lst:lean-theorem}]
theorem lowerPredicateAdequate
    {Variable : ValueSort -> Type}
    {resultSort : ValueSort}
    (environment : Environment Variable)
    (result : Value resultSort)
    (predicate : SourcePredicate
      Variable resultSort) :
    evalLoweredPredicate environment result
      (lowerPredicate predicate) =
    evalSourcePredicate environment result
      predicate
\end{lstlisting}
The result quantifies over the modeled typed predicate syntax and every typed
environment with a successful result value. It proves equality of Boolean
evaluation before and after lowering. The model also defines lossless widening
from WIT unsigned values of widths 8, 16, 32, and 64 to its \texttt{u128}
domain.

\path{WrapperSemantics.lean}, \path{SourceMonitor.lean}, and
\path{TraceRelation.lean} define the ordered source monitor and its four legal
trace classes. The development proves unique classification, zero or one
provider call with the original environment, provider-error preservation without
postcondition checks, a final wrapper return matching the monitor result, and
accepted-outcome transparency. Its observation records both provider-call
arguments and the final WIT-shaped result. These results assume a total provider;
traps, divergence, malformed ABI values, mutation, and effects are outside the
model.

\path{GeneratedWrapper.lean} lifts these results to a checked generated plan:
\begin{lstlisting}[language=Lean,caption={Generated-plan trace theorem.},label={lst:generated-wrapper-theorem}]
theorem runGeneratedWrapper_wellFormed
    (plan : GeneratedWrapperPlan Variable
      resultSort Error)
    (provider : Environment Variable ->
      BoundaryResult (Value resultSort) Error)
    (environment : Environment Variable) :
    WellFormedMonitorExecution
      (plan.preconditions.map
        compilePreconditionClause)
      (plan.postconditions.map
        compilePostconditionClause)
      provider environment
      (runGeneratedWrapper plan provider
        environment)
\end{lstlisting}
For each concrete contract, the Racket validator emits typed source and lowered
predicates, source-monitor clauses, and the resolved error variant. The generated
module defines \texttt{generatedWrapper\allowbreak Plan} and proves
\texttt{generatedWrapper\allowbreak Execution\allowbreak Well\allowbreak Formed} by instantiating
Listing~\ref{lst:generated-wrapper-theorem}. Result-free preconditions also carry
an equality proof to their source predicates. Lean rejects deliberate mutations
of a lowered tree, such as a changed target operator. It does not reject plan
mutations such as a changed error tag or a removed clause, because
Listing~\ref{lst:generated-wrapper-theorem} holds for every plan; agreement
between the certificate and the checked plan is enforced by the Racket encoder.

The downstream Rust validator separately renders a canonical skeleton from the
same checked Racket plan, requires the emitted file to match it byte for byte
outside predicate holes, and compares each parsed hole with its lowered tree
after normalizing both. It
rejects altered calls, arguments, error mappings, successful results, clause
order, postcondition placement, comments, and final returns. This establishes
source-level translation validation at the restricted generated-Rust syntax
boundary. It does not prove the restricted parser, Rust semantics, binding
generation, Rust compilation, canonical ABI lowering, Component Model execution,
or correspondence to finalized bytes.

The widening statements are definitional and axiom-free. The audited predicate,
monitor, trace, and generated-plan declarations use no \texttt{sorry} or
\texttt{admit}; Lean reports only the standard \texttt{propext} axiom for the
main simplification-based theorems.

\section{Artifact Reproduction}
\label{app:reproduction}

\ifdefined\lwpreprint
This preprint includes the case tables, measurement summaries, and census
definitions. The compiler and replication files referenced by path below are
held separately from this paper-only release.
\fi

The evaluated compiler baseline is LiquidWasm~2.0.0 at the repository revision
containing the \ComponentCases-scenario release gate. The recorded release used Racket~9.1, Lean~4.28.0,
Rust/Cargo~1.96.0, cargo-component~0.21.1, wac-cli~0.11.0,
Wasmtime~41.0.3, Jco~1.34.0, ComponentizeJS~0.22.0, and
\path{wit-bindgen-rt}~=~0.44.0.

After installing the exact tools and running \texttt{npm ci} in the JavaScript
fixture, the canonical release gate is:

\noindent
\begin{minipage}{\linewidth}
\begin{lstlisting}[language=bash]
CARGO_COMPONENT=/path/to/cargo-component \
WAC=/path/to/wac \
WASMTIME=/path/to/wasmtime \
JCO=/path/to/jco \
VALIDATION_ROOT=/scratch/liquidwasm-v2 \
make validate-v2
\end{lstlisting}
\end{minipage}

The script version-checks cargo-component, wac-cli, Wasmtime, and Jco and
uses the npm lockfile for ComponentizeJS. It runs the warning-free Lean build,
\CompilerTests compiler tests, \ComponentCases component scenarios, and the
locked benchmark. The scenarios comprise 16 byte-list, 12 relational,
\GeneratedComponentCases generated-contract, \JavaScriptCases JavaScript,
\InterfaceOwnerCases interface-owner, and \ChainCases wrapper-chain scenarios.

The E4 sweeps use the same benchmark host with
\texttt{MODE=size-sweep}, \texttt{MODE=depth-sweep}, or
\texttt{MODE=instantiate}; setting \texttt{WAIT\_LOAD\_BELOW=4}, as for the
reported runs, delays timing until the one-minute load average falls below 4:
\begin{lstlisting}[language=bash]
CARGO_COMPONENT=/path/to/cargo-component WAC=/path/to/wac \
WAIT_LOAD_BELOW=4 MODE=size-sweep bash evaluation/interposition-benchmark/run.sh
\end{lstlisting}
The timed host binary for those sweeps was built with \texttt{rustc}~1.97.1,
not the release gate's Rust~1.96.0.

Table~\ref{tab:performance-medians} lists the medians plotted in
Figure~\paperref{fig:performance}\ofthepaper, including the 0~B payload that a
log axis cannot show. For each payload and depth, we take the median of the
three per-run timing medians in the retained CSVs. The depth table subtracts
the corresponding direct-call median. The per-monitor column reports the median
of the three within-run slopes. On the payload sweep the timing medians spread by at most about
4\%. On the 3~B depth sweep the spread is larger: at four monitors the three
medians are 323, 358, and 369~ns.

\begin{table}[H]
  \centering
  \caption{E4 median warm-call time on the success path, in nanoseconds.
  Left: size sweep, with the per-monitor cost fitted over depths 0--2.
  Right: depth sweep, time added by the chain over the direct call.}
  \label{tab:performance-medians}
  \small
  \begin{tabular}{@{}rrrrr@{}}
    \toprule
    Payload & Direct & 1 monitor & 2 monitors & Per monitor \\
    \midrule
    0 B & 107 & 133 & 160 & 27 \\
    16 B & 129 & 190 & 255 & 62 \\
    256 B & 137 & 336 & 532 & 198 \\
    4 KiB & 207 & 2{,}270 & 4{,}356 & 2{,}071 \\
    64 KiB & 1{,}902 & 34{,}805 & 67{,}485 & 32{,}792 \\
    1 MiB & 34{,}126 & 551{,}793 & 1{,}081{,}319 & 523{,}844 \\
    \bottomrule
  \end{tabular}\hspace{1.5em}%
  \begin{tabular}{@{}rrr@{}}
    \toprule
    Monitors & 3 B & 64 KiB \\
    \midrule
    1 & 57 & 32{,}725 \\
    2 & 120 & 65{,}649 \\
    4 & 232 & 131{,}038 \\
    8 & 399 & 262{,}293 \\
    \midrule
    Direct & 125 & 1{,}999 \\
    \bottomrule
  \end{tabular}
\end{table}

The installed compiler command is:
\begin{lstlisting}[language=bash]
raco liquidwasm compile \
  --wit interface.wit \
  --contract interface.liquid \
  --output wrapper.wasm \
  --cargo-component /path/to/cargo-component
\end{lstlisting}
The output is a separately compiled wrapper. The generated Rust crate is
temporary unless \path{--keep-build} is set; compose providers later with
\texttt{wac} or runtime linking.

\section{Published-WIT Census}
\label{app:census}

This appendix expands E6 (Section~\paperref{sec:evaluation}\ofthepaper). All
numbers are taken from the retained census artifact in
\path{evaluation/wit-census/}; Appendix~\ref{app:census-artifact} maps each
table to the file that produces it. The census measures a named, dated
public-WIT surface. It does not measure deployment prevalence, package
popularity, or the complete WIT ecosystem.

\subsection{Corpus Manifest}
\label{app:census-manifest}

The pin set, recorded on 2026-09-23, contains 22 pins of 21 distinct public
repositories: 19
standalone WASI proposal repositories, the WASI umbrella repository, wasmCloud,
and Fermyon Spin. Nineteen of them contain WIT at their pinned revisions.
Table~\ref{tab:census-manifest} lists all 22 with their pinned commits.

Discovery finds 764 WIT files. The manifest excludes 616 dependency,
vendored, generated, test, example, template, and umbrella-snapshot files.
Spin keeps its own packages (\texttt{spin:*} and \texttt{fermyon:spin}) beside
vendored dependencies in a single dependency directory, so the path rule alone
would drop them. An explicit per-file override retains 39 first-party Spin
files, and the file manifest marks each overridden file; vendored copies stay
excluded. Content-hash deduplication leaves 145 canonical files in 47 package
directories. Of those directories, 40 define named-interface functions, six
define only worlds (\texttt{spin:up}, \texttt{wasmcloud:runtime}, and four
\texttt{fermyon:spin}/\texttt{spin:up} umbrella versions), and one (in
\texttt{wasi-sql}) fails to parse. The WASI umbrella repository and
\texttt{wasi-runtime-config} contribute no canonical file after exclusion and
deduplication; \texttt{wasi-runtime-config} is pinned at the same commit as
\texttt{wasi-config}.

\begin{table}[t]
  \centering
  \caption{Pinned repositories. Names without an owner prefix belong to the
    \texttt{WebAssembly} organization. \emph{Discovered} counts every WIT file at
    the pinned revision; \emph{Canonical} counts files retained after exclusion,
    first-party override, and content deduplication. A dash marks a repository
    with no WIT file. Full SHAs are in \texttt{manifest/pins.json}.}
  \label{tab:census-manifest}
  \footnotesize
  \begin{tabular}{@{}llrr@{}}
    \toprule
    Repository & Pinned commit & Discovered & Canonical \\
    \midrule
    \texttt{WASI}                & \texttt{39c11a76958d} & 24  & 0  \\
    \texttt{wasi-blobstore}      & \texttt{824aa762edf4} & 8   & 4  \\
    \texttt{wasi-cli}            & \texttt{e922fd7bd137} & 52  & 14 \\
    \texttt{wasi-clocks}         & \texttt{71e486b1b44a} & 13  & 9  \\
    \texttt{wasi-config}         & \texttt{f5bf419bf12e} & 2   & 2  \\
    \texttt{wasi-digital-io}     & \texttt{39beabe98371} & 7   & 3  \\
    \texttt{wasi-distributed-lock-service} & \texttt{5fdc9b597b17} & -- & -- \\
    \texttt{wasi-filesystem}     & \texttt{943f04e9bb60} & 19  & 6  \\
    \texttt{wasi-http}           & \texttt{7c678c4c1023} & 57  & 5  \\
    \texttt{wasi-io}             & \texttt{3983fe1feab6} & 4   & 4  \\
    \texttt{wasi-keyvalue}       & \texttt{aa972c86e429} & 5   & 5  \\
    \texttt{wasi-logging}        & \texttt{d31c41d0d9ee} & 2   & 2  \\
    \texttt{wasi-messaging}      & \texttt{e90347bf9f3e} & 5   & 5  \\
    \texttt{wasi-nn}             & \texttt{71320d95b8c6} & 1   & 1  \\
    \texttt{wasi-parallel}       & \texttt{6dee88c114b5} & --  & -- \\
    \texttt{wasi-random}         & \texttt{bd54965b2208} & 8   & 8  \\
    \texttt{wasi-runtime-config} & \texttt{f5bf419bf12e} & 2   & 0  \\
    \texttt{wasi-sockets}        & \texttt{a967b2898970} & 24  & 11 \\
    \texttt{wasi-sql}            & \texttt{d14174a2a03d} & 3   & 3  \\
    \texttt{wasi-threads}        & \texttt{f8ea03cc0ffb} & --  & -- \\
    \texttt{wasmCloud/wasmCloud}           & \texttt{f9b37fc3ab52} & 168 & 24 \\
    \texttt{fermyon/spin}                  & \texttt{5401794c2cf0} & 360 & 39 \\
    \midrule
    Total                                  &                       & 764 & 145 \\
    \bottomrule
  \end{tabular}
\end{table}

The classifier processes 40 versioned packages, 127 named interfaces, and 638
functions. Table~\ref{tab:census-packages} gives the per-package function
denominator. Every function owned by a named interface in a top-level package
is counted once; the duplicate-identity audit removed no function and found no
conflicting identity.

\begin{table}[t]
  \centering
  \caption{Classified functions per versioned package, grouped by package
    family (40 packages in 29 families, 638 functions).}
  \label{tab:census-packages}
  \footnotesize
  \begin{tabular}{@{}ll@{}}
    \toprule
    Package family & Version (classified functions) \\
    \midrule
    \texttt{wasi:blobstore}      & 0.2.0-draft (24) \\
    \texttt{wasi:cli}            & 0.2.8 (12); 0.3.0-rc-2025-09-16 (12) \\
    \texttt{wasi:clocks}         & 0.2.8 (8); 0.3.0-rc-2025-09-16 (9) \\
    \texttt{wasi:config}         & 0.2.0-rc.1 (2) \\
    \texttt{wasi:filesystem}     & 0.2.8 (30); 0.3.0-rc-2025-09-16 (26) \\
    \texttt{wasi:gpio}           & 0.2.0 (55) \\
    \texttt{wasi:http}           & 0.2.8 (54); 0.3.0-rc-2025-09-16 (37) \\
    \texttt{wasi:io}             & 0.2.8 (19) \\
    \texttt{wasi:keyvalue}       & 0.2.0-draft2 (15) \\
    \texttt{wasi:logging}        & 0.1.0-draft (1) \\
    \texttt{wasi:messaging}      & 0.2.0-draft (19) \\
    \texttt{wasi:nn}             & 0.2.0-rc-2024-10-28 (10) \\
    \texttt{wasi:random}         & 0.2.8 (5); 0.3.0-rc-2025-09-16 (5) \\
    \texttt{wasi:sockets}        & 0.2.8 (53); 0.3.0-rc-2025-09-16 (41) \\
    \texttt{wasmcloud:blobstore} & 0.1.0 (16) \\
    \texttt{wasmcloud:host}      & 0.1.4 (12) \\
    \texttt{wasmcloud:keyvalue}  & 0.2.0 (14) \\
    \texttt{wasmcloud:messaging} & 0.3.0 (3) \\
    \texttt{wasmcloud:nats}      & 0.1.2 (34) \\
    \texttt{wasmcloud:postgres}  & 0.2.0 (4) \\
    \texttt{wasmcloud:secrets}   & 2.1.0 (3) \\
    \texttt{fermyon:spin}        & unversioned (29); 2.0.0 (29) \\
    \texttt{spin:key-value}      & 3.0.0 (6) \\
    \texttt{spin:mqtt}           & 3.0.0 (2) \\
    \texttt{spin:mysql}          & 3.0.0 (3) \\
    \texttt{spin:postgres}       & 3.0.0 (3); 4.0.0 (3); 4.1.0 (6); 4.2.0 (10) \\
    \texttt{spin:redis}          & 3.0.0 (11) \\
    \texttt{spin:sqlite}         & 3.0.0 (4); 3.1.0 (8) \\
    \texttt{spin:variables}      & 3.0.0 (1) \\
    \bottomrule
  \end{tabular}
\end{table}

The one parse failure is reported, not repaired: the \texttt{wasi-sql} package
spells the standard WIT type \texttt{f64} as \texttt{float64}, which
\texttt{wit-parser} rejects. The primary analysis therefore excludes that
package.

\subsection{Admission Criteria}
\label{app:census-admission}

The classifier is a separate Rust program built on locked
\texttt{wit-parser}~0.258.0 with every WIT feature gate active. First-party Spin
packages are parsed with their sibling dependency directories supplied as
dependencies, excluding the package itself, which \texttt{wit-parser} would
otherwise reject as a duplicate definition. A named-interface function is
\emph{admitted} only when all of the following hold:
\begin{enumerate}[leftmargin=*]
  \item every parameter and the successful result directly uses \texttt{bool},
        \texttt{u8}, \texttt{u16}, \texttt{u32}, \texttt{u64}, or
        \texttt{list<u8>}; type aliases and \texttt{use}-imported types are
        unsupported by the frozen parser, even when they resolve to a
        supported type;
  \item the return type is \texttt{result<T,~E>} with a successful value
        \texttt{T};
  \item \texttt{E} is a named, nonempty, payload-free WIT variant;
  \item one world in the package imports and exports exactly the refined
        interface; and
  \item the function needs no resource, async, adapter, or new
        contract-language semantics.
\end{enumerate}
The classifier marks a function as admitted when it has no obstruction label
(Table~\ref{tab:census-obstructions}) and satisfies conditions~2 and~3. The
frontend additionally restricts annotations and package version syntax, and
its generator requires a single-function interface. A positive classifier
result therefore still requires a frontend check.

A \emph{near-fit} has the required result form (condition~2 with a
payload-free variant error), ignores world shape, and would need only
additional value-structure support; resources and async are checked anywhere
in the signature. The \emph{ignoring world shape} views remove condition~4 and
recompute admissions, testing whether signature-level compatibility alone would
change the result.

\subsection{Obstruction Definitions}
\label{app:census-obstructions}

Table~\ref{tab:census-obstructions} defines each obstruction label that occurs
in the corpus. Labels overlap: a function receives every label that applies to
its parameters, successful result, error type, function kind, and package
worlds. Structural labels describe the outermost type of each parameter,
successful result, and error; the classifier does not descend into record
fields, variant cases, or list elements, so the counts are lower bounds. Type
aliases and \texttt{use}-imported types receive \texttt{STRUCT\_ALIAS} (98 of
the 267 functions involve a \texttt{type} alias; 169 involve only \texttt{use}
imports), and the classifier resolves them only to report the secondary
obstruction of the resolved type.

\begin{table}[t]
  \centering
  \caption{Obstruction labels and the number of the 638 classified functions
    that carry each label. Labels overlap.}
  \label{tab:census-obstructions}
  \footnotesize
  \begin{tabular}{@{}p{0.23\linewidth}p{0.62\linewidth}r@{}}
    \toprule
    Label & Assigned when & Fns. \\
    \midrule
    \texttt{WORLD\_SHAPE} & No world in the package has exactly one import and one export, both the function's interface. & 638 \\
    \texttt{RESOURCE} & The function is a resource method, static function, or constructor, or a value has a resource or handle type. & 514 \\
    \texttt{ERR\_PAYLOAD} & The error type \texttt{E} is not a payload-free variant (for example a scalar, string, record, enum, or payload-bearing variant). & 406 \\
    \texttt{STRUCT\_ALIAS} & A parameter, result, or error value type is reached through a \texttt{type} alias or a \texttt{use} import, including an aliased \texttt{list<u8>}. Imported resource handles receive \texttt{RESOURCE} instead. & 267 \\
    \texttt{STRUCT\_VARIANT} & A value or non-conforming error has a variant type. & 260 \\
    \texttt{STRUCT\_STRING} & A value or error is a \texttt{string}. & 224 \\
    \texttt{RESULT\_MISSING} & The function returns nothing, or returns a value that is not a \texttt{result}. & 198 \\
    \texttt{RESULT\_UNIT\_OK} & The successful case carries no value (\texttt{result<\_,~E>}). & 173 \\
    \texttt{STRUCT\_NESTED\_RESULT} & A \texttt{result} type appears in a value position. & 3 \\
    \texttt{STRUCT\_ENUM} & A value or error has an enum type. & 159 \\
    \texttt{ASYNC} & The function is async, or a value has type \texttt{future}, \texttt{stream}, or \texttt{error-context}. & 145 \\
    \texttt{STRUCT\_LIST\_NON\_U8} & A value or error is a list whose element is not \texttt{u8}, or a fixed-length list. & 83 \\
    \texttt{STRUCT\_OPTION} & A value or error has an \texttt{option} type. & 73 \\
    \texttt{STRUCT\_RECORD} & A value or error has a record type. & 69 \\
    \texttt{STRUCT\_TUPLE} & A value or error has a tuple type. & 23 \\
    \texttt{ERR\_NO\_POLICY\_CASE} & The result has no error type (\texttt{result<T>}), so no typed violation case exists. & 22 \\
    \texttt{STRUCT\_SIGNED} & A value or error uses \texttt{s8}, \texttt{s16}, \texttt{s32}, or \texttt{s64}. & 12 \\
    \texttt{STRUCT\_FLAGS} & A value or error has a flags type. & 12 \\
    \texttt{STRUCT\_FLOAT} & A value or error uses \texttt{f32} or \texttt{f64}. & 8 \\
    \texttt{STRUCT\_MAP} & A value or error has a map type. & 1 \\
    \bottomrule
  \end{tabular}
\end{table}

Of the 638 functions, 440 return a \texttt{result} type. Because every function
also carries \texttt{WORLD\_SHAPE}, the paper reports the zero result both with
and without that label; signature-level labels alone reject every function.

\subsection{Sensitivity Views}
\label{app:census-sensitivity}

E6 in the paper reports four views of the
corpus. Version status is derived from the markers \texttt{draft},
\texttt{rc}, \texttt{alpha}, and \texttt{beta} in package versions; 28 packages
are stable and 12 are draft or release candidates. The unversioned legacy
\texttt{fermyon:spin} package is treated as stable and as older than
\texttt{fermyon:spin@2.0.0}. The latest-version view keeps one version for
each of 29 package families, comparing numeric version components first and
release status second. For example, it keeps
\texttt{wasi:http@0.3.0-rc-2025-09-16} over \texttt{wasi:http@0.2.8}.
Table~\ref{tab:census-sensitivity} repeats the four views with their obstruction
profiles. Every view has zero admissions and zero near-fits, both with and
without the world-shape condition.

\begin{table}[t]
  \centering
  \caption{Obstruction counts under each sensitivity view. Every view has zero
    admissions and zero near-fits, with or without world shape. A dash marks a
    label that does not occur in that view.}
  \label{tab:census-sensitivity}
  \footnotesize
  \begin{tabular}{@{}lrrrr@{}}
    \toprule
    & All versions & Stable only & Draft/RC only & Latest per family \\
    \midrule
    Packages   & 40  & 28  & 12  & 29  \\
    Interfaces & 127 & 88  & 39  & 86  \\
    Functions  & 638 & 437 & 201 & 431 \\
    \midrule
    \texttt{WORLD\_SHAPE}        & 638 & 437 & 201 & 431 \\
    \texttt{RESOURCE}            & 514 & 348 & 166 & 357 \\
    \texttt{ERR\_PAYLOAD}        & 406 & 297 & 109 & 294 \\
    \texttt{STRUCT\_ALIAS}       & 267 & 210 & 57  & 175 \\
    \texttt{STRUCT\_VARIANT}     & 260 & 225 & 35  & 217 \\
    \texttt{STRUCT\_STRING}      & 224 & 165 & 59  & 171 \\
    \texttt{RESULT\_MISSING}     & 198 & 121 & 77  & 122 \\
    \texttt{RESULT\_UNIT\_OK}    & 173 & 110 & 63  & 121 \\
    \texttt{STRUCT\_NESTED\_RESULT} & 3 & 2 & 1 & 1 \\
    \texttt{STRUCT\_ENUM}        & 159 & 91  & 68  & 76  \\
    \texttt{ASYNC}               & 145 & 104 & 41  & 145 \\
    \texttt{STRUCT\_LIST\_NON\_U8} & 83 & 63  & 20  & 55  \\
    \texttt{STRUCT\_OPTION}      & 73  & 43  & 30  & 43  \\
    \texttt{STRUCT\_RECORD}      & 69  & 58  & 11  & 50  \\
    \texttt{STRUCT\_TUPLE}       & 23  & 11  & 12  & 18  \\
    \texttt{ERR\_NO\_POLICY\_CASE} & 22 & 15  & 7   & 7   \\
    \texttt{STRUCT\_SIGNED}      & 12  & 11  & 1   & 6   \\
    \texttt{STRUCT\_FLAGS}       & 12  & 6   & 6   & 6   \\
    \texttt{STRUCT\_FLOAT}       & 8   & 8   & --  & 8   \\
    \texttt{STRUCT\_MAP}         & 1   & 1   & --  & 1   \\
    \bottomrule
  \end{tabular}
\end{table}

The latest-version view retains all 145 async-labeled functions: every one
belongs to the newest version of its package family. Resource
association, non-conforming errors, and aliases or \texttt{use} imports remain the most
frequent obstructions in every view.

\paragraph{Supplementary sets.} Two further sets, recorded on 2026-09-26 after
the headline corpus was fixed, are classified with the same rule but are not
added to the headline denominator. The first is the WASI~0.3.1 snapshot in the
umbrella repository's \texttt{proposals/*/wit} tree, at the umbrella pin of
Table~\ref{tab:census-manifest}, with each proposal parsed against its
siblings as dependencies: 6 packages, 22 interfaces, and 130 functions. The
second is eight further standalone proposal repositories: \texttt{wasi-tls}
(\texttt{6781ae260841}), \texttt{wasi-otel} (\texttt{e5262a84044a}),
\texttt{wasi-gfx} (\texttt{6a776bada0b6}), \texttt{wasi-i2c}
(\texttt{88e078dfc23c}), \texttt{wasi-spi} (\texttt{45ef9544c143}),
\texttt{wasi-usb} (\texttt{b77b340a8a92}), \texttt{wasi-observe}
(\texttt{8c2d9793d772}), and \texttt{wasi-cloud-core}
(\texttt{239c3075b213}). They yield 7 packages, 13 interfaces, and 279
functions; \texttt{wasi-observe} fails to parse and \texttt{wasi-cloud-core}
fails to resolve its vendored dependencies, and both are reported as parse
failures. Both sets have zero admissions and zero near-fits. On the relaxation
ladder, the WASI~0.3.1 set admits no function at any step, and the eight
repositories admit none before unit-success results (2 functions) and 23 once
resources and async are accepted. Full SHAs are in
\path{manifest/supplementary-pins.json}.

\subsection{Application-WIT Stratum}
\label{app:census-application}

The application stratum (E6) was pinned on October 13, 2026, and is never merged
into the host-and-capability counts. A repository is included when (C1) its WIT
is the contract between one application and the components that extend it, with
at least one guest-exported interface or function; (C2) the package is
first-party, in the owner's namespace; (C3) it is neither WASI nor the
capability API of a general-purpose compute, workflow, or actor platform; (C4)
the headline path rule applies and content-identical directories count once;
(C5) the repository is public, unarchived, not a fork, and has at least 500
stars; and (C6) every candidate meeting C1--C5 is included whatever its parse
status. During discovery the classifier was run on candidates to confirm that
they parse, which also displayed their verdicts; inclusion was decided by the
criteria alone. \texttt{manifest/application-pins.json} records each pin, a
rationale, the discovery method, and 15 named rejected candidates (for example,
Golem and Obelisk under C3, and repositories without WIT or below the star
floor).

OpenModelica was pinned as included on October 13 and excluded on October 14,
after an audit found that its only retained WIT, the package
\texttt{fmi:fmi3@3.0.0}, is a copy of the Modelica Association's
\texttt{fmi-ls-wasm}, as its file headers state. Apart from comments, five of
its seven files match that repository at commit \texttt{7ee00c5e}; one adds a
record field and one adds two OpenModelica worlds. C2 excludes such copies, as
it excluded a copy of \texttt{lix:plugin}. Had OpenModelica remained, it would
have added 182 functions, among them 82 that FMU components export and that
fit at step 9, all with the FMI \texttt{status} enum as their error type. No
other count depends on it.

Guest callbacks are often declared directly in a world. An auxiliary driver,
\texttt{wit-census-worlds}, includes the frozen classifier's source unchanged
and applies its classification function to world-level functions and inline
world interfaces, and records whether each function is guest-exported, host-imported,
or both (an interface that one world exports and another imports). World-level
functions never meet the transparent-world condition. Table~\ref{tab:census-application}
lists the repositories. Across all 3{,}197 functions the cumulative ladder of
Figure~\paperref{fig:census} admits 0, 0, 0, 0, 0, 2, 2, 4, 5, and 57 functions
at steps 0--9; the latest-version view (1{,}522 functions) admits 0, 0, 0, 0, 0,
2, 2, 4, 5, and 25. The 373 export-only callbacks and the 17 bidirectional
functions all stay excluded through step 9.
The five functions admitted before step 9 are ZeroClaw host imports with WIT
\texttt{enum} errors (\texttt{config.get}, \texttt{secrets.get},
\texttt{state.get}, \texttt{state.put}, \texttt{state.delete}), all behind an
\texttt{@unstable} gate that the \tool frontend rejects. The 57 step-9 fits are
Grafbase (37), ZeroClaw (17), and Veloren (3).

\begin{table}[t]
  \centering
  \caption{Application-WIT repositories, pinned October 13, 2026. Columns give
    classified functions and their direction. Every repository has zero
    admissions and zero near-fits.}
  \label{tab:census-application}
  \footnotesize
  \begin{tabular}{@{}llrrrr@{}}
    \toprule
    Repository & Pin & Functions & Export only & Import only & Both \\
    \midrule
    \texttt{zed-industries/zed} & \texttt{76b8ab814f} & 306 & 111 & 195 & 0 \\
    \texttt{grafbase/grafbase} & \texttt{b822390309} & 541 & 126 & 415 & 0 \\
    \texttt{microsoft/wassette} & \texttt{3135b81b8e} & 19 & 0 & 2 & 17 \\
    \texttt{veloren/veloren} & \texttt{40d3c27ec8} & 12 & 6 & 6 & 0 \\
    \texttt{surrealdb/surrealdb} & \texttt{18971ffba7} & 21 & 7 & 14 & 0 \\
    \texttt{zeroclaw-labs/zeroclaw} & \texttt{2fd19b1c4a} & 79 & 58 & 21 & 0 \\
    \texttt{Pumpkin-MC/Pumpkin} & \texttt{36f9341f27} & 2{,}092 & 35 & 2{,}057 & 0 \\
    \texttt{opral/lix} & \texttt{49f10757ec} & 56 & 10 & 46 & 0 \\
    \texttt{ontola/atomic-server} & \texttt{d08e8ae2bf} & 15 & 5 & 10 & 0 \\
    \texttt{cloudflare/forge} & \texttt{398bc83c84} & 11 & 2 & 9 & 0 \\
    \texttt{AmbientRun/Ambient} & \texttt{ef44a742ef} & \multicolumn{4}{l}{parse failure} \\
    \texttt{chaqchase/lla} & \texttt{2daeae36e5} & 4 & 2 & 2 & 0 \\
    \texttt{getmydia/mydia} & \texttt{fa7af56207} & 41 & 11 & 30 & 0 \\
    \texttt{omniedgeio/omniedge} & \texttt{aac202655a} & \multicolumn{4}{l}{parse failure} \\
    \midrule
    Total & & 3{,}197 & 373 & 2{,}807 & 17 \\
    \bottomrule
  \end{tabular}
\end{table}

\subsection{Validation Status}
\label{app:census-validation}

Six fixture families exercise admitted scalar and byte-list values,
fail-closed alias and \texttt{use} handling, structural rejection, resources,
async functions, and the difference between top-level and recursive
inspection. The artifact retains a deterministic 47-function review set: the
40-function stratified sample plus the 11 functions that the relaxation ladder
admits before resources and async (four are in both), with a blank worksheet
for an independent blind audit and a prefilled, non-blind author review sheet. During development, two blind
model-assisted audits of a predecessor sample found no admissions and exposed
denominator and classifier defects that were corrected before the retained run.
A later consistency audit found that the dependency rule had also excluded
every first-party Spin package; the retained run adds them through the
override of Appendix~\ref{app:census-manifest}, and the retained checker now
asserts that every named source contributes at least one classified package
and that every canonical directory is classified, world-only, or a reported
parse failure. The development audits are debugging evidence, not independent
human validation.

For the retained review set, two further model-assisted audits label all 47
functions from the admission rule and obstruction definitions of this appendix
and from the WIT text at each pinned revision, without consulting the
classifier source. The first was not blind (the review-set file lists the
classifier's verdicts) and agrees on admission, primary blocker, and the exact
obstruction-label set for all 47 functions. The second model received the
blank worksheet, the admission and obstruction rules, the primary-blocker
order, and WIT it cloned at the pinned revisions. We withheld the per-function
classifier labels. The rules included aggregate obstruction counts and stated
that all 638 functions failed both world shape and signature-level admission.
Admission agreement therefore supplies no independent check. The model agreed
on the primary blocker for 47 of 47 functions (Cohen's $\kappa=1.0$) and on
the exact obstruction set for 45 of 47. Both discrepancies were \texttt{RESOURCE}
labels the model assigned to a resource inside a list or option. The top-level
labels exclude these nested resources. The recursive view used for near-fit
and the ladder already counts them. The blank worksheet remains available for
an independent human audit.

\subsection{Artifact Paths}
\label{app:census-artifact}

All paths are relative to \path{evaluation/wit-census/} in the research artifact.
\begin{description}[leftmargin=1em,font=\normalfont\ttfamily,itemsep=2pt,parsep=0pt]
  \item[manifest/pins.json] Census date and the 22 repository revisions.
  \item[manifest/corpus-manifest.json] Per-repository discovered and canonical
    counts (Table~\ref{tab:census-manifest}).
  \item[manifest/wit-files.json] Per-file hashes, exclusion reasons, and
    first-party overrides.
  \item[classifier/] Rust classifier and \path{Cargo.lock}.
  \item[results/results.jsonl] One classification record per function.
  \item[results/summary.json] Denominators, parse failures, world-only
    directories, per-package counts, and obstruction counts
    (Tables~\ref{tab:census-packages} and~\ref{tab:census-obstructions}).
  \item[results/sensitivity.json] The four sensitivity views
    (E6 in the paper and
    Table~\ref{tab:census-sensitivity}).
  \item[results/ladder.json] The cumulative relaxation ladder, primary blockers,
    and boundary set (Figure~\paperref{fig:census}\ofthepaper).
  \item[manifest/supplementary-pins.json] Revisions of the two supplementary
    sets (Appendix~\ref{app:census-sensitivity}).
  \item[results/supplementary.json] Supplementary-set counts. Per-function
    records are in \path{results/supplementary.jsonl}.
  \item[manifest/application-pins.json] Application-stratum criteria, pins,
    rationales, discovery method, and rejected candidates
    (Appendix~\ref{app:census-application}).
  \item[results/application.json] Application-stratum views, ladders,
    directions, and per-repository counts; its per-function records are in
    \path{results/application.jsonl}.
  \item[fixtures/] The six classifier fixture families.
  \item[validation/] The deterministic 47-function review set, the blank
    independent-audit worksheet, the author review sheet, and both
    model-assisted audits, including the relabeling inputs and protocol.
  \item[report.md] Methods, results, audit history, and interpretation limits.
\end{description}
The command \texttt{make -C evaluation/wit-census reproduce} clones each
repository at its recorded SHA, builds the locked classifier, runs the
fixtures, regenerates every retained output into a temporary tree, and
requires each one to match the retained file byte for byte;
\texttt{make -C evaluation/wit-census check-retained} validates the retained
evidence offline.

\end{document}